\documentclass[12pt]{article}
\usepackage{a4wide}
\usepackage{latexsym}
\usepackage{amsmath}
\usepackage{amssymb}
\usepackage{amsfonts}
\usepackage{amscd}
\usepackage{cite}
\usepackage{placeins}
\usepackage{axodraw2}
\usepackage{longtable}

\usepackage{pslatex}
\usepackage{graphicx}
\usepackage{float}
\usepackage[latin1,utf8]{inputenc}
\usepackage[T1]{fontenc}

\allowdisplaybreaks

\newcommand{\bq}{\begin{eqnarray}}
\newcommand{\eq}{\end{eqnarray}}
\newcommand{\eps}{\varepsilon}
\newcommand{\Eulerconstant}{\gamma_{\mathrm{E}}}

\newcommand{\NF}{N_F}

\newcommand{\NV}{n}

\newcommand{\ND}{N_D}

\newcommand{\nedges}{N}

\newcommand{\preabs}{C_{\mathrm{abs}}}
\newcommand{\prerel}{C_{\mathrm{rel}}}
\newcommand{\preclutch}{C_{\mathrm{clutch}}}
\newcommand{\prebaikov}{C_{\mathrm{Baikov}}}

\newcommand{\differentialform}{\Psi}

\newcommand{\Divisor}{P}

\newcommand{\Hgeom}{H_{\mathrm{geom}}}
\newcommand{\Hgen}{H}

\newcommand{\Agen}{\Omega}

\newcommand{\Fcomb}{F_{\mathrm{comb}}}
\newcommand{\Fgeom}{F_{\mathrm{geom}}}

\newcommand{\absmu}{|\mu|}

\newcommand{\moller}{{\tt MOLLER }}

\begin{document}

\thispagestyle{empty}

\begin{flushright}
  MITP-26-075
\end{flushright}

\vspace{1.5cm}

\begin{center}
  {\Large\bf Double box integrals with non-trivial geometries for Drell-Yan, Bhabha and M{\o}ller scattering \\
  }
  \vspace{1cm}
  {\large Iris Bree, Dmytro Melnichenko and Stefan Weinzierl \\
  \vspace{1cm}
      {\small \em PRISMA Cluster of Excellence, Institut f{\"u}r Physik, }\\
      {\small \em Johannes Gutenberg-Universit{\"a}t Mainz,}\\
      {\small \em D - 55099 Mainz, Germany}\\
  } 
\end{center}

\vspace{2cm}

\begin{abstract}\noindent
  {
We calculate the planar and the non-planar double box integrals, where three massive particles of equal mass $m$
are exchanged between two massless particles.
These integrals are relevant for Drell-Yan, Bhabha and M{\o}ller scattering.
The challenges are the non-trivial geometries occurring in these integrals.
The top sector of the non-planar double box integral is related to a genus two curve, a sub-sector 
is related to a K3-surface.
Further sub-sectors are related to elliptic curves.
We construct for both integral families two bases of master integrals.
The first basis is a rational basis with a filtration-compatible differential equation.
This basis is useful if one solves the differential equation numerically.
The second basis puts the system of differential equations
into an $\varepsilon$-factorised form and allows us to express all master integrals in terms of iterated integrals.
   }
\end{abstract}

\vspace*{\fill}

\newpage

\section{Introduction}
\label{sect:intro}

Fundamental physics relies on precision. 
Precision is essential both for high-energy experiments at the LHC and future colliders, 
and for low-energy experiments that determine fundamental constants 
such as the weak mixing angle.
All these experiments require input from the theory side in the form of precision calculations.
These theoretical calculations are done within perturbation theory and require the computation of Feynman integrals.
In this paper we consider two families of Feynman integrals relevant for the 
electro-weak next-to-next-to-leading-order (NNLO) corrections 
for Drell-Yan, Bhabha and M{\o}ller scattering.
Partial results relevant to the electro-weak NNLO corrections for these processes can be found in 
refs.~\cite{Dubovyk:2016aqv,Du:2019evk,Dubovyk:2022frj,Aleksejevs:2015dba,Aleksejevs:2012xua,Freitas:2025vax,Chen:2026qcq,Armadillo:2025mfx,Armadillo:2026wdb}.

The Drell-Yan process is used for the determination of the parton distribution functions and the strong coupling.
Furthermore, this process plays an important role in the $W$-boson mass measurement.
The NNLO electro-weak corrections are listed high on the current Les Houches wish list \cite{Huss:2025nlt}.
The reason why these corrections have not been calculated yet lies in the fact that the computation of the relevant Feynman integrals
is highly non-trivial. In this article, we will provide results for two of the more complicated families related to this process.

Our results will also be relevant for Bhabha scattering and M{\o}ller scattering.
Bhabha scattering is relevant for the luminosity measurement at a future electron-positron collider, like the FCC-ee \cite{FCC:2025lpp}.
The expected size of these corrections is $10^{-4}$. 
The corrections can be larger in differential distributions due to radiation effects.
For a luminosity measurement at the $0.01\%$ level, these corrections need to be known.
They therefore figure prominently as required theory improvements
in the FCC-ee feasibility study report \cite{FCC:2025lpp}.

M{\o}ller scattering can be used to measure the weak mixing angle at low energies \cite{Benesch:2014bas}.
The weak mixing angle is a fundamental quantity of the Standard Model.
The 2014 \moller report states that
"a plan has been formulated to evaluate the complete set of two-loop corrections at \moller kinematics by 2016" \cite{Benesch:2014bas}.
More than ten years after this date,
the complete set of these corrections is still unknown.
The results of this article are useful to close this gap.

In this article we consider the planar and the non-planar double box integrals, where three massive particles of equal mass $m$
are exchanged between two massless particles.
The corresponding Feynman diagrams are shown in fig.~\ref{fig:doubleboxes_topos}.
Simpler Feynman integrals, where one or more massive particles are replaced with massless particles, have been considered in ref.~\cite{Schwanemann:2024kbg}.
For the three processes mentioned above, the massive particle can be a $Z$-boson and the massless particles can be fermions, whose mass is neglected.
For the full electro-weak NNLO corrections, one would need further families of Feynman integrals, in particular those where the massive particles have
two different masses (corresponding to $W$- and  $Z$-bosons).
It is advantageous to compute these more complicated families with the help of a differential equation in the mass difference.
The results of this article will also be helpful for this endeavour, as our results will provide the required boundary values.

To compute the families of the planar and non-planar double-box integrals, we use integration-by-parts identities \cite{Tkachov:1981wb,Chetyrkin:1981qh,Laporta:2001dd}
and the method of differential equations \cite{Kotikov:1990kg,Kotikov:1991pm,Remiddi:1997ny,Gehrmann:1999as,Henn:2013pwa}. 
In the Laporta algorithm, we employ a geometric order relation \cite{e-collaboration:2025frv,Bree:2025tug}.
This allows us to deal efficiently with the complications inherent in these two families of Feynman integrals.
The complications are related to the fact that individual sectors of these two families are related to non-trivial geometries.
Feynman integrals related to non-trivial geometries and methods to compute them are a topic of current 
interest \cite{Henn:2025xrc,Adams:2018yfj,Honemann:2018mrb,Bogner:2019lfa,Besier:2019hqd,
Muller:2022gec,Giroux:2022wav,Dlapa:2022wdu,Gorges:2023zgv,
Delto:2023kqv,Jiang:2023jmk,Ahmed:2024tsg,Giroux:2024yxu,
Duhr:2024bzt,Marzucca:2025eak,Becchetti:2025oyb,
Becchetti:2025rrz,Ahmed:2025osb,Chen:2025hzq,Coro:2025vgn,
Pogel:2022vat,Pogel:2022yat,Pogel:2022ken,Duhr:2022dxb,
Forner:2024ojj,Frellesvig:2024rea,Duhr:2025lbz,Maggio:2025jel,
Duhr:2025kkq,Pogel:2025bca,Duhr:2024uid,Chen:2020uyk,Chen:2022lzr,Marzucca:2023gto,
delaCruz:2024xit,Baune:2024biq,Baune:2024ber,Jockers:2024uan,
Gehrmann:2024tds,Pogel:2024sdi,Duhr:2024xsy,Duhr:2025ppd,Duhr:2025tdf,
Chaubey:2025adn,Duhr:2025xyy,Bargiela:2025vwl,Carrolo:2026qpu,Duhr:2026elp,Crisanti:2026rbc,
Feng:2025leo,Feng:2026imq,Forner:2026vby,Yang:2025ofz,Wang:2026rzh,Baur:2026zlw,Claasen:2026pqz,
Lellouch:2026xdr,Sturmfels:2026ypb,Buccioni:2026zva,Czakon:2026tog,Forner:2026eoo,Bree:2026qww}.
In the case of the planar family, we encounter four distinct elliptic curves.
In the case of the non-planar family, we find as non-trivial geometries a genus-two curve, a K3 surface and five elliptic curves.
Furthermore, the K3 surface is not smooth. 
The non-smooth K3 surface is the major complication in these families of Feynman integrals.
For each of the two families of Feynman integrals, we define two bases of master integrals: 
Firstly, we construct a rational basis $J$, which has the property
that the differential equation for this basis is compatible with a filtration.
The construction of this basis uses the Laporta algorithm \cite{Laporta:2001dd}
with a geometric order relation \cite{e-collaboration:2025frv,Bree:2025tug}.
Secondly, we construct a basis $K$, whose differential equation is $\eps$-factorised.
The bases $J$ and $K$ are related by a rotation $R_2$, such that $J = R_2 K$ 
(the subscript ``$2$'' is convention and taken from refs.~\cite{e-collaboration:2025frv,Bree:2025tug}).
The entries of the matrix $R_2$ may involve transcendental functions.
Some of these transcendental functions correspond to the periods of the underlying geometry.
More importantly, all auxiliary functions can be computed from first-order linear differential equations.

Each of the two bases is useful:
The rational basis $J$ can be used to integrate the differential equation numerically \cite{Hidding:2020ytt,Liu:2022chg,Liu:2017jxz,Liu:2022mfb,Armadillo:2022ugh,Prisco:2025wqs,PetitRosas:2025xhm}.
One of the main results of this paper is that the rational basis $J$ (obtained with a geometric order relation) has a differential
equation, whose complexity is significantly smaller than that for a basis obtained with a standard order relation.
The disk space required to store the differential equation is roughly reduced by a factor of $40$.
This is useful for efficiency, as there are smaller expressions to evaluate in every iteration step of the numerical integration
of the differential equation. 

The $\eps$-factorised basis $K$ can be used to express the master integrals in terms of iterated integrals.
This basis has (usually) the additional property that we may choose this basis such that within a kinematic region the singularities
of the master integrals close to the boundary point are mild, i.e. only logarithmic.
This is useful for numerical stability.

In this paper we focus on the underlying mathematics of the two families of Feynman integrals,
leaving a more phenomenological study for a future publication.
The reason is given by the fact that the non-smooth K3 surface exposes a few features, which are worth a detailed discussion:

\begin{enumerate}
\item We have to deal with the non-smoothness of the K3 surface.
While non-smooth geometries of dimension one (i.e. curves) are still relatively easy to handle,
this changes as we go to higher dimensions.
In the non-planar family we face a non-smooth geometry of dimension two.
 
\item It is usually the case that a sector within a family of Feynman integrals is irreducible, 
i.e. that it does not decompose into smaller blocks, which are by themselves closed under differentiation.
The sector corresponding to the K3 surface has eight master integrals and provides a counter-example.
This sector splits into two irreducible blocks of dimension $7$ and $1$, respectively.

\item The double box integrals depend on two dimensionless kinematic variables (for example $t/s$ and $m^2/s$).
Hence, there can be at most two independent derivatives of a Feynman integral with respect to the dimensionless kinematic variables.
The sector corresponding to the K3 surface has one master integral, whose integrand corresponds to the holomorphic two-form of the K3 surface.
This integrand spans the cohomology group $H^{(2,0)}$. 
The derivatives of this integrand lie in $H^{(1,1)}$, but they do not span $H^{(1,1)}$, as $\dim H^{(1,1)} > 2$. 
There are additional cohomology classes in $H^{(1,1)}$, which cannot be expressed in terms of the derivatives.
The use of a geometric order relation in the Laporta algorithm will find these additional classes algorithmically, 
while methods based solely on derivatives will fail or may require manual intervention.
\end{enumerate}

This paper is organised as follows:
In the next section we introduce our notation and set-up.
In section~\ref{sect:filtration_basis} we discuss a filtration-compatible basis.
The geometries and the $\eps$-factorised basis are discussed in section~\ref{sect:eps_factorised_basis}.
Results for the two families of Feynman integrals are obtained by integrating the differential equation and are
presented in section~\ref{sect:integration}.
Finally, section~\ref{sect:conclusions} contains our conclusions.
The article includes three appendices: 
In appendix~\ref{sect:diagrams} we show for all master integrals the corresponding diagrams.
In appendix~\ref{sect:master_integrals_list} we provide a list of master integrals, which lead to a filtration-compatible differential equation.
In appendix~\ref{sect:numerical_values_reference_point}
we give numerical results for all master integrals evaluated at a reference kinematic point.


\section{Notation and set-up}
\label{sect:notation}

\subsection{The families of Feynman integrals}

\begin{figure}
\begin{center}
\includegraphics[scale=0.6]{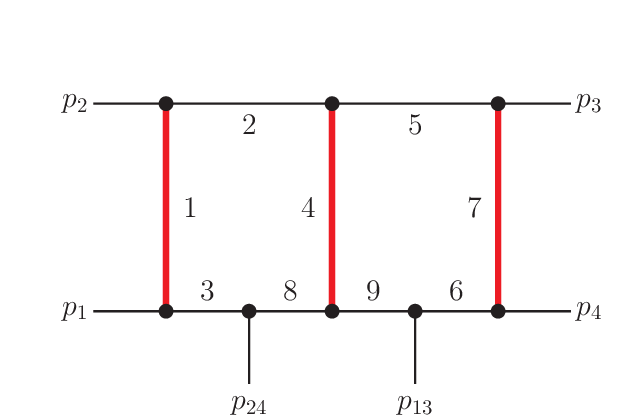}
\hspace*{10mm}
\includegraphics[scale=0.6]{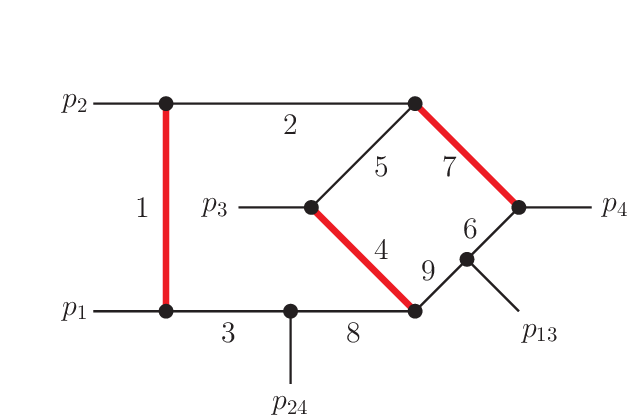}
\end{center}
\caption{
The auxiliary graph for the planar and the non-planar topology. 
The coloured legs carry the masses $m$.
All other lines are massless.
}
\label{fig:doublebox_aux_topology}
\end{figure}

In this paper we consider
the families of the planar and the non-planar double box integrals, where three massive particles of equal mass $m$
are exchanged between two massless particles.
\begin{figure}
\begin{center}
\includegraphics[scale=0.5]{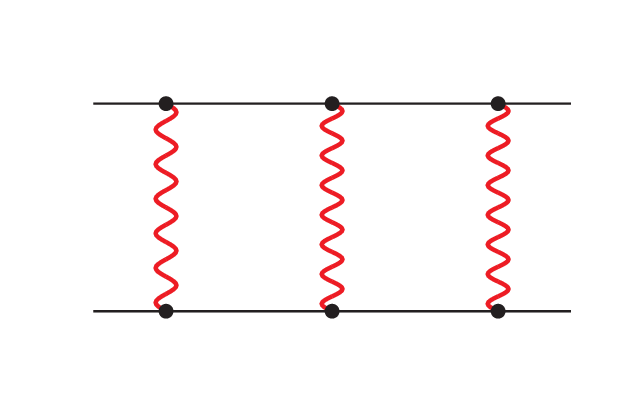}
\hspace*{5mm}
\includegraphics[scale=0.5]{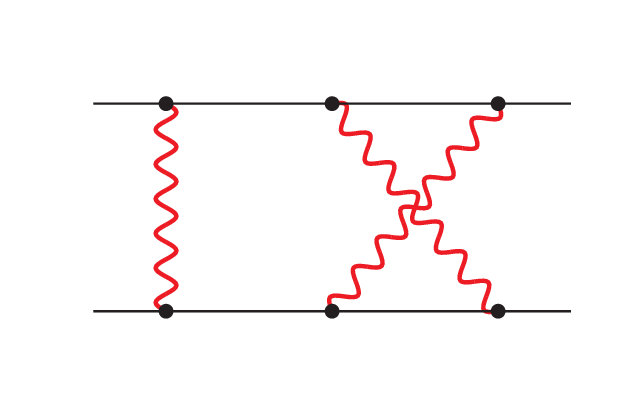}
\end{center}
\caption{
The planar double-box diagram (left) and the non-planar double-box diagram (right).
The solid lines correspond to massless particles, the red wavy lines to massive particles of mass $m$.
}
\label{fig:doubleboxes_topos}
\end{figure}
The Feynman diagrams are shown in fig.~\ref{fig:doubleboxes_topos}.
Throughout this paper, we use the superscript $P$ for the family of planar double box integrals
and the superscript $NP$ for the family of non-planar double box integrals.
We follow as closely as possible the notation of \cite{Schwanemann:2024kbg,Bottcher:2023wsr}.
We consider for $X \in \{P,NP\}$ the integrals
\bq
\label{def_integral}
 I^X_{\nu_1 \nu_2 \nu_3 \nu_4 \nu_5 \nu_6 \nu_7 \nu_8 \nu_9}
 & = &
 e^{2 \gamma_E \eps}
 \left(\mu^2\right)^{\nu-D}
 \int \frac{d^Dk_1}{i \pi^{\frac{D}{2}}} \frac{d^Dk_2}{i \pi^{\frac{D}{2}}} 
 \prod\limits_{j=1}^9 \frac{1}{ \left(\sigma^X_j\right)^{\nu_j} },
\eq
where $D=4-2\eps$ denotes the number of space-time dimensions,
$\gamma_E$ denotes the Euler-Mascheroni constant, 
$\mu$ is an arbitrary scale introduced to render the Feynman integral dimensionless,
and the quantity $\nu$ is defined by
\bq
 \nu & = &
 \sum\limits_{j=1}^9 \nu_j.
\eq
We will further use the notation $p_{ij}=p_i+p_j$, $p_{ijk}=p_i+p_j+p_k$.
The external momenta are massless
\bq
 p_1^2 \; = \; p_2^2 \; = \; p_3^2 \; = \; p_4^2 \; = \; 0.
\eq
The inverse propagators for the topologies are given by
\begin{align}
\label{def_sigma}
 \sigma^X_1 & = -\left(k_1-p_1\right)^2 +m^2,
 &
 \sigma^X_2 & = -\left(k_1-p_{12}\right)^2,
 &
 \sigma^X_3 & = -k_1^2,
 \nonumber \\
 \sigma^X_4 & = -\left(k_1+k_2\right)^2 + m^2,
 &
 \sigma^X_5 & = \left\{ \begin{array}{ll} -\left(k_2+p_{12}\right)^2, & X=P, \\
                                    -\left(k_{12}+p_3\right)^2, &X =NP,
                  \end{array}
          \right.
 &
 \sigma^X_6 & = -k_2^2,
 \nonumber \\
 \sigma^X_7 & = -\left(k_2+p_{123}\right)^2 + m^2,
 & 
 \sigma^X_8 & = -\left(k_1-p_{13}\right)^2,
 &
 \sigma^X_9 & = -\left(k_2+p_{13}\right)^2.
\end{align}
Note that the momentum assignment differs between the planar topology and the non-planar topology
only for $\sigma^X_5$.
The auxiliary graphs for the topologies are shown in fig.~\ref{fig:doublebox_aux_topology}.
The first graph polynomial \cite{Bogner:2010kv} for the auxiliary graphs is given by
\bq
\label{def_U}
\lefteqn{
 {\mathcal U}^{P}\left(a_1,a_2,a_3,a_4,a_5,a_6,a_7,a_8,a_9\right)
 = } & & \nonumber \\ 
 & &
 \left(a_1 + a_2 + a_3 + a_8\right)\left(a_5 + a_6 + a_7 + a_9\right) + a_4 \left(a_1+a_2+a_3+a_5+a_6+a_7+a_8+a_9\right),
 \nonumber \\
\lefteqn{
 {\mathcal U}^{NP}\left(a_1,a_2,a_3,a_4,a_5,a_6,a_7,a_8,a_9\right)
 = } & & \nonumber \\ 
 & &
 \left(a_1 + a_2 + a_3 + a_6 + a_7 + a_8 + a_9\right) \left(a_4 + a_5\right)
 + \left(a_1 + a_2 + a_3\right) \left(a_6 + a_7 + a_9\right) 
 \nonumber \\
 & & 
 + \left(a_6 + a_7 + a_9\right) a_8.
\eq
For each integral $I^X_{\nu_1 \nu_2 \nu_3 \nu_4 \nu_5 \nu_6 \nu_7 \nu_8 \nu_9}$ 
we define the number of propagators $\nedges$ and its sector id (or topology id) by
\bq
\label{def_sector_id}
 \nedges 
 \; = \; \sum\limits_{j=1}^9 \Theta\left(\nu_j\right),
 & &
 \mathrm{id}
 \; = \; \sum\limits_{j=1}^9 2^{j-1} \Theta\left(\nu_j\right).
\eq
Here, $\Theta(x)$ denotes the Heaviside step function, defined by $\Theta(x)=1$ for $x>0$ and $\Theta(x)=0$ otherwise.

The Mandelstam variables are defined by
\bq
 s \; = \; \left(p_1+p_2\right)^2,
 \;\;\;\;\;\;
 t \; = \; \left(p_2+p_3\right)^2,
 \;\;\;\;\;\;
 u \; = \; \left(p_1+p_3\right)^2.
\eq


\subsection{Sectors}
\label{sect:sectors}

For both topologies (planar and non-planar) we will consider
three bases of master integrals. 
The three bases are denoted by $I$, $J$ and $K$.
The basis $I$ is a basis obtained with a standard integration-by-parts reduction program.
We use {\tt Kira} \cite{Maierhoefer:2017hyi,Klappert:2020nbg,Lange:2025fba}
with integral ordering $5$ for this purpose, and we obtain an ISP-basis $I$.
As a second basis, we consider a filtration-compatible basis $J$ \cite{e-collaboration:2025frv,Bree:2025tug}, 
corresponding to a geometric order relation in the Laporta algorithm \cite{Laporta:2001dd}.
The basis $J$ is related to the basis $I$ by a rational transformation.
The differential equation for the basis $J$ is in Laurent polynomial form with respect 
to the dimensional regularisation parameter $\eps$.
Finally, we denote by $K$ the basis obtained after step $2$ 
of the algorithm of refs.~\cite{e-collaboration:2025frv,Bree:2025tug}.
The differential equation for the basis $K$ is in $\eps$-factorised form.

The planar double-box family has $35$ master integrals, divided into $20$ sectors.
\begin{table}
\begin{center}
\begin{tabular}{|c|r|r|l|l|}
\hline
 $\nedges$ & block & sector & master integral basis $I$ & comment \\
\hline
\hline
 $2$ & $1$ & $9$ & $I^{P}_{100100000}$ & $J^{A}_{1}$ \\
\hline
\hline
 $3$ & $2$ & $14$ & $I^{P}_{011100000}$ & $J^{A}_{2}$ \\
     & $3$ & $26$ & $I^{P}_{010110000}$ & $J^{A}_{3}$ \\
     & $4$ & $28$ & $I^{P}_{001110000}, I^{P}_{(-1)01110000}$ & $J^{A}_{4}, J^{A}_{5}$ \\
     & $5$ & $73$ & $I^{P}_{100100100}, I^{P}_{1(-2)0100100}$ & sunrise \\
\hline
\hline
 $4$ & $6$ & $15$ & $I^{P}_{111100000}$ & $J^{B}_{11}$ \\
     & $7$ & $29$ & $I^{P}_{101110000}, I^{P}_{1(-1)1110000}$ & $J^{A}_{14}, J^{A}_{15}$ \\
     & $8$ & $54$ & $I^{P}_{011011000}$ & $J^{A}_{8}$ \\
     & $9$ & $57$ & $I^{P}_{100111000}, I^{P}_{1(-1)0111000}$ & $J^{A}_{11}, J^{A}_{12}$ \\
     & $10$ & $75$ & $I^{P}_{110100100}$ & $$ \\
\hline
\hline
 $5$ & $11$ & $55$ & $I^{P}_{111011000}$ & $J^{B}_{13}$ \\
     & $12$ & $59$ & $I^{P}_{110111000}$ & $J^{A}_{25}$ \\
     & $13$ & $62$ & $I^{P}_{011111000}$ & $J^{A}_{18}$ \\
     & $14$ & $79$ & $I^{P}_{111100100}, I^{P}_{1111(-1)0100}, I^{P}_{1111(-2)0100}$ & $$ \\
     & $15$ & $91$ & $I^{P}_{110110100}, I^{P}_{11(-1)11(-1)100}$ & $$ \\
     & $16$ & $93$ & $I^{P}_{101110100}, I^{P}_{1(-1)1110100}, I^{P}_{1011101(-1)0},$ & $$ \\
     &      &      & $I^{P}_{1(-2)1110100}, I^{P}_{1(-1)111(-1)100}$ & $$ \\
\hline
\hline
 $6$ & $17$ & $63$ & $I^{P}_{111111000}$ & $J^{A}_{31}$ \\
     & $18$ & $95$ & $I^{P}_{111110100}, I^{P}_{11111(-1)100}$ & $$ \\
     & $19$ & $119$ & $I^{P}_{111011100}$ & $J^{B}_{23}$ \\
\hline
\hline
 $7$ & $20$ & $127$ & $I^{P}_{111111100}, I^{P}_{1111111(-1)0}, I^{P}_{1111111(-2)0},$ & $$ \\
     &      &       & $I^{P}_{1111111(-1)(-1)}$ & $$ \\
\hline
\end{tabular}
\end{center}
\caption{Overview of the set of master integrals for the planar family.
The first column denotes the number of propagators, the second column labels consecutively the sectors,
the third column gives the sector id (defined in eq.~(\ref{def_sector_id})),
the fourth column lists the master integrals in the basis $\vec{I}$.
The last column comments on relations to previously computed integrals.
}
\label{table_planar_master_integrals}
\end{table}
An overview of the master integrals per sector is given in table~\ref{table_planar_master_integrals}.
The corresponding diagrams are shown in appendix~\ref{sect:planar_diagrams}.
In table~\ref{table_planar_master_integrals} we list the master integrals in the basis $I$ in column $4$.
Furthermore, it is quite often the case that some of the master integrals from the lower sectors 
are already known.
If an $\eps$-factorised basis for a lower sector is already known, 
we indicate that in the last column.
The notation $J^X_i$ with $X \in \{A,B,\tilde{A},\tilde{B}\}$ refers to the master integrals given 
in ref.~\cite{Schwanemann:2024kbg}.
From table~\ref{table_planar_master_integrals} we see that in the planar case only the sectors with
three massive propagators need to be computed on top of the sectors already available in ref.~\cite{Schwanemann:2024kbg}.
These are the sectors
\bq
 \mathrm{id} & \in & \{ 73, 75, 79, 91, 93, 95, 127 \}.
\eq
The sectors $75$, $91$ and $95$ are unproblematic, as they do not introduce any non-trivial geometries.
The sectors $73$, $79$, $93$ and $127$
are each related to an elliptic curve.
The four elliptic curves are distinct.
The sector $73$ corresponds to the well-known equal-mass sunrise integral \cite{Sabry:1962,Broadhurst:1993mw,Laporta:2004rb,Bloch:2013tra,Adams:2017ejb,Adams:2018yfj}.
 
The non-planar double-box family has $67$ master integrals, divided into $27$ sectors.
\begin{table}
\begin{center}
\begin{tabular}{|c|r|r|l|l|}
\hline
 $\nedges$ & block & sector & master integral basis $I$ & comment \\
\hline
\hline
 $2$ & $1$ & $9$ & $I^{NP}_{100100000}$ & $J^{\tilde{A}}_{1}$ \\
\hline
\hline
 $3$ & $2$ & $14$ & $I^{NP}_{011100000}$ & $J^{\tilde{A}}_{2}$ \\
     & $3$ & $42$ & $I^{NP}_{010101000}, I^{NP}_{(-1)10101000}$ & $J^{\tilde{A}}_{4}, J^{\tilde{A}}_{5}$ \\
     & $4$ & $44$ & $I^{NP}_{001101000}$ & $J^{\tilde{A}}_{3}$ \\
     & $5$ & $49$ & $I^{NP}_{100011000}, I^{NP}_{1(-1)0011000}$ & $J^{\tilde{B}}_{4}, J^{\tilde{B}}_{5}$ \\
     & $6$ & $73$ & $I^{NP}_{100100100}, I^{NP}_{1(-2)0100100}$ & sunrise \\
\hline
\hline
 $4$ & $7$ & $15$ & $I^{NP}_{111100000}$ & $J^{\tilde{B}}_{13}$ \\
     & $8$ & $43$ & $I^{NP}_{110101000}, I^{NP}_{11(-1)101000}$ & $J^{\tilde{B}}_{17}, J^{\tilde{B}}_{18}$ \\
     & $9$ & $54$ & $I^{NP}_{011011000}$ & $J^{\tilde{A}}_{9}$ \\
     & $10$ & $57$ & $I^{NP}_{100111000}, I^{NP}_{1(-1)0111000}$ & $J^{\tilde{B}}_{19}, J^{\tilde{B}}_{20}$ \\
     & $11$ & $75$ & $I^{NP}_{110100100}$ & $K^{P}_{14}$ \\
     & $12$ & $78$ & $I^{NP}_{011100100}, I^{NP}_{(-1)11100100}$ & $J^{\tilde{A}}_{11}, J^{\tilde{A}}_{12}$ \\
\hline
\hline
 $5$ & $13$ & $55$ & $I^{NP}_{111011000}, I^{NP}_{111(-1)11000}$ & $J^{\tilde{B}}_{21}, J^{\tilde{B}}_{22}$ \\
     & $14$ & $59$ & $I^{NP}_{110111000}, I^{NP}_{11(-1)111000}, I^{NP}_{110111(-1)00},$ & $J^{\tilde{B}}_{41}-J^{\tilde{B}}_{44}$ \\
     &      &      & $I^{NP}_{11(-2)111000}$ & $$ \\
     & $15$ & $61$ & $I^{NP}_{101111000}, I^{NP}_{101111(-1)00}$ & $J^{\tilde{B}}_{39}, J^{\tilde{B}}_{40}$ \\
     & $16$ & $62$ & $I^{NP}_{011111000}, I^{NP}_{(-1)11111000}$ & $J^{\tilde{A}}_{20}, J^{\tilde{A}}_{21}$ \\
     & $17$ & $79$ & $I^{NP}_{111100100}, I^{NP}_{1111(-1)0100}, I^{NP}_{1111(-2)0100}$ & $K^{P}_{18}, K^{P}_{19}, K^{P}_{20}$ \\
     & $18$ & $91$ & $I^{NP}_{110110100}, I^{NP}_{11(-1)11(-1)100}$ & $K^{P}_{21}, K^{P}_{22}$ \\
     & $19$ & $93$ & $I^{NP}_{101110100}, I^{NP}_{1(-1)1110100}, I^{NP}_{10111(-1)100},$ & $K^{P}_{23}-K^{P}_{27}$ \\
     &      &      & $I^{NP}_{1(-2)1110100}, I^{NP}_{1(-1)111(-1)100}$ & $$ \\
     & $20$ & $94$ & $I^{NP}_{011110100}$ & $J^{\tilde{A}}_{28}$ \\
     & $21$ & $121$ & $I^{NP}_{100111100}, I^{NP}_{1(-1)0111100}, I^{NP}_{1001111(-1)0},$ & $s \leftrightarrow u$ \\
     &      &       & $I^{NP}_{1(-2)0111100}, I^{NP}_{1(-1)(-1)111100}$ & $$ \\
     & $22$ & $122$ & $I^{NP}_{010111100}, I^{NP}_{(-1)10111100}$ & $J^{\tilde{A}}_{33},J^{\tilde{A}}_{34}$ \\
\hline
\hline
 $6$ & $23$ & $63$ & $I^{NP}_{111111000}, I^{NP}_{111111(-1)00}, I^{NP}_{1111110(-1)0}$ & $J^{\tilde{B}}_{51}, J^{\tilde{B}}_{52}, J^{\tilde{B}}_{53}$ \\
     & $24$ & $95$ & $I^{NP}_{111110100}, I^{NP}_{11111(-1)100}$ & $K^{P}_{29}, K^{P}_{30}$ \\
     & $25$ & $123$ & $I^{NP}_{110111100}, I^{NP}_{11(-1)111100}, I^{NP}_{1101111(-1)0},$ & $$ \\
     &      &       & $I^{NP}_{11011110(-1)}, I^{NP}_{11(-2)111100}, I^{NP}_{11(-1)1111(-1)0},$ & $$ \\
     &      &       & $I^{NP}_{11(-1)11110(-1)}, I^{NP}_{1101111(-2)0}$ & $$ \\
     & $26$ & $126$ & $I^{NP}_{011111100}, I^{NP}_{(-1)11111100}, I^{NP}_{(-2)11111100}$ & $J^{\tilde{A}}_{42}, J^{\tilde{A}}_{43}, J^{\tilde{A}}_{44}$ \\
\hline
\hline
 $7$ & $27$ & $127$ & $I^{NP}_{111111100}, I^{NP}_{1111111(-1)0}, I^{NP}_{1111111(-2)0},$ & $$ \\
     &      &       & $I^{NP}_{11111110(-2)}, I^{NP}_{1111111(-3)0}$ & $$ \\
\hline
\end{tabular}
\end{center}
\caption{As table~\ref{table_planar_master_integrals}, but for the non-planar family.
}
\label{table_nonplanar_master_integrals}
\end{table}
An overview of the master integrals per sector is given in table~\ref{table_nonplanar_master_integrals}.
The corresponding diagrams are shown in appendix~\ref{sect:nonplanar_diagrams}.
Sector $93$ and sector $121$ are related by the symmetry $s \leftrightarrow u$ of the Mandelstam variables.
From table~\ref{table_nonplanar_master_integrals} we see that in the non-planar case only the sectors 
\bq
 \mathrm{id} & \in & \{ 123, 127 \}.
\eq
need to be computed on top of the sectors already known from the planar case or ref.~\cite{Schwanemann:2024kbg}.
The essential complications of this integral family reside in these two sectors. 
Sector $123$ is related to a K3 surface and
sector $127$ is related to a curve of genus $2$.


\section{The filtration-compatible basis}
\label{sect:filtration_basis}

The filtration-compatible basis $J$ is a rational basis
and can be systematically constructed from a geometric order relation in the Laporta algorithm.
If for sub-sectors a filtration-compatible choice of master integrals is already
known, we may recycle these results.
In this section we summarise the most salient features of the filtration-compatible basis $J$
and leave the technical details for the next section.

We first consider the planar topology.
For sectors with
\bq
 \mathrm{id} & \notin & \{ 75, 79, 91, 93, 95, 127 \}
\eq
we recycle the known results from refs.~\cite{Schwanemann:2024kbg,Adams:2018yfj}.
We list all the master integrals for the filtration-compatible basis in appendix~\ref{sect:planar_master_integrals_list}.
It is remarkable that this basis is given by relatively short expressions.
The explicit expressions involve a mixture of dots and irreducible scalar products; hence, it is clear that standard order relations,
which either prioritise dots or irreducible scalar products, will not find this basis.
However, the geometric order relation algorithmically determines such a basis.

The differential equation for the basis $J$ is in Laurent polynomial form, where the powers of $\eps$
are $\eps^j$ with $j \in \{-1,0,1\}$.
For a filtration-compatible differential equation, the Laurent polynomial form is only required on the maximal cut
of each sector; off the maximal cut a rational dependence on $\eps$ is allowed.
For the basis $J$ we have a Laurent polynomial form even beyond the maximal cut. This is achieved by adding
the term
\bq
 - \frac{2}{s} \left( \frac{s+t}{1-2\eps} - t \right)  J^{P}_{17}
\eq
to $J^{P}_{34}$. Without this term, we would have in addition factors of $(1-2\eps)$ in the denominators.
Algorithmically, this term is added in step $2$ of the algorithm of refs.~\cite{e-collaboration:2025frv,Bree:2025tug}.
As this term and similar terms appearing in the definition of $J^{P}_{33}$ and $J^{P}_{34}$ are all rational, we
include them in the definition of the basis $J$. 

We then turn to the non-planar topology.
We list the master integrals for the filtration-compatible basis in appendix~\ref{sect:nonplanar_master_integrals_list}.
The differential equation for the basis $J$ of the non-planar family is in Laurent polynomial form, where the powers of $\eps$
are $\eps^j$ with $j \in \{-2,-1,0,1\}$.

We may compare the disk space required to store the differential equation for the basis $I$ and the basis $J$.
We find for the required disk space
\begin{center}
\begin{tabular}{|l|r|r|}
\hline
 disk space & planar & non-planar \\
\hline
 standard basis $I$ & 3\,534 kB & 116\,428 kB \\
 geometric ordered basis $J$ & 89 kB & 3\,001 kB \\
\hline
\end{tabular}
\end{center}
The absolute numbers are of no particular importance, but the relative factors between the two bases are significant.
The differential equations for the basis $I$ and the basis $J$ contain exactly the same information.
Both differential equations are given by a matrix, whose entries are rational functions in the dimensional regularisation
parameter $\eps$ and the kinematic variables $x$.
However, if the Feynman integrals are evaluated numerically by integrating the differential equation \cite{Hidding:2020ytt,Liu:2022chg,Liu:2017jxz,Liu:2022mfb,Armadillo:2022ugh,Prisco:2025wqs,PetitRosas:2025xhm},
the geometric ordered basis will perform significantly better, as there are smaller expressions to evaluate in every iteration
step.


\section{Geometries and the $\eps$-factorised basis}
\label{sect:eps_factorised_basis}

While it is entirely possible to use the algorithms for the construction of the bases $J$ and $K$ as a black box,
it is nevertheless instructive to understand the inner workings of the algorithms in these concrete examples.
In particular, the non-planar sector $123$, which is related to a K3 surface, exposes a few features, which are worth discussing.
These features are:
\begin{enumerate}
\item The K3 surface is not smooth, i.e. there are points of higher multiplicity.
\item The sector $123$ is not irreducible, but splits into two irreducible blocks.
\item The derivatives with respect to the kinematic variables
of the holomorphic two-form  do not span $\Hgeom^{1,1}$.
\end{enumerate}
We start by introducing the relevant background to address these features.
The $\eps$-factorised basis $K$ is related to the filtration-compatible basis $J$ by a rotation matrix $R_2$:
\bq
 J &= & R_2 K.
\eq
In general, the rotation matrix $R_2$ will contain non-rational functions related to the geometries involved.
We encounter in the double box integrals the following geometries: Points, curves, and surfaces.
We first discuss the geometries involved in the problem.

\subsection{Geometries}
\label{sect:geometries}

\subsubsection{Points}
\label{sect:points}

Geometries consisting of points are the simplest case.
Most differential forms, which can be localised to a point, have a rational residue there.
Some differential forms, which can be localised to a point, have an algebraic residue.
Typically, the algebraic residue is given by a square root.
We encounter two square roots:
\bq
\label{def_square_roots}
 r_2 \; = \; \sqrt{s\left(4m^2+s\right)},
 & &
 r_8 \; = \;
 \sqrt{s \left[-4 tm^4+s\left(s+t\right)^2\right]}.
\eq
The notation (and here in particular the choice of subscripts) follows ref.~\cite{Schwanemann:2024kbg}.
The square root $r_2$ occurs in sector $57$ of the planar topology and in sector $78$ of the non-planar topology.
The square root $r_8$ occurs in sector $63$ of the non-planar topology.

\subsubsection{Curves}
\label{sect:curves}

We describe curves of genus $g$ by the equation
\bq
 C_g & : & y^2 - P_{2g+2}\left(z_0,z_1\right) \; = \; 0,
\eq
in weighted projective space ${\mathbb C}{\mathbb P}^{2}_{1,1,g+1}$
with coordinates $[z_0:z_1:y]$.
The polynomial $P_{2g+2}$ is homogeneous of degree $2g+2$ in $z$.

\subsubsection*{Genus one}

At genus one we encounter six distinct elliptic curves defined by the polynomials
\begin{align}
 P_4^{(a)}
 & = 
 z_1 \left(z_1+\frac{4m^2}{\mu^2}z_0\right)\left[z_1^2+\frac{2\left(m^2+t\right)}{\mu^2}z_0z_1+\frac{\left(m^2-t\right)^2}{\mu^4}z_0^2\right],
 \nonumber \\
 P_4^{(b)}
 & = 
 z_1 \left(z_1+\frac{4m^2}{\mu^2}z_0\right)\left[z_1^2+2\left(\frac{\left(m^2+t\right)}{\mu^2} + \frac{2 m^2 t}{s \mu^2} \right)z_0z_1+\frac{\left(m^2-t\right)^2}{\mu^4}z_0^2\right],
 \nonumber \\
 P_4^{(c)}
 & =  
 z_1^4 
 + 2 \left( \frac{\left(m^2 + t\right)}{\mu^2} + \frac{m^2 t}{s \mu^2} \right) z_0z_1^3
 + \left( \frac{\left(3 m^4 + t^2\right)}{\mu^4} + \frac{2 m^2 t \left(3m^2-t\right)}{s \mu^4} + \frac{m^4 t^2}{s^2 \mu^4} \right) z_0^2z_1^2
 \nonumber \\
 & 
 + 2 \left( \frac{m^2 \left(m^2-t\right)^2}{\mu^6} + \frac{m^4 t \left(m^2-t\right)}{s \mu^6} \right) z_0^3z_1
 + \frac{m^4 \left(m^2-t\right)^2}{\mu^8} z_0^4,
 \nonumber \\
 \tilde{P}_4^{(c)}
 & =  
 z_1^4 
 + 2 \left( \frac{\left(m^2 + t\right)}{\mu^2} - \frac{m^2 t}{\left(s+t\right)\mu^2} \right) z_0z_1^3
 + \left( \frac{\left(3 m^4 + t^2\right)}{\mu^4} - \frac{2 m^2 t \left(3m^2-t\right)}{\left(s+t\right)\mu^4} + \frac{m^4 t^2}{\left(s+t\right)^2\mu^4} \right) z_0^2z_1^2
 \nonumber \\
 & 
 + 2 \left( \frac{m^2 \left(m^2-t\right)^2}{\mu^6} - \frac{m^4 t \left(m^2-t\right)}{\left(s+t\right)\mu^6} \right) z_0^3z_1
 + \frac{m^4 \left(m^2-t\right)^2}{\mu^8} z_0^4,
 \nonumber \\
 P_4^{(d)}
 & = 
 z_1 \left[z_1+\frac{4m^2}{\mu^2}\left(1+ \frac{m^2}{s}\right)z_0\right]\left[z_1^2+2\left(\frac{\left(m^2+t\right)}{\mu^2} + \frac{2 m^2 t}{s \mu^2} \right)z_0z_1+\frac{\left(m^2-t\right)^2}{\mu^4}z_0^2\right],
 \nonumber \\
 P_4^{(e)}
 & = 
 z_1
 \left[z_1+\frac{\left(-s\right)}{\mu^2}z_0\right]
 \left[ z_1^2 + \frac{\left(4 m^2-s\right)}{\mu^2} z_0 z_1 + \frac{4 m^2 \left(m^2-s\right)}{\mu^4} z_0^2 \right].
\end{align}
The curve $\tilde{C}_1^{(c)}$ is related by the substitution $s \leftrightarrow u$ (where $u=-s-t$) to the curve $C_1^{(c)}$.
\begin{table}
\begin{center}
\begin{tabular}{|c||c|c|c|c|c|c|}
\hline
 sector & $C_1^{(a)}$ & $C_1^{(b)}$ & $C_1^{(c)}$ & $\tilde{C}_1^{(c)}$ & $C_1^{(d)}$ & $C_1^{(e)}$ \\
\hline
\hline
 planar     & $73$ & $79$ & $93$ &       & $127$ &       \\
\hline
 non-planar & $73$ & $79$ & $93$ & $121$ &       & $126$ \\
\hline
\end{tabular}
\end{center}
\caption{The association of the elliptic curves with specific sub-sectors.
}
\label{table_curves}
\end{table}
In table~\ref{table_curves} we summarise the association of the curves with specific sectors.

We denote by $\psi_1^{(x)}$ and $\psi_2^{(x)}$
the periods of the elliptic curve $C_1^{(x)}$. 
The Wronskian $W^{(x)}_{m^2}$ is defined by
\bq
 W^{(x)}_{m^2}
 & = &
 \mu^2
 \left(
 \psi^{(x)}_1 \frac{\partial}{\partial m^2} \psi^{(x)}_2
 -
 \psi^{(x)}_2 \frac{\partial}{\partial m^2} \psi^{(x)}_1
 \right).
\eq

\subsubsection*{Genus two}

In the non-planar topology we encounter in addition in the top sector (sector $127$) a curve of genus $2$.
From the loop-by-loop Baikov representation \cite{Frellesvig:2017aai} we find
\bq
 C_2 & : & y^2 - P_6\left(z_0,z_1\right) \; = \; 0,
\eq
with
\bq
\label{genus_two_v1}
 P_6
 & = &
 z_1
 \left[ z_1 + \frac{\left(-s\right)}{\mu^2} z_0 \right]
 \left[ z_1^2 + \frac{\left(4 m^2-s\right)}{\mu^2} z_0 z_1 + \frac{4 m^2 \left(m^2-s\right)}{\mu^4} z_0^2 \right]
 \nonumber \\
 & &
 \times
 \left[ z_1^2 + 2 \left( \frac{\left(m^2+t\right)}{\mu^2} + \frac{2m^2t}{s\mu^2} \right) z_0 z_1 + \frac{\left(m^2-t\right)^2}{\mu^4} z_0^2 \right].
\eq

\subsubsection{Surfaces}
\label{sect:surfaces}

In the non-planar topology we encounter in sector $123$ a surface of complex dimension two, 
given in the loop-by-loop Baikov representation 
by the equation
\bq
 S & : & y^2 - P_6^{(S)}\left(z_0,z_1,z_2\right) \; = \; 0
\eq
in weighted projective space ${\mathbb C}{\mathbb P}^{3}_{1,1,1,3}$
with coordinates $[z_0:z_1:z_2:y]$.
The polynomial $P_6^{(S)}$ is homogeneous of degree $6$ in $z$ and given by
\bq
\label{P6_K3_surface}
 P_6^{(S)}
 & = &
 \left[ z_1^2 + \frac{2\left(sm^2z_0-t \mu^2 z_2\right)}{\left(s+t\right) \mu^2} z_1 
 + \frac{\left(sm^2z_0+t \mu^2 z_2\right)^2}{\left(s+t\right)^2 \mu^4} \right]
 \\
 & &
 \times
 \left[
 \left(z_2+ \frac{m^2}{\mu^2} z_0\right)^2 z_1^2 
 + 2 \frac{m^2}{\mu^2} \left(z_2+ \frac{m^2}{\mu^2} z_0 \right) \left(z_2 - \frac{s}{\mu^2} z_0\right) z_0 z_1
 + \frac{m^4}{\mu^4} \left(z_2 + \frac{s}{\mu^2} z_0 \right)^2 z_0^2
 \right].
 \nonumber
\eq
The polynomial $P_6^{(S)}$ factorises as
\bq
 P_6^{(S)}\left(z_0,z_1,z_2\right)
 & = &
 P_2^{(S)}\left(z_0,z_1,z_2\right) \cdot P_4^{(S)}\left(z_0,z_1,z_2\right),
\eq
where $P_2^{(S)}$ and $P_4^{(S)}$ are homogeneous of degree $2$ and $4$, respectively.
They are given by the square brackets in eq.~(\ref{P6_K3_surface}).
The surface $S$ is not smooth and has points of self-intersection.
It is sufficient to focus on the points with $y=0$.
The remaining variables $z$ correspond to points in projective space: $[z_0:z_1:z_2] \in {\mathbb C}{\mathbb P}^{2}$.
For generic values of the kinematic variables, the varieties defined by the polynomials
$P_2^{(S)}$ and $P_4^{(S)}$ intersect at eight points.
Furthermore, the variety defined by $P_4^{(S)}$ has self-intersections at the points
\bq
 \left[0:1:0 \right] & \mbox{and} & \left[0:0:1\right].
\eq

\subsection{Geometric ordering}

\begin{figure}
\begin{center}
\includegraphics[scale=1.0]{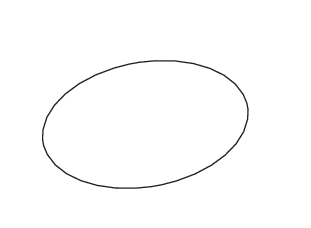}
\hspace*{15mm}
\includegraphics[scale=1.0]{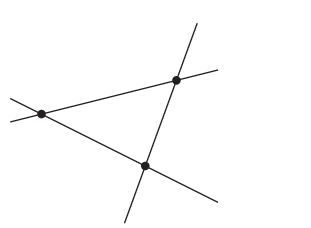}
\end{center}
\caption{
A smooth quadric (left) and the union of three lines (right).
}
\label{fig:quadric_three_lines}
\end{figure}

We use the geometric order relation of refs.~\cite{e-collaboration:2025frv,Bree:2025tug}
within the Laporta algorithm.
Within a sector we order the integrands by
\bq
 (a,w,o,|\mu|,\dots),
\eq
where the dots stand for further criteria needed to distinguish inequivalent integrands.
The quantities appearing in the order relation are defined in ref.~\cite{Bree:2025tug}, most relevant for the discussion here is the
pole order $o$, defined as the maximum of the pole order at individual points of the variety, where the differential form
is singular.
In order to deal with non-smooth varieties, we specify the dots in more detail.
In general, we use for $z \in {\mathbb C}{\mathbb P}^{\NV}$ the refined order relation
\bq
\label{def_laporta_order}
 (a,w,o,|\mu|, d_{\NV-1}, d_{\NV-2}, \dots, d_{2}, d_{1}, \dots ).
\eq
For a surface we have $\NV=2$, and the order relation reduces to
\bq
 (a,w,o,|\mu|, d_{1}, \dots ).
\eq
In order to motivate (and to define) the quantities $d_{\NV-j}$, let us first  
consider the two varieties shown in fig.~\ref{fig:quadric_three_lines}.
The left figure shows a smooth quadric in ${\mathbb C}{\mathbb P}^{2}$,
the right figure shows the union of three lines at generic positions, again in ${\mathbb C}{\mathbb P}^{2}$.
For the quadric, there are no distinguished points, whereas for the union 
of the three lines we have three distinguished points (at the intersections of pairs of lines),
which lie on varieties of codimension two.
In the first case we only have a codimension $1$ sub-variety (the smooth quadric), 
whereas in the second case we have codimension one and two sub-varieties.
Furthermore, the codimension one sub-variety (the union of the three lines) is not smooth.
We will use the pole orders on codimension $j$ sub-varieties 
to distinguish integrands with the same values of $(a,w,o,|\mu|)$.
In detail, we do this as follows:
We denote by $o_{\NV-j}$ (with $j \in \{1,\dots,\NV\}$)
the maximum of the pole order on all generic points of codimension $j$, i.e. points which are not on
varieties of higher codimension.
We set $o_{\NV-j}=0$ if there are no generic points on codimension $j$ sub-varieties.
Clearly, we have that the (overall) pole order is just
\bq
 o & = &
 \max\left(o_{\NV-1}, o_{\NV-2}, \dots, o_{1}, o_{0}\right).
\eq
We set
\bq
 \delta o_{\NV-j} \; = \; o_{\NV-j} - o_{\NV-(j+1)}
 & \mbox{for} &
 j \in \{1,\dots,\NV-1\}.
\eq
We let $\sigma \in S_{\NV-1}$ by a permutation such that for $d_{j} = \delta o_{\sigma(j)}$ we have
\bq
 d_{\NV-1} \; \ge \; d_{\NV-2}\; \ge \; \dots \; \ge \; d_{2} \; \ge \; d_{1}.
\eq
In other words, $d_{\NV-1},d_{\NV-2},\dots,d_{1}$ is the sequence 
obtained from 
$\delta o_{\NV-1}, \delta o_{\NV-2}, \dots, \delta o_{1}$
by ordering these numbers in a non-increasing sequence.
For fixed $o$, the possible values of $d_{\NV-j}$ are bounded:
\bq
 d_{\NV-j} & \in & \left\{ -o, -o+1, \dots, o-1, o \right\}.
\eq
For the case $\NV=2$ we have
\bq
 d_1 & = & \delta o_1 \; = \; o_1 - o_0,
\eq
e.g. the maximum of the pole order at generic points on codimension one varieties minus the maximum of the pole order
on intersection points.
At pole order $o=2$, this will prefer integrands with $(o_1=1,o_0=2)$ over integrands with $(o_1=2,o_0=2)$.

The refinement of the order relation as in eq.~(\ref{def_laporta_order}) will take care of the non-smoothness of the K3 surface.

\subsection{Filtration-compatible transformations}

In this paragraph we define a filtration-compatible transformation.

Let $\Agen^{\NV}$ be the vector space of differential forms
and $\Hgen^{\NV}$ the vector space of twisted cohomology classes (i.e. the vector space of differential forms modulo integration-by-parts
identities).
Following refs.~\cite{e-collaboration:2025frv,Bree:2025tug}, we denote the differential forms by $\differentialform_{\mu_0 \dots \mu_{\ND}}[Q]$.
On $\Agen^{\NV}$ we define
\begin{alignat}{2}
 \differentialform_{\mu_0 \dots \mu_{\ND}}[Q] & \in \Fcomb^{p} \Agen^{\NV} & \quad \mbox{if} & \quad \NV-\absmu \ge p,
\end{alignat}
where $\absmu$ is defined by
\bq
\label{def_mu}
 \left| \mu \right|
 & =
 \sum\limits_{i=0}^{\ND} \mu_i.
\eq
This induces a finite decreasing filtration on the cohomology
\bq
 \emptyset = \Fcomb^{\NV+1} \Hgen^{\NV} \subseteq \Fcomb^{\NV} \Hgen^{\NV} \subseteq  \dots \Fcomb^2 \Hgen^{\NV} \subseteq \Fcomb^1 \Hgen^{\NV} \subseteq \Fcomb^0 \Hgen^{\NV} = \Hgen^{\NV}.
\eq
Let $\differentialform=(\differentialform_1,\dots,\differentialform_{\NF})$ be a vector of differential forms, which represent a basis of $\Hgen^{\NV}$.
We call the differential equation for $\differentialform$ compatible with the $\Fcomb^\bullet$-filtration, if
\bq
\label{F_compatible}
 d \differentialform
 \; = \;
 A\left(\varepsilon,x\right) \differentialform,
 & &
 A_{ij}\left(\varepsilon,x\right)
 \; = \;
 \sum\limits_{k=-(\absmu_i-\absmu_j)}^1
 \varepsilon^k A^{(k)}_{ij}\left(x\right).
\eq
A filtration-compatible transformation is a basis change that preserves the $\Fcomb^\bullet$-compatible differential equation.

To give an example, consider the case where
\bq
 \emptyset = \Fcomb^{3} \Hgen^{2} \subseteq \Fcomb^{2} \Hgen^{2} \subseteq  \Fcomb^1 \Hgen^{2} \subseteq \Fcomb^0 \Hgen^{2} = \Hgen^{2}
\eq
and
\bq
 \Fcomb^{2} \Hgen^{2} & = & \left\langle \differentialform_1 \right\rangle,
 \nonumber \\
 \Fcomb^{1} \Hgen^{2} & = & \left\langle \differentialform_1, \differentialform_2 \right\rangle,
 \nonumber \\
 \Fcomb^{0} \Hgen^{2} & = & \left\langle \differentialform_1, \differentialform_2, \differentialform_3 \right\rangle.
\eq
A filtration-compatible transformation is of the form
\bq
 \differentialform_1' & = & c_{11}^{(0)} \differentialform_1,
 \nonumber \\
 \differentialform_2' & = & \left( \frac{c_{21}^{(-1)}}{\eps} + c_{21}^{(0)} \right) \differentialform_1 + c_{22}^{(0)} \differentialform_2,
 \nonumber \\
 \differentialform_3' & = & \left( \frac{c_{31}^{(-2)}}{\eps^2} + \frac{c_{31}^{(-1)}}{\eps} + c_{31}^{(0)} \right) \differentialform_1 + \left( \frac{c_{32}^{(-1)}}{\eps} + c_{32}^{(0)} \right) \differentialform_2 + c_{33}^{(0)} \differentialform_3,
\eq
with $c_{11}^{(0)} \cdot c_{22}^{(0)} \cdot c_{33}^{(0)} \neq 0$ and $c_{ij}^{(k)}$ independent of $\eps$.

\subsection{The planar case}

In the planar case there are only five sectors, whose master integrals are transformed in going from the 
filtration-compatible basis $J$ to the $\eps$-factorised basis $K$. These are the sectors
\bq
 73, \; 57, \; 79, \; 93, \; 127.
\eq
All other master integrals are the same in the two bases.
The sector $57$ is related to the square root $r_2$, the four other sectors are each related to one elliptic curve ($C_1^{(a)}, C_1^{(b)}, C_1^{(c)}, C_1^{(d)}$).
In the following we denote by $\mathbf{D^-}$ the dimensional shift operator $D \rightarrow (D-2)$.
The expressions for the master integrals of these five sectors are still simple enough in order to write them down
explicitly. They read: 
\begin{alignat}{2}
 \mbox{Sector 73:} \;\;\;\; &
 K^{P}_{6}
 & = \;\; & 
 \eps^2 \frac{\pi}{\psi^{(a)}_1} \; \mathbf{D^-} I^{P}_{100100100},
 \nonumber \\
 &
 K^{P}_{7}
 & = \;\; & 
 \frac{\left(\psi^{(a)}_1\right)^2 \mu^2}{2\pi i \eps W^{(a)}_{m^2}} \frac{\partial}{\partial m^2} K^{P}_{6}
 + F^{P}_{7,6} K^{P}_{6}, 
 \nonumber \\
 \mbox{Sector 57:} \;\;\;\; &
 K^{P}_{12}
 & = \;\; & 
 \eps^2 \left(\frac{r_2}{\mu^2}\right) 
 \left[\left(\frac{-s}{\mu^2}\right) I^{P}_{200121000} + \frac{\eps}{2(1+2\eps)} \left(\frac{\mu^2}{m^2}\right) I^{P}_{200200000}\right],
 \nonumber \\
 &
 K^{P}_{13}
 & = \;\; & 
 \eps^3 \left(\frac{-s}{\mu^2}\right) I^{P}_{200111000},
 \nonumber \\
 \mbox{Sector 79:} \;\;\;\; &
 K^{P}_{18}
 & = \;\; & 
 \eps^3 \frac{\pi}{\psi^{(b)}_1} \left(\frac{-s}{\mu^2}\right) I^{P}_{111200100},
 \nonumber \\
 &
 K^{P}_{19}
 & = \;\; & 
 \eps^3 \left(1-2\eps\right) \left(\frac{-s}{\mu^2}\right) I^{P}_{111100100}
  + F^{P}_{19,18} K^{P}_{18}, 
 \nonumber \\
 &
 K^{P}_{20}
 & = \;\; & 
 \frac{\left(\psi^{(b)}_1\right)^2 \mu^2}{2\pi i \eps W^{(b)}_{m^2}} \frac{\partial}{\partial m^2} K^{P}_{18}
 + F^{P}_{20,19} \left( K^{P}_{19} - \frac{2}{3} K^{P}_{14} - \frac{2}{3} K^{P}_{8} \right)
 + F^{P}_{20,18} K^{P}_{18}
 \nonumber \\
 & & &
 + F^{P}_{20,12} K^{P}_{12}
 + F^{P}_{20,6} K^{P}_{6}, 
 \nonumber \\
 \mbox{Sector 93:} \;\;\;\; &
 K^{P}_{23}
 & = \;\; & 
 \eps^3 \frac{\pi}{\psi^{(c)}_1} \left(\frac{-s}{\mu^2}\right) I^{P}_{101210100},
 \nonumber \\
 &
 K^{P}_{24}
 & = \;\; & 
 \eps^4 \left(\frac{-s-t}{\mu^2}\right) I^{P}_{101110100},
 \nonumber \\
 &
 K^{P}_{25}
 & = \;\; & 
 \eps^3 \left(\frac{-s-t}{\mu^2}\right) \left(\frac{m^2}{\mu^2}\right) I^{P}_{101110200}
 + F^{P}_{25,23} K^{P}_{23},
 \nonumber \\
 &
 K^{P}_{26}
 & = \;\; & 
 \eps^3 \left(\frac{-s}{\mu^2}\right) \left(\frac{m^2}{\mu^2}\right) \left( I^{P}_{101120100} + I^{P}_{101110200} \right)
 + F^{P}_{26,23} K^{P}_{23},
 \nonumber \\
 &
 K^{P}_{27}
 & = \;\; & 
 \frac{\left(\psi^{(c)}_1\right)^2 \mu^2}{2\pi i \eps W^{(c)}_{m^2}} \frac{\partial}{\partial m^2} K^{P}_{23}
 + F^{P}_{27,26} \left( K^{P}_{26} - 5 K^{P}_{25} + 6 K^{P}_{24} + K^{P}_{14} - \frac{1}{3} K^{P}_{10} - \frac{5}{3} K^{P}_{9} 
 \right. \nonumber \\
 & & & \left.
 - \frac{13}{4} K^{P}_{5}+ \frac{9}{4} K^{P}_{4} + K^{P}_{1} \right)
 + F^{P}_{27,23} K^{P}_{23}
 + F^{P}_{27,6} K^{P}_{6},
 \nonumber \\
 \mbox{Sector 127:} \;\;\;\; &
 K^{P}_{32}
 & = \;\; & 
 \eps^4 \frac{\pi}{\psi^{(d)}_1} \left(\frac{s^2}{\mu^4}\right) I^{P}_{111111100},
 \nonumber \\
 &
 K^{P}_{33}
 & = \;\; & 
 \eps^4 \left(\frac{s^2}{\mu^4}\right) I^{P}_{1111111(-1)0}
 + F^{P}_{33,32} K^{P}_{32}
 - \frac{2m^2+s}{m^2-t} K^{P}_{29},
 \nonumber \\
 &
 K^{P}_{34}
 & = \;\; & 
 \eps^4 \left(\frac{-s}{\mu^2}\right) \left( I^{P}_{1111111(-1)(-1)} + 2 \frac{\left(m^2-t\right)}{\mu^2} I^{P}_{1111111(-1)0} \right)
 + F^{P}_{34,32} K^{P}_{32}
 \nonumber \\
 & & & 
 - \frac{t}{s} K^{P}_{31}
 - \frac{2\left(2m^2\left(s+t\right)+st\right)}{s^2} K^{P}_{28}
 - \frac{s}{t} K^{P}_{21}
 - \frac{2}{s} \left( \frac{s+t}{1-2\eps} - t \right)  K^{P}_{17}
 + \frac{4t}{s} K^{P}_{16},
 \nonumber \\
 &
 K^{P}_{35}
 & = \;\; & 
 \frac{\left(\psi^{(d)}_1\right)^2 \mu^2}{2\pi i \eps W^{(d)}_{m^2}} \frac{\partial}{\partial m^2} K^{P}_{32}
 + F^{P}_{35,34} \left( K^{P}_{34} - \frac{1}{2} K^{P}_{31} + K^{P}_{30} + K^{P}_{29} - K^{P}_{28} + \frac{1}{2} K^{P}_{26}
 \right. \nonumber \\
 & & & \left.
 - \frac{3}{2} K^{P}_{25} 
 + 3 K^{P}_{24} - \frac{1}{2} K^{P}_{22} - K^{P}_{19} + \frac{3}{2} K^{P}_{17} + K^{P}_{16} + K^{P}_{15} + \frac{3}{2} K^{P}_{14} + 4 K^{P}_{13} - \frac{17}{6} K^{P}_{10}
 \right. \nonumber \\
 & & & \left. 
 - \frac{1}{6} K^{P}_{9} 
 + 2 K^{P}_{8} - \frac{1}{8} K^{P}_{5} + \frac{1}{8} K^{P}_{4} \right)
 + F^{P}_{35,32} K^{P}_{32}
 + F^{P}_{35,23} K^{P}_{23}
 + F^{P}_{35,18} K^{P}_{18}.
\end{alignat}
By going from the filtration-compatible basis $J$ to the $\eps$-factorised basis $K$, we introduce auxiliary functions.
Some of these auxiliary functions are rather simple, for example, the square root $r_2$ related to the sector $57$.
The remaining four sectors are each associated with an elliptic curve.
The first master integral of each of these sectors is normalised by a period of the elliptic curve.
This introduces the transcendental functions
\bq
 \psi^{(a)}_1, \; \psi^{(b)}_1, \; \psi^{(c)}_1, \; \psi^{(d)}_1.
\eq
The Wronskians
\bq
 W^{(a)}_{m^2}, \; W^{(b)}_{m^2}, \; W^{(c)}_{m^2}, \; W^{(d)}_{m^2}
\eq
are rational functions in the kinematic variables and can be determined rather easily from the first-order differential equation they satisfy.
There are eight additional auxiliary functions, which are determined by differential equations.
These are the auxiliary functions
\bq
 F^{P}_{19,18},
 F^{P}_{20,12},
 F^{P}_{20,6},
 F^{P}_{25,23},
 F^{P}_{27,6},
 F^{P}_{33,32},
 F^{P}_{35,23},
 F^{P}_{35,18},
\eq
The remaining auxiliary functions are determined by algebraic relations, for example
\bq
 F^{P}_{7,6}
 & = &
 \frac{\left(\psi^{(a)}_1\right)^2 \mu^2}{2\pi i W^{(a)}_{m^2}}
 \left( \frac{1}{2 m^2} + \frac{1}{\left(m^2-t\right)} + \frac{9}{\left(9m^2-t\right)} \right),
 \nonumber \\
 F^{P}_{20,19}
 & = &
 - \frac{3}{8} F^{P}_{19,18}
 + \frac{3}{8} 
   \left( \frac{\psi^{(b)}_1}{\pi} \right)
   \frac{\left(9 m^4 s - 16 m^4 t - 10 m^2 st + s t^2\right)}{\left(3 m^2 s - 4 m^2 t - 3 s t\right) \mu^2},
 \nonumber \\
 F^{P}_{20,18}
 & = &
 \frac{3}{16} \left( F^{P}_{19,18} \right)^2
 - \frac{3}{8} 
   \left( \frac{\psi^{(b)}_1}{\pi} \right) F^{P}_{19,18}
   \frac{\left(9 m^4 s - 16 m^4 t - 10 m^2 st + s t^2\right)}{\left(3 m^2 s - 4 m^2 t - 3 s t\right) \mu^2}
 \nonumber \\
 & &
 - \frac{1}{16} 
   \left( \frac{\psi^{(b)}_1}{\pi} \right)^2
   \frac{P_{20,18}}{\left(3 m^2 s - 4 m^2 t - 3 s t\right) s \mu^4},
\eq
where
\bq
 P_{20,18}
 & = &
 108m^8s-192m^8t+9m^6s^2-168m^6st+128m^6t^2-51m^4s^2t+188m^4st^2
 \nonumber \\
 & &
 +43m^2s^2t^2-s^2t^3.
\eq
These algebraic relations can systematically be obtained with the algorithm given in ref.~\cite{Bree:2026qww}.

\subsection{The non-planar case}

In the non-planar case we only have two new sectors, which
need to be computed on top of the sectors already known from the planar case or ref.~\cite{Schwanemann:2024kbg}.
These are the sectors $127$ and $123$.
The first one corresponds to a genus two curve, the second one to a K3 surface.
It is instructive to discuss these two sectors in detail.

\subsubsection{Sector $127$}

We start with sector $127$.
The geometry of this sector is related to a curve of genus two.
This sector is rather straightforward and below we specify how the various quantities of the 
algorithms of refs.~\cite{e-collaboration:2025frv,Bree:2025tug} work out for this sector.
We follow the notation of ref.~\cite{Bree:2025tug}.

The sector $127$ has five master integrals.
We consider the loop-by-loop Baikov representation for sector $127$.
Taking the loop with loop momentum $k_2$ as the inner loop, we obtain
\bq
 e^{2 \eps \Eulerconstant} 
 \left(\mu^2\right)^{3+2\eps}
 \int\limits_{{\mathcal C}_{\mathrm{maxcut}}}
 \frac{d^Dk_1}{i \pi^{2-\eps}}
 \frac{d^Dk_2}{i \pi^{2-\eps}}
 \frac{1}{\sigma^{NP}_1 \dots \sigma^{NP}_7}
 & = &
 \prebaikov
 \int \frac{dz_1}{\left(2\pi i\right)}
 \left. U\left(z_0,z_1\right) \right|_{z_0=1},
\eq
where
\bq
 z_1 & = & \frac{\sigma^{NP}_8+m^2-t}{\mu^2}.
\eq
The prefactor is given by
\bq
 \prebaikov
 & = &
 \frac{2^{6+4\eps} \pi^{5} e^{2 \eps \Eulerconstant}}{\Gamma\left(\frac{1}{2}-\eps\right)^2} 
 \left( \frac{s}{\mu^2} \right)^{-1}
 \left( \frac{t}{\mu^2} \right)^{\eps}
 \left( \frac{s+t}{\mu^2} \right)^{\eps}.
\eq
The twist function (in projective space ${\mathbb C}{\mathbb P}^1$) is given by
\bq
\label{U_twist_127}
 U\left(z_0,z_1\right)
 & = &
 P_0^{4\eps}
 P_1^{-\frac{1}{2}}
 P_2^{-\frac{1}{2}}
 P_3^{-\frac{1}{2}-\eps}
 P_4^{-\frac{1}{2}-\eps},
\eq
where the individual polynomials are given by
\bq
 P_0
 & = &
 z_0,
 \nonumber \\
 P_1 
 & = & 
 z_1,
 \nonumber \\
 P_2 
 & = & 
 z_1 + \left( \frac{-s}{\mu^2} \right) z_0,
 \nonumber \\
 P_3 
 & = & 
 z_1^2 + 2 \left[ \frac{\left(m^2+t\right)}{\mu^2} + \frac{2m^2t}{s\mu^2} \right] z_0 z_1 + \frac{\left(m^2-t\right)^2}{\mu^4} z_0^2,
 \nonumber \\
 P_4 
 & = & 
 z_1^2 + \left( \frac{4 m^2-s}{\mu^2} \right) z_0 z_1 + \frac{4 m^2 \left(m^2-s\right)}{\mu^4} z_0^2.
\eq
The twist function is minimal, i.e. the $\eps^0$-terms of the exponents are either
$0$ or $-\frac{1}{2}$. 
The $\eps^0$-terms of the exponents in the twist function in eq.~(\ref{U_twist_127}) divide the polynomials into two sets.
We have
\bq
 I_{\mathrm{even}}^0
 \; = \; 
 \left\{ 0 \right\},
 \;\;\;\;\;\;
 I_{\mathrm{odd}}^0
 \; = \; 
 \left\{ 1,2,3,4 \right\},
 \;\;\;\;\;\;
 I_{\mathrm{all}}^0 \; = \; I_{\mathrm{even}}^0 \cup I_{\mathrm{odd}}^0.
\eq
It is easy to see that with
\bq
 \preabs
 & = &
 \eps^4
 \left( \frac{-s}{\mu^2} \right)
\eq
the product $\prebaikov \cdot \preabs$ is of uniform transcendental weight zero.
Following refs.~\cite{e-collaboration:2025frv,Bree:2025tug}, we consider the integrands
\bq
\label{def_input_data}
 \differentialform_{\mu_0 \mu_1 \mu_2 \mu_3 \mu_4}\left[Q\right]
 & = &
 \prebaikov \;
 \preabs \;\prerel \; \preclutch \;
 U\left(z\right) \hat{\Phi}_{\mu_0 \mu_1 \mu_2 \mu_3 \mu_4}\left[Q\right]
 \eta,
\eq
with
\bq
 \hat{\Phi}_{\mu_0 \mu_1 \mu_2 \mu_3 \mu_4}\left[Q\right]
 & = &
 \frac{Q}{\prod\limits_{i \in I_{\mathrm{all}}^0} \Divisor_i^{\mu_i}}.
\eq
The twist function is homogeneous of degree $(-3)$, hence the polynomial $Q$ needs to be homogeneous of degree
\bq
 \deg Q 
 & = & 1 + \mu_0 + \mu_1 + \mu_2 + 2 \mu_3 + 2 \mu_4.
\eq
We have
\bq
 \dim V^1 \; = \; \dim \Hgen^1 \; = \; 5,
\eq
hence there is an isomorphism $\iota : V^1 \rightarrow \Hgen^1$ between $V^1$ and $\Hgen^1$.
The decomposition of $V^1$ (or $\Hgen^1$) with respect to $(W_\bullet,\Fgeom^\bullet)$ is
\begin{center}
\begin{axopicture}(280,140)(0,0)
\Text(110,60)[c]{$2$}
\Text(150,60)[c]{$2$}
\Text(130,80)[c]{$1$}
\DashLine(30,70)(260,70){6}
\DashLine(30,90)(260,90){6}
\Text(253,60)[c]{$W_1$}
\Text(253,80)[c]{$W_2$}
\Line(260,70)(260,64)
\Line(260,90)(260,84)
\DashLine(120,10)(220,110){3}
\DashLine(80,10)(180,110){3}
\Text(110,20)[c]{$\Fgeom^0$}
\Text(70,20)[c]{$\Fgeom^1$}
\Line(120,10)(117,10)
\Line(80,10)(77,10)
\end{axopicture}
\end{center}
$\Hgeom^{1,0}$ is generated by two holomorphic one-forms, which we may take as
\bq
 \differentialform_{00000}\left[z_0\right]
 & = &
 \iota\left( \eps^4 \left( \frac{-s}{\mu^2} \right) I^{NP}_{111111100} \right),
 \nonumber \\
 \differentialform_{00000}\left[z_1\right]
 & = &
 \iota\left( \eps^4 \left( \frac{-s}{\mu^2} \right) \left( I^{NP}_{1111111\left(-1\right)0} + \frac{m^2-t}{\mu^2} I^{NP}_{111111100} \right) \right).
\eq
$\Hgeom^{1,1}$ is generated by
\bq
\lefteqn{
 \differentialform_{10000}\left[z_1^2\right]
 = } & &
 \\
 & &
 \iota\left( 4 \eps^4 \left( 
                            \frac{-s}{\mu^2} \right) \left( I^{NP}_{1111111\left(-2\right)0}
                            + 2 \frac{\left(m^2-t\right)}{\mu^2} I^{NP}_{1111111\left(-1\right)0}
                            + \frac{\left(m^2-t\right)^2}{\mu^4} I^{NP}_{111111100} 
                      \right) \right).
 \nonumber
\eq
$\Hgeom^{0,1}$ is generated by
\bq
 \frac{m^2}{\eps} \frac{\partial}{\partial m^2} \differentialform_{00000}\left[z_0\right]
 & = &
 \iota\left( \eps^3 \frac{\left(-s\right) m^2}{\mu^2} \frac{\partial}{\partial m^2} I^{NP}_{111111100} \right),
 \nonumber \\
 \frac{m^2}{\eps} \frac{\partial}{\partial m^2} \differentialform_{00000}\left[z_1\right]
 & = &
 \iota\left( \eps^3 \frac{\left(-s\right) m^2}{\mu^2} \frac{\partial}{\partial m^2} \left( I^{NP}_{1111111\left(-1\right)0} + \frac{m^2-t}{\mu^2} I^{NP}_{111111100} \right) \right).
\eq
Thus we obtain the intermediate basis
\bq
\label{def_J_NP_63_67}
 J^{NP}_{63}
 & = & 
 \eps^4 \left( \frac{-s}{\mu^2} \right) I^{NP}_{111111100},
 \nonumber \\
 J^{NP}_{64}
 & = & 
 \eps^4 \left( \frac{-s}{\mu^2} \right) \left( I^{NP}_{1111111\left(-1\right)0} + \frac{m^2-t}{\mu^2} I^{NP}_{111111100} \right),
 \nonumber \\
 J^{NP}_{65}
 & = & 
 4 \eps^4 \left( 
                            \frac{-s}{\mu^2} \right) \left( I^{NP}_{1111111\left(-2\right)0}
                            + 2 \frac{\left(m^2-t\right)}{\mu^2} I^{NP}_{1111111\left(-1\right)0}
                            + \frac{\left(m^2-t\right)^2}{\mu^4} I^{NP}_{111111100} 
                      \right),
 \nonumber \\
 J^{NP}_{66}
 & = & 
 \eps^3 \frac{\left(-s\right) m^2}{\mu^2} \frac{\partial}{\partial m^2} I^{NP}_{111111100},
 \nonumber \\
 J^{NP}_{67}
 & = & 
 \eps^3 \frac{\left(-s\right) m^2}{\mu^2} \frac{\partial}{\partial m^2} \left( I^{NP}_{1111111\left(-1\right)0} + \frac{m^2-t}{\mu^2} I^{NP}_{111111100} \right).
\eq
With respect to the $\Fcomb$-filtration, the graded parts are generated by
\bq
 \mathrm{Gr}^{1}_{\Fcomb} V^1
 \; = \;
 \left\langle
  J^{NP}_{63}, J^{NP}_{64}
 \right\rangle,
 & &
 \mathrm{Gr}^{0}_{\Fcomb} V^1
 \; = \;
 \left\langle
  J^{NP}_{65}, J^{NP}_{66}, J^{NP}_{67}
 \right\rangle.
\eq
The differential equation on the maximal cut is compatible with the $\Fcomb$-filtration, 
the lowest degrees in $\eps$ of the entries of the connection matrix $A$ for the basis $J$ defined in eq.~(\ref{def_J_NP_63_67}) are
\bq
 \left( \begin{array}{rr|rrr}
  0 & 0 & 1 & 1 & 1 \\
  0 & 0 & 1 & 1 & 1 \\
 \hline
  0 & 0 & 1 & 1 & 1 \\
  -1 & -1 & 0 & 0 & 0 \\
  -1 & -1 & 0 & 0 & 0 \\
 \end{array} \right).
\eq

\subsubsection{Sector $123$}

We now consider sector $123$. 
The geometry of this sector is related to a K3 surface.
This sector is significantly more involved.
The complications are related to the facts that the geometry is not smooth,
that the sector is not irreducible and that 
the derivatives with respect to the kinematic variables
of the holomorphic two-form  do not span $\Hgeom^{1,1}$.

\subsubsection*{Basic definitions}

The sector $123$ has eight master integrals.
We consider the loop-by-loop Baikov representation for sector $123$.
Taking the loop with loop momentum $k_2$ as the inner loop, we obtain
\bq
 e^{2 \eps \Eulerconstant} 
 \left(\mu^2\right)^{2+2\eps}
 \int\limits_{{\mathcal C}_{\mathrm{maxcut}}}
 \frac{d^Dk_1}{i \pi^{2-\eps}}
 \frac{d^Dk_2}{i \pi^{2-\eps}}
 \frac{\sigma^{NP}_3}{\sigma^{NP}_1 \dots \sigma^{NP}_7}
 & = &
 \prebaikov
 \int \frac{dz_1}{\left(2\pi i\right)} \frac{dz_2}{\left(2\pi i\right)}
 \left. U\left(z_0,z_1,z_2\right) \right|_{z_0=1},
\eq
where
\bq
 z_1 \; = \; \frac{\sigma^{NP}_8+m^2-t}{\mu^2},
 & & 
 z_2 \; = \; \frac{-\sigma^{NP}_3+\sigma^{NP}_8+m^2-s-t}{\mu^2}.
\eq
The prefactor is given by
\bq
 \prebaikov
 & = &
 \frac{2^{6+4\eps} \pi^{5} e^{2 \eps \Eulerconstant}}{\Gamma\left(\frac{1}{2}-\eps\right)^2} 
 \left( \frac{s}{\mu^2} \right)^{2\eps}
 \left( \frac{t}{\mu^2} \right)^{\eps}
 \left( \frac{s+t}{\mu^2} \right)^{-1-\eps}.
\eq
The twist function (in projective space ${\mathbb C}{\mathbb P}^2$) is given by
\bq
\label{U_twist_123}
 U\left(z_0,z_1,z_2\right)
 & = &
 P_0^{4\eps}
 P_1^{\eps}
 P_2^{\eps}
 P_3^{-\frac{1}{2}-\eps}
 P_4^{-\frac{1}{2}-\eps},
\eq
where the individual polynomials are given by
\bq
 P_0
 & = &
 z_0,
 \\
 P_1 
 & = & 
 z_1,
 \nonumber \\
 P_2 
 & = & 
 z_2,
 \nonumber \\
 P_3 
 & = & 
 z_1^2 + \frac{2\left(sm^2z_0-t \mu^2 z_2\right)}{\left(s+t\right) \mu^2} z_1 
 + \frac{\left(sm^2z_0+t \mu^2 z_2\right)^2}{\left(s+t\right)^2 \mu^4}
 \nonumber \\
 P_4 
 & = & 
 \left(z_2+ \frac{m^2}{\mu^2} z_0\right)^2 z_1^2 
 + 2 \frac{m^2}{\mu^2} \left(z_2+ \frac{m^2}{\mu^2} z_0 \right) \left(z_2 - \frac{s}{\mu^2} z_0\right) z_0 z_1
 + \frac{m^4}{\mu^4} \left(z_2 + \frac{s}{\mu^2} z_0 \right)^2 z_0^2.
 \nonumber
\eq
The twist function is minimal.
We have
\bq
 I_{\mathrm{even}}^0
 \; = \; 
 \left\{ 0,1,2 \right\},
 \;\;\;\;\;\;
 I_{\mathrm{odd}}^0
 \; = \; 
 \left\{ 3,4 \right\},
 \;\;\;\;\;\;
 I_{\mathrm{all}}^0 \; = \; I_{\mathrm{even}}^0 \cup I_{\mathrm{odd}}^0.
\eq
It is easy to see that with
\bq
 \preabs
 & = &
 \eps^4
 \left( \frac{-s-t}{\mu^2} \right)
\eq
the product $\prebaikov \cdot \preabs$ is of uniform transcendental weight zero.
We consider integrands of the form
\bq
 \differentialform_{\mu_0 \mu_1 \mu_2 \mu_3 \mu_4}\left[Q\right]
 & = &
 \prebaikov \;
 \preabs \;\prerel \; \preclutch \;
 U\left(z\right) \hat{\Phi}_{\mu_0 \mu_1 \mu_2 \mu_3 \mu_4}\left[Q\right]
 \eta,
\eq
with
\bq
 \hat{\Phi}_{\mu_0 \mu_1 \mu_2 \mu_3 \mu_4}\left[Q\right]
 & = &
 \frac{Q}{\prod\limits_{i \in I_{\mathrm{all}}^0} \Divisor_i^{\mu_i}}.
\eq
The twist function is homogeneous of degree $(-3)$, hence the polynomial $Q$ needs to be homogeneous of degree
\bq
 \deg Q 
 & = & \mu_0 + \mu_1 + \mu_2 + 2 \mu_3 + 4 \mu_4.
\eq
We denote by $V^2$ the vector space of Feynman integrals on the maximal cut and by $H^2$ the vector space
of the twisted cohomology classes.
We have
\bq
 \dim V^2 \; = \; 8,
 & &
 \dim \Hgen^2 \; = \; 12.
\eq
hence the mapping $\iota : V^2 \rightarrow \Hgen^2$ is injective, but not surjective.
We will later see that this is due to super-sectors.

In the following we will work with three different bases for $V^2$ and $\Hgen^2$. 
To guide the reader, we briefly lay out the conventions for our notation: 
We denote by $\tilde{I}$ a rational basis of $V^2$, and by $\tilde{\differentialform}$ a rational basis of $\Hgen^2$,
characterised by the property that the mapping between the spaces $V^2$ and $\Hgen^2$ is trivial.
We do not require that these bases are filtration-compatible, the main purpose of these two bases is that we can easily convert
between $V^2$ and $\Hgen^2$ and vice versa.
We denote by $\differentialform'$ the rational filtration-compatible basis of $\Hgen^2$ constructed with the 
geometric order relation and by $J'$ the corresponding basis of $V^2$.
We denote by $J$ a rational filtration-compatible basis of $V^2$, obtained through a 
rational filtration-compatible transformation from $J'$, with the additional property that it is decomposed into 
irreducible sub-spaces.
We denote by $\differentialform$ the corresponding basis of $\Hgen^2$, obtained from the image of the map
$\iota : V^2 \rightarrow \Hgen^2$ and supplemented by the basis of the super-sectors.
We only need to specify the bases $\tilde{I}$, $J$, $\tilde{\differentialform}$
and $\differentialform'$.
The bases $J'$ and $\differentialform$ follow easily from the mapping between
$V^2$ and $\Hgen^2$.

\subsubsection*{The filtration-compatible basis in twisted cohomology}

\begin{figure}
\begin{center}
\includegraphics[scale=1.0]{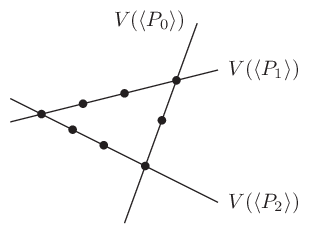}
\end{center}
\caption{
A sketch of the $1$-skeleton and the $0$-skeleton.
}
\label{fig:moeller_sector_123_skeleton}
\end{figure}

We start with the construction of a rational filtration-compatible basis of $\Hgen^2$, following step $1$ of 
refs.~\cite{e-collaboration:2025frv,Bree:2025tug}.
We have three even polynomials, $P_0$, $P_1$ and $P_2$, 
on which we may localise.
If we localise on any one of them, $P_3$ and $P_4$ become perfect squares
and we may localise further.
We find eight points, where we may take two consecutive non-zero residues.
To each point we associate a differential form, which has a non-zero residue at this point
and corresponds to a master integrand at this point.
The simplest differential forms according to our ordering criteria are
\bq
\label{example_123_masters_on_points}
 \left[ 0:0:1 \right] & : & \differentialform_{10000}\left[z_2\right],
 \nonumber \\
 \left[ 0:1:0 \right] & : & \differentialform_{10000}\left[z_1\right],
 \nonumber \\
 \left[ 1:0:0 \right] & : & \differentialform_{01100}\left[z_0^2\right],
 \nonumber \\
 \left[ 0:t:s+t \right] & : & \differentialform_{10000}\left[z_2\right],
 \nonumber \\
 \left[ \mu^2 t:0: -s m^2 \right] & : & \differentialform_{01000}\left[z_0\right],
 \nonumber \\
 \left[ \mu^2:0:-s \right] & : & \differentialform_{01000}\left[z_0\right],
 \nonumber \\
 \left[ \mu^2\left(s+t\right):-s m^2:0 \right] & : & \differentialform_{00100}\left[z_0\right],
 \nonumber \\
 \left[ \mu^2:s:0 \right] & : & \differentialform_{00100}\left[z_0\right].
\eq
In dimension one we have three localisations, corresponding to the three even polynomials
$P_0$, $P_1$ and $P_2$.
Possible bases for each of these localisations are
\bq
\label{example_123_masters_on_curves}
 \langle P_0 \rangle & : & \differentialform_{10000}\left[z_2\right],
 \nonumber \\
 \langle P_1 \rangle & : & \differentialform_{01000}\left[z_0\right], \differentialform_{01000}\left[z_2\right],
 \nonumber \\
 \langle P_2 \rangle & : & \differentialform_{00100}\left[z_0\right], \differentialform_{00100}\left[z_1\right].
\eq
Note that we have $\absmu=1$ for all basis integrands.
The $1$-skeleton and the $0$-skeleton of sector $123$ are sketched in fig.~\ref{fig:moeller_sector_123_skeleton}.
We now consider the merge procedure:
The dimension one localisations intersect at three points,
$[ 0:0:1 ]$, $[ 0:1:0 ]$ and $[ 1:0:0 ]$.
We obtain one equation from the merge procedure.

There is no equation from the intersection at the point $[0:0:1]$, as the master integrand
$\differentialform_{10000}[z_2]$ has a residue on $V(\langle P_0 \rangle)$, but not on $V(\langle P_1 \rangle)$.
Note that the differential form $\differentialform_{11000}[z_2^2]$ has residues on $V(\langle P_0 \rangle)$
and $V(\langle P_1 \rangle)$, but it is not a master integrand according to our order relation on 
the point $[0:0:1] = V(\langle P_0, P_1 \rangle)$.

Similarly, there is no equation from the intersection at the point $[0:1:0]$, as the master integrand
$\differentialform_{10000}[z_1]$ has a residue on $V(\langle P_0 \rangle)$, but not on $V(\langle P_2 \rangle)$.
Again, the differential form $\differentialform_{10100}[z_1^2]$ has residues on $V(\langle P_0 \rangle)$ and 
$V(\langle P_2 \rangle)$, but it is not a master integrand according to our order relation on 
the point $[0:1:0] = V(\langle P_0, P_2 \rangle)$.

There is one equation from the intersection at the point $[1:0:0]$.
The master integrand $\differentialform_{01100}\left[z_0^2\right]$ at the point $[1:0:0]$
has residues on $V(\langle P_1 \rangle)$ and $V(\langle P_2 \rangle)$.
The merge equation will eliminate one of the integrands listed in eq.~(\ref{example_123_masters_on_curves}), say 
$\differentialform_{00100}\left[z_1\right]$.

After merging, we are left with four master integrands at weight four, which we may take as
\bq
\label{sector_123_basis_2_2}
 \differentialform_{10000}\left[z_2\right],
 \;
 \differentialform_{01000}\left[z_0\right],
 \;
 \differentialform_{01000}\left[z_2\right],
 \;
 \differentialform_{00100}\left[z_0\right]
\eq
There are no master integrands at weight three.
We then turn to weight two and analyse the varieties defined by the odd polynomials $P_3$ and $P_4$.
The variety $V(\langle P_3\rangle)$ is smooth and intersects the variety $V(\langle P_4 \rangle)$ at eight points
with normal crossings.
On the other hand, the variety $V(\langle P_4 \rangle)$ is singular with self-intersections at the points
$[0:1:0]$ and $[0:0:1]$.
\begin{figure}
\begin{center}
\includegraphics[scale=1.0]{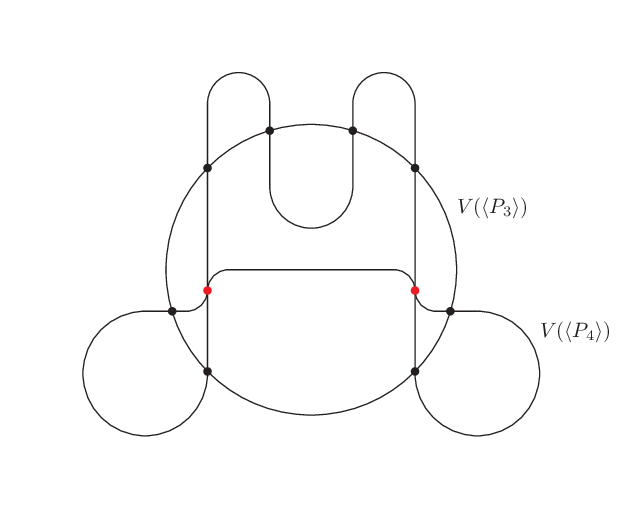}
\end{center}
\caption{
A sketch of the varieties $V(\langle P_3\rangle)$ and $V(\langle P_4\rangle)$.
The intersection of $V(\langle P_3\rangle)$ with $V(\langle P_4\rangle)$ is given by the black points,
the self-intersection of $V(\langle P_4\rangle)$ is given by the red points. 
Please note that this is a sketch, and not a realistic plot of the zero set in any real slice.
}
\label{fig:moeller_sector_123_P3_P4}
\end{figure}
The varieties are sketched in fig.~\ref{fig:moeller_sector_123_P3_P4}.

One can show that
\bq
\label{sector_123_basis_2_0}
 \differentialform_{00000}\left[1\right]
\eq
is holomorphic. This differential form spans $\Hgeom^{2,0}$.

We then turn to $\Hgeom^{1,1}$. Here we need differential forms of pole order one.
The differential forms 
\bq
\label{pole_order_one_P3}
 \differentialform_{00010}\left[Q_2\right]
\eq
with $Q_2$ a homogeneous polynomial of degree two (and not a multiple of $P_3$)
are of pole order one. For these forms we have $o_1=1$ and $o_0=0$, as $V(\langle P_3 \rangle)$ is smooth.
Hence
\bq
 (a,w,o,|\mu|, d_{1} ) 
 & = &
 (0,2,1,1, 1 ).
\eq
Due to the self-intersections of $V(\langle P_4 \rangle)$ the pole order of
\bq
\label{pole_order_one_P4}
 \differentialform_{00001}\left[Q_4\right]
\eq
can be larger than one. 
In order to determine the pole order, we blow-up the self-intersection points.
The two self-intersection points have different blow-ups.
The pole order depends on the numerator polynomial $Q_4$.
The numerator polynomial $Q_4$ is a homogeneous polynomial of degree $4$.
The pole order of $\differentialform_{00001}[Q_4]$ equals one, if 
$Q_4$ is of the form
\bq
\label{monomials_pole_order_1}
 Q_4
 & = &
 c_1 \left[ z_1 z_2 + \frac{m^2}{\mu^2} z_0 \left(z_1+z_2\right)\right]^2
 + c_2 z_0 z_2 \left[ z_1 z_2 + \frac{m^2}{\mu^2} z_0 \left(z_1+z_2\right)\right]
 + c_3 z_0^2 z_1 \left( z_2 + \frac{m^2}{\mu^2} z_0 \right)
 \nonumber \\
 & &
 + c_4 z_0^3 z_2
 + c_5 z_0^4
\eq
and not a multiple of $P_4$.
For these differential forms we have $o_1=1$ and $o_0=1$.
It follows that we have 
\bq
 (a,w,o,|\mu|, d_{1} ) 
 & = &
 (0,2,1,1, 0 ).
\eq
These forms will be preferred over the forms of eq.~(\ref{pole_order_one_P3}), as they have a lower value of $d_1$.
At pole order one, we find that there are four independent forms of the form as in eq.~(\ref{pole_order_one_P4}),
as there is one linear combination which is a multiple of $P_4$. This differential form is of pole order zero due to a cancellation identity.

The Laporta algorithm will output six additional master integrands on top of the ones we already determined (at weight four and at weight two
with pole order zero).
The order relation will choose four differential forms from eq.~(\ref{pole_order_one_P4}) 
and the remaining two differential forms from eq.~(\ref{pole_order_one_P3}).
At this stage, the exact form of the order relation does not matter. Any choice of six independent master integrands from 
eq.~(\ref{pole_order_one_P3}) and eq.~(\ref{pole_order_one_P4}) will give a filtration compatible differential equation.

We have now found eleven master integrands. We now turn to pole order two.
We first discuss differential forms with $o=2$ and $|\mu|=1$.
The candidates are
\bq
 \differentialform_{00001}\left[Q_4\right]
\eq
where $Q_4$ is of the form
\bq
\label{monomials_pole_order_2}
 Q_4
 & = &
 c_6 z_0 z_1^2 \left( z_2 + \frac{m^2}{\mu^2} z_0 \right)
 + c_7 z_0^2 z_2^2
 + c_8 z_0^3 z_1.
\eq
This special form of $Q_4$ ensures that we have pole order two at the self-intersection points of $V(\langle P_4 \rangle)$.
It turns out that all these differential forms are (in cohomology) already in the span of the eleven master integrands already found.

Thus we turn to $o=2$ and $|\mu|=2$. The candidates are
\bq
\label{candidates_o_eq_2_mu_eq_2}
 \differentialform_{00020}\left[Q_4\right],
 \;\;\;
 \differentialform_{00011}\left[Q_6\right],
 \;\;\;
 \differentialform_{00002}\left[Q_8\right].
\eq
$Q_4$, $Q_6$ and $Q_8$ are polynomials in $z$, homogeneous of degree $4$, $6$ and $8$, respectively.
The polynomials $Q_6$ and $Q_8$ are chosen such that the pole order at the two self-intersection points of $V(\langle P_4 \rangle)$ does not
exceed two.
With this restriction, all differential forms in eq.~(\ref{candidates_o_eq_2_mu_eq_2}) have
\bq
 (a,w,o,|\mu| ) 
 & = &
 (0,2,2,2).
\eq
The tie is broken by the fifth criterion $d_1$.
We have
\bq
 d_1\left(\differentialform_{00020}\left[Q_4\right]\right) & = & 2,
 \nonumber \\
 d_1\left(\differentialform_{00011}\left[Q_6\right]\right) & = & -1,
 \nonumber \\
 d_1\left(\differentialform_{00002}\left[Q_8\right]\right) & \ge & 0,
\eq
and an integrand of the form $\differentialform_{00011}\left[Q_6\right]$ is picked as the twelfth master integrand.
This choice gives a filtration-compatible differential equation.
We also investigated the choices $\differentialform_{00020}\left[Q_4\right]$ and $\differentialform_{00002}\left[Q_8\right]$.
We found that there are some choices which can be related through a filtration-compatible transformation to $\differentialform_{00011}\left[Q_6\right]$
and therefore give a filtration-compatible differential equation.
However, there are also other choices, which do not lead to a filtration-compatible differential equation.

For the differential form $\differentialform_{00011}\left[Q_6\right]$ we need to find a numerator polynomial $Q_6$, such that the pole order
at the two self-intersection points of $V(\langle P_4 \rangle)$ does not exceed two.
This is rather easy. We make the factorisation ansatz
\bq
 Q_6 & = & Q_2 \cdot Q_4,
\eq
where $Q_2$ is a homogeneous polynomial of degree $2$ and $Q_4$ of the form as in eq.~(\ref{monomials_pole_order_1}) or eq.~(\ref{monomials_pole_order_2}).
Any such choice, which is outside the span of the first eleven master integrands, is a valid choice.

In summary, a filtration-compatible basis of $\Hgen^2$ is given by
\begin{align}
 \differentialform_{1}' & = \differentialform_{00000}\left[1\right],
 &
 \differentialform_{7}' & = \differentialform_{00001}\left[z_0^3 z_2\right],
 \nonumber \\
 \differentialform_{2}' & = \differentialform_{10000}\left[z_2\right],
 &
 \differentialform_{8}' & = \differentialform_{00001}\left[z_0^2 z_1 \left(z_2+\frac{m^2}{\mu^2} z_0\right)\right],
 \nonumber \\
 \differentialform_{3}' & = \differentialform_{01000}\left[z_0\right],
 &
 \differentialform_{9}' & = \differentialform_{00001}\left[z_0 z_2 \left( z_1 z_2 + \frac{m^2}{\mu^2} z_0 \left(z_1+z_2\right)\right) \right],
 \nonumber \\
 \differentialform_{4}' & = \differentialform_{01000}\left[z_2\right],
 &
 \differentialform_{10}' & = \differentialform_{00010}\left[z_0^2\right],
 \nonumber \\
 \differentialform_{5}' & = \differentialform_{00100}\left[z_0\right],
 &
 \differentialform_{11}' & = \differentialform_{00010}\left[z_1 z_2\right],
 \nonumber \\
 \differentialform_{6}' & = \differentialform_{00001}\left[z_0^4\right],
 &
 \differentialform_{12}' & = \differentialform_{00011}\left[z_0^6\right].
\end{align}
Putting everything together, we obtain the following Hodge-like diagram for the decomposition of $\Hgen^2$:
\begin{center}
\begin{axopicture}(280,140)(0,0)
\Text(110,100)[c]{$4$}
\Text(90,80)[c]{$0$}
\Text(130,80)[c]{$0$}
\Text(70,60)[c]{$1$}
\Text(110,60)[c]{$6$}
\Text(150,60)[c]{$1$}
\DashLine(30,70)(260,70){6}
\DashLine(30,90)(260,90){6}
\DashLine(30,110)(260,110){6}
\Text(253,60)[c]{$W_2$}
\Text(253,80)[c]{$W_3$}
\Text(253,100)[c]{$W_4$}
\Line(260,70)(260,64)
\Line(260,90)(260,84)
\Line(260,110)(260,104)
\DashLine(120,10)(240,130){3}
\DashLine(80,10)(200,130){3}
\DashLine(40,10)(160,130){3}
\Text(110,20)[c]{$\Fgeom^0$}
\Text(70,20)[c]{$\Fgeom^1$}
\Text(30,20)[c]{$\Fgeom^2$}
\Line(120,10)(117,10)
\Line(80,10)(77,10)
\Line(40,10)(37,10)
\end{axopicture}
\end{center}
With respect to the $\Fcomb$-filtration, the graded parts of $\Hgen^2$ are generated by
\bq
 \mathrm{Gr}^{2}_{\Fcomb} \Hgen^2
 \; = \;
 \left\langle
  \differentialform_1'
 \right\rangle,
 \;\;\;\;\;\;
 \mathrm{Gr}^{1}_{\Fcomb} \Hgen^2
 \; = \;
 \left\langle
  \differentialform_2', \dots, \differentialform_{11}'
 \right\rangle,
 \;\;\;\;\;\;
 \mathrm{Gr}^{0}_{\Fcomb} \Hgen^2
 \; = \;
 \left\langle
  \differentialform_{12}'
 \right\rangle.
\eq
The differential equation for this basis is compatible with the $\Fcomb$-filtration.

As an additional consistency check, we compute the twisted cohomology group $H^2$ for various twist functions,
where we remove some of the even polynomials successively.
The results are displayed in table~\ref{table_H_dimensions}.
\begin{table}
\begin{eqnarray*}
 \begin{array}{|r|r|}
 \hline
 \mbox{Twist} & \dim H^2 \\
 \hline
 P_3^{-\frac{1}{2}} P_4^{-\frac{1}{2}} & 8 \\
 P_0^{6\eps} P_3^{-\frac{1}{2}-\eps} P_4^{-\frac{1}{2}-\eps} & 9 \\
 P_1^{6\eps} P_3^{-\frac{1}{2}-\eps} P_4^{-\frac{1}{2}-\eps} & 9 \\
 P_2^{6\eps} P_3^{-\frac{1}{2}-\eps} P_4^{-\frac{1}{2}-\eps} & 9 \\
 P_0^{5\eps} P_1^{\eps} P_3^{-\frac{1}{2}-\eps} P_4^{-\frac{1}{2}-\eps} & 10 \\
 P_0^{5\eps} P_2^{\eps} P_3^{-\frac{1}{2}-\eps} P_4^{-\frac{1}{2}-\eps} & 10 \\
 P_1^{3\eps} P_2^{3\eps} P_3^{-\frac{1}{2}-\eps} P_4^{-\frac{1}{2}-\eps} & 11 \\
 P_0^{4\eps} P_1^{\eps} P_2^{\eps} P_3^{-\frac{1}{2}-\eps} P_4^{-\frac{1}{2}-\eps} & 12 \\
 \hline
 \end{array}
\end{eqnarray*}
\caption{The dimension of the twisted cohomology group $H^2$ for various twist functions.}
\label{table_H_dimensions}
\end{table}
In particular, we find for the $\eps$-independent twist function $U=P_3^{-\frac{1}{2}} P_4^{-\frac{1}{2}}$ the dimension
$\dim H^2= 8$, in alignment with the previous result of $8$ master integrands at weight $2$.

\subsubsection*{The mapping between Feynman integrals and twisted cohomology classes}

We then turn our attention to the Feynman integral side and the vector space $V^2$.
We investigate the difference in dimensions of $\dim \Hgen^2=12$ versus $\dim V^2=8$.
To this aim, we study an auxiliary graph, where $z_1$ and $z_2$ in the denominator correspond to super-sectors.
We consider the auxiliary graph with the inverse propagators
\begin{align}
\label{def_sigma_tilde}
 \tilde{\sigma}_1 & = -\left(k_1-p_1\right)^2 +m^2,
 &
 \tilde{\sigma}_2 & = -\left(k_1-p_{12}\right)^2,
 &
 \tilde{\sigma}_3 & = -\left(k_1-2p_1-2p_2-p_3\right)^2,
 \nonumber \\
 \tilde{\sigma}_4 & = -\left(k_1+k_2\right)^2 + m^2,
 &
 \tilde{\sigma}_5 & = -\left(k_{12}+p_3\right)^2,
 &
 \tilde{\sigma}_6 & = -k_2^2,
 \nonumber \\
 \tilde{\sigma}_7 & = -\left(k_2+p_{123}\right)^2 + m^2,
 & 
 \tilde{\sigma}_8 & = -\left(k_1-p_{123}\right)^2,
 &
 \tilde{\sigma}_9 & = -\left(k_2+p_{13}\right)^2.
\end{align}
This auxiliary graph differs from the non-planar graph defined in eq.~(\ref{def_sigma}) in propagators $3$ and $8$.
Running {\tt Kira} for the auxiliary graph of eq.~(\ref{def_sigma_tilde})
will report $8$ master integrals in sector $123$, $2$ master integrals in sector $127$,
$2$ master integrals in sector $251$ and $0$ master integrals in sector $255$.
Thus the difference of dimensions of $\dim \Hgen^2=12$ versus $\dim V^2=8$
is explained by super-sectors.
Three of the master integrands in $\Hgeom^{2,2}$ 
\bq
 \differentialform_{01000}\left[z_0\right],
 \;
 \differentialform_{01000}\left[z_2\right],
 \;
 \differentialform_{00100}\left[z_0\right]
\eq
correspond directly to super-sectors.
Furthermore, we may exchange one of the master integrands in $\Hgeom^{1,1}$ by a filtration-compatible transformation 
with $\differentialform_{00100}\left[z_1\right]$.
We obtain the Hodge-like diagram for the decomposition of $V^2$ as
\begin{center}
\begin{axopicture}(280,140)(0,0)
\Text(110,100)[c]{$1$}
\Text(90,80)[c]{$0$}
\Text(130,80)[c]{$0$}
\Text(70,60)[c]{$1$}
\Text(110,60)[c]{$5$}
\Text(150,60)[c]{$1$}
\DashLine(30,70)(260,70){6}
\DashLine(30,90)(260,90){6}
\DashLine(30,110)(260,110){6}
\Text(253,60)[c]{$W_2$}
\Text(253,80)[c]{$W_3$}
\Text(253,100)[c]{$W_4$}
\Line(260,70)(260,64)
\Line(260,90)(260,84)
\Line(260,110)(260,104)
\DashLine(120,10)(240,130){3}
\DashLine(80,10)(200,130){3}
\DashLine(40,10)(160,130){3}
\Text(110,20)[c]{$\Fgeom^0$}
\Text(70,20)[c]{$\Fgeom^1$}
\Text(30,20)[c]{$\Fgeom^2$}
\Line(120,10)(117,10)
\Line(80,10)(77,10)
\Line(40,10)(37,10)
\end{axopicture}
\end{center}
We now consider the map $\iota : V^2 \rightarrow \Hgen^2$.
To this aim we consider a basis of $\Hgen^2$, which allows us to easily project out the super-sectors.
This basis does not need to be a filtration-compatible basis.
We fix a basis $\tilde{\differentialform}$ of $\Hgen^2$ as follows:
\bq
 \tilde{\differentialform}_1
 & = &
 \frac{-sm^2}{(-s-t)\mu^2} \differentialform_{00000}\left[1\right],
 \nonumber \\
 \tilde{\differentialform}_2
 & = &
 \left( \frac{-t}{-s-t} \right)
 \differentialform_{10000}\left[z_2\right],
 \nonumber \\
 \tilde{\differentialform}_3
 & = &
 -\frac{\left(-s\right)^2m^2\left(m^2-s-t\right)}{\left(-s-t\right)\mu^6} \differentialform_{00001}\left[z_0^2 z_1 z_2\right],
 \nonumber \\
 \tilde{\differentialform}_4
 & = &
 \frac{\left(-s\right)^2 m^4\left(m^2-s-t\right)}{\left(-s-t\right)\mu^8} \differentialform_{00001}\left[z_0^3 Q_{1,a}\right],
 \nonumber \\
 \tilde{\differentialform}_5
 & = &
 \frac{\left(-s\right)m^2\left(m^2-s-t\right)}{\left(-s-t\right)\mu^4} \differentialform_{00001}\left[z_0 Q_{1,a} Q_2\right],
 \nonumber \\
 \tilde{\differentialform}_6
 & = &
 - \frac{\left(-s\right)m^2\left(m^2-s-t\right)}{\left(-s-t\right)\mu^4} \differentialform_{00001}\left[z_0 Q_3\right],
 \nonumber \\
 \tilde{\differentialform}_7
 & = &
 - \frac{\left(-s\right)\left(-t\right)m^2}{\left(-s-t\right)\mu^4} \differentialform_{00001}\left[z_0 z_1 z_2 Q_{1,b}\right],
 \nonumber \\
 \tilde{\differentialform}_8
 & = &
 - \frac{\left(-s\right)\left(-t\right)m^2}{\left(-s-t\right)\mu^4} \differentialform_{00001}\left[z_0 z_1 z_2 Q_{1,a}\right],
 \nonumber \\
 \tilde{\differentialform}_9
 & = &
 \frac{\left(-t\right)m^2}{\left(-s-t\right)\mu^2} \left( \differentialform_{01000}\left[z_2\right] - \frac{\left(-s\right)}{\mu^2} \differentialform_{01000}\left[z_0\right] \right),
 \nonumber \\
 \tilde{\differentialform}_{10}
 & = &
 \frac{\left(-s\right)m^2\left(m^2-t\right)}{\left(-s-t\right)\mu^4} \differentialform_{01000}\left[z_0\right],
 \nonumber \\
 \tilde{\differentialform}_{11}
 & = &
 \frac{m^2}{\mu^2} \left( \differentialform_{00100}\left[z_1\right] + \frac{\left(-s\right)}{\mu^2} \differentialform_{00100}\left[z_0\right] \right),
 \nonumber \\
 \tilde{\differentialform}_{12}
 & = &
 \frac{\left(-s\right)m^2\left(m^2+s+t\right)}{\left(-s-t\right)\mu^4} \differentialform_{00100}\left[z_0\right],
\eq
where
\bq
 Q_{1,a}
 & = & 
 z_1-z_2-\frac{s}{\mu^2} z_0,
 \nonumber \\
 Q_{1,b}
 & = & 
 z_1 - \frac{m^2-t}{\mu^2} z_0,
 \nonumber \\
 Q_2 
 & = & 
 z_1 z_2 + \frac{m^2}{\mu^2} z_0 \left( z_1 + z_2 \right),
 \nonumber \\
 Q_3
 & = & 
 z_1^2 z_2 + z_1 z_2^2 + \frac{m^2}{\mu^2} z_0 \left( z_1 + z_2 \right)^2 + 2 \frac{m^2 s}{\mu^4} z_0^2 \left(z_2- z_1\right) + \frac{m^2 s^2}{\mu^6} z_0^3.
\eq
We define a basis $\tilde{I}$ for $V^2$ as follows (again, we do not require that $\tilde{I}$ is a filtration-compatible basis):
\bq
\label{def_Jtilde_basis}
 \tilde{I}^{NP}_{52}
 & = &
 \eps^4 \left( \frac{-s m^2}{\mu^4} \right) I^{NP}_{110111100},
 \\
 \tilde{I}^{NP}_{53}
 & = &
 4 \eps^4 \left( \frac{-t}{\mu^2} \right) \left( I^{NP}_{1101111\left(-1\right)0} - I^{NP}_{11\left(-1\right)111100} + \frac{\left(m^2-s-t\right)}{\mu^2} I^{NP}_{110111100} \right), 
 \nonumber \\
 \tilde{I}^{NP}_{54}
 & = &
 \frac{1}{4} \eps^3 \left( \frac{\left(-s\right)m^2\left(m^2-s-t\right)}{\mu^6} \right) \left( I^{NP}_{110211100} + I^{NP}_{110121100} + I^{NP}_{110112100} + I^{NP}_{110111200} \right),
 \nonumber \\
 \tilde{I}^{NP}_{55}
 & = &
 \frac{1}{4} \eps^3 \left( \frac{\left(-s\right)m^2\left(m^2-s-t\right)}{\mu^6} \right) \left( I^{NP}_{110211100} + I^{NP}_{110121100} - I^{NP}_{110112100} - I^{NP}_{110111200} \right),
 \nonumber \\
 \tilde{I}^{NP}_{56}
 & = &
 \frac{1}{4} \eps^3 \left( \frac{\left(-s\right)m^2\left(m^2-s-t\right)}{\mu^6} \right) \left( I^{NP}_{110211100} - I^{NP}_{110121100} + I^{NP}_{110112100} - I^{NP}_{110111200} \right),
 \nonumber \\
 \tilde{I}^{NP}_{57}
 & = &
 \frac{1}{4} \eps^3 \left( \frac{\left(-s\right)m^2\left(m^2-s-t\right)}{\mu^6} \right) \left( I^{NP}_{110211100} - I^{NP}_{110121100} - I^{NP}_{110112100} + I^{NP}_{110111200} \right),
 \nonumber \\
 \tilde{I}^{NP}_{58}
 & = &
 \frac{1}{4} \eps^3 \left( \frac{\left(-t\right)m^2}{\mu^4} \right) \left( I^{NP}_{1102111\left(-1\right)0} + I^{NP}_{1101211\left(-1\right)0} + I^{NP}_{1101121\left(-1\right)0} + I^{NP}_{1101112\left(-1\right)0} \right) .
 \nonumber \\
 \tilde{I}^{NP}_{59}
 & = &
 \frac{1}{4} \eps^3 \left( \frac{\left(-t\right)m^2}{\mu^4} \right) \left( I^{NP}_{11\left(-1\right)211100} + I^{NP}_{11\left(-1\right)121100} + I^{NP}_{11\left(-1\right)112100} + I^{NP}_{11\left(-1\right)111200} \right) .
 \nonumber
\eq
We have
\bq
 \iota\left( \tilde{I}^{NP}_{51+i} \right) & = & \tilde{\differentialform}_i
 \;\;\;\;\;\; \mbox{for $i \in \{1,\dots,8\}$},
\eq
e.g. the image of $\iota : V^2 \rightarrow \Hgen^2$ is given by $\langle \tilde{\differentialform}_1,\dots,\tilde{\differentialform}_8\rangle$.

The connection matrix $A$ of the differential equation 
for $\tilde{\differentialform} = (\tilde{\differentialform}_1,\dots,\tilde{\differentialform}_{12})$
is of the form
\bq
 \left( \begin{array}{rrrrrrrrrrrr}
  * & 0 & * & * & * & * & 0 & 0 & 0 & 0 & 0 & 0 \\
  * & * & * & * & * & * & * & * & 0 & 0 & 0 & 0 \\
  * & * & * & * & * & * & * & * & 0 & 0 & 0 & 0 \\
  * & * & * & * & * & * & * & * & 0 & 0 & 0 & 0 \\
  * & * & * & * & * & * & * & * & 0 & 0 & 0 & 0 \\
  * & * & * & * & * & * & * & * & 0 & 0 & 0 & 0 \\
  * & * & * & * & * & * & * & * & 0 & 0 & 0 & 0 \\
  * & * & * & * & * & * & * & * & 0 & 0 & 0 & 0 \\
  * & * & * & * & * & * & * & * & * & 0 & 0 & 0 \\
  * & * & * & * & * & * & * & * & * & * & 0 & 0 \\
  * & * & * & * & * & * & * & * & 0 & 0 & * & 0 \\
  * & * & * & * & * & * & * & * & 0 & 0 & * & * \\
 \end{array} \right).
\eq
We see that the derivatives of the first eight master integrands do not involve the master integrands $\tilde{\differentialform}_{9}-\tilde{\differentialform}_{12}$. The first eight master integrands form a subsystem closed under differentiation.
The differential equation for $(\tilde{I}^{NP}_{52},\dots,\tilde{I}^{NP}_{59})$ is given by the upper left $(8 \times 8)$-block.
There is an isomorphism between $V^2$ and the sub-space of $\Hgen^2$ spanned by $\langle \tilde{\differentialform}_{1},\dots,\tilde{\differentialform}_{8} \rangle$.

We may use this in two ways:
First of all, it allows us to translate every Feynman integral to a cohomology class in $\Hgen^2$.
This is done by first expressing an arbitrary Feynman integral of the sector $123$ in the basis $\tilde{I}$:
\bq
 I & = & \sum\limits_{i=1}^8 c_i \tilde{I}^{NP}_{51+i}.
\eq
The corresponding cohomology class is then given by
\bq
 \sum\limits_{i=1}^8 c_i \; \iota\left(\tilde{I}^{NP}_{51+i}\right)
 & = &
 \sum\limits_{i=1}^8 c_i \tilde{\differentialform}_i.
\eq
We may also express the integrand in the basis $\differentialform'$: Let $T$ be the matrix, which
relates the basis $\tilde{\differentialform}$ to the basis $\differentialform'$:
\bq
 \tilde{\differentialform}_i
 & = &
 \sum\limits_{j=1}^{12} T_{ij} \differentialform_j'.
\eq
Then
\bq
 \iota\left( I \right)
 & = &
 \sum\limits_{i=1}^8 \sum\limits_{j=1}^{12} c_i T_{ij} \differentialform_j'.
\eq
In particular, this allows us to translate Feynman integrals with $\nu_9<0$ into differential forms of our chosen loop-by-loop Baikov
representation (which does not contain the irreducible scalar product $\sigma_9^{NP}$).
As an example, we have
\bq
\label{eq_I_11011110m1}
\lefteqn{
 \iota\left( 4 \eps^4 \left( \frac{-s}{\mu^2} \right) I^{NP}_{11011110\left(-1\right)} \right)
 =
 \left( \frac{c_1^{(-1)}}{\eps} + c_1^{(0)} \right) \differentialform_{1}'
 + c_2^{(0)} \differentialform_{2}'
 + c_3^{(0)} \differentialform_{3}'
 + c_4^{(0)} \differentialform_{4}'
 } & &
 \nonumber \\
 & & 
 + c_5^{(0)} \differentialform_{5}'
 + c_6^{(0)} \differentialform_{6}'
 + c_7^{(0)} \differentialform_{7}'
 + c_8^{(0)} \differentialform_{8}'
 + c_9^{(0)} \differentialform_{9}'
 + c_{10}^{(0)} \differentialform_{10}'
 + c_{11}^{(0)} \differentialform_{11}'.
\eq
The $\eps$-independent coefficients $c_j^{(k)}$ are computable, for example
\begin{align}
 c_1^{(-1)} & = \frac{8\left(2s+3t\right]m^2}{3\left(s+t\right)\mu^2},
 &
 c_1^{(0)} & = \frac{4\left(12s+23t\right)m^2}{3\left(s+t\right)\mu^2},
 &
 c_2^{(0)} & = - \frac{5t}{3\left(s+t\right)}.
\end{align}
Note that the coefficient of $\differentialform_{12}'$ is zero.
This shows that
\bq
 \differentialform_{\mathrm{new}}'
 \; = \;
 \iota\left( 4 \eps^4 \left( \frac{-s}{\mu^2} \right) I^{NP}_{11011110\left(-1\right)} \right)
 & \in & \Fcomb^1 \Hgen^2.
\eq
We are free to replace one basis element from $\mathrm{Gr}^{1}_{\Fcomb} \Hgen^2$ by 
$\differentialform_{\mathrm{new}}'$.
Eq.~(\ref{eq_I_11011110m1}) shows that the corresponding transformation is filtration compatible.

As a side remark, we would like to mention
that ref.~\cite{Frellesvig:2024ymq} provides an alternative algorithm to translate ``missing ISPs'' into the chosen loop-by-loop
Baikov representation.

Secondly, we may translate any differential form not involving the super-sectors 
into a Feynman integral of the sector $123$:
On the space
\bq
 \iota\left(V^2\right) & = & \langle \tilde{\differentialform}_{1},\dots,\tilde{\differentialform}_{8} \rangle
\eq
the map $\iota$ is invertible, and we have
\bq
 \iota^{-1}\left(\sum\limits_{i=1}^8 c_i \tilde{\differentialform}_i\right)
 & = &
 \sum\limits_{i=1}^8 c_i \tilde{I}^{NP}_{51+i}.
\eq

\subsubsection*{Decomposition into irreducible sub-spaces}

Let us now focus on the space $V^2$.
This is the eight-dimensional vector space of Feynman integrals on the maximal cut of sector $123$.
The naive expectation is that the vector space of Feynman integrals on the maximal cut does not decompose further into smaller
spaces closed under differentiation.
This expectation is wrong, and sector $123$ provides a non-trivial counter-example.
The vector space of Feynman integrals on the maximal cut of sector $123$ decomposes into a seven-dimensional space and
a one-dimensional space.

Indications for this splitting come from two sources:
First of all, we may analyse the Picard-Fuchs operators for the integral $I^{NP}_{110111100}$ 
on the maximal cut of sector $123$ \cite{Adams:2017tga}.
We fix two kinematic variables from the set $\{s,t,m^2\}$ to generic values and study the Picard-Fuchs operator
in the third variable.
We find that the Picard-Fuchs operators in $D$ space-time dimensions are of degree seven, not eight.
This implies that we need to supplement the span of the integral $I^{NP}_{110111100}$ and its first six derivatives 
(in the chosen variable)
with an additional integral in order to span the full space.
We have checked that this additional integral cannot be reached by derivatives in other directions.
For later purposes we note that in $D=4$ space-time dimensions (i.e. for $\eps=0$, hence integer space-time dimensions)
the Picard-Fuchs operators factorise as
\bq
\label{factorisation_Picard_Fuchs}
 7 & = & 1 + 1 + 5.
\eq
Secondly, we may consider the intersection matrix of the integrands \cite{Bree:2026qww}.
Let $A'$ be the $(8 \times 8)$-connection matrix appearing in the differential equation of the rational filtration-compatible basis $J'$:
\bq
 d J' & = & A' J'
\eq
We set
\bq
 A'{}^{\vee} & = & \left. A' \right|_{\eps \rightarrow -\eps}.
\eq
The intersection matrix satisfies the differential equation
\bq
\label{diff_eq_tildeC}
 d C' & = & A' C' + C' A'{}^{\vee T}.
\eq
Under certain assumptions (which include that the sector is irreducible), ref.~\cite{Matsubara-Heo:2019}
shows that the differential equation for $C'$ has 
a unique rational solution (up to a multiplicative constant).
However, we find that this differential equation has two independent rational solutions.
This implies that one of the assumptions of theorem (2.1) in ref.~\cite{Matsubara-Heo:2019} is violated and it can be shown
that the sector is not irreducible.

For the case at hand, it is not too difficult to construct the decomposition into irreducible spaces.
A general algorithm for this task will be published elsewhere \cite{e-collaboration:in_preparation}.
We set
\bq
\label{def_basis_J_sector_123}
 J^{NP}_{52}
 & = & 
 \eps^4 \left( \frac{-s m^2}{\mu^4} \right) I^{NP}_{110111100},
 \nonumber \\
 J^{NP}_{53}
 & = & 
 4 \eps^4 \left[ 
  \left( \frac{-t}{\mu^2} \right) I^{NP}_{11\left(-1\right)111100}
  + \left( \frac{-s}{\mu^2} \right) I^{NP}_{1101111\left(-1\right)0}
 \right],
 \nonumber \\
 J^{NP}_{54}
 & = & 
 4 \eps^4 \left[
     \left( \frac{-s-t}{\mu^2} \right) I^{NP}_{1101111\left(-1\right)0}
     + \left( \frac{-s}{\mu^2} \right) I^{NP}_{11011110\left(-1\right)}
 \right],
 \nonumber \\
 J^{NP}_{55}
 & = & 
 \eps^3 \left( \frac{\left(-s\right)m^2\left(m^2-s-t\right)}{\mu^6} \right) I^{NP}_{110211100},
 \nonumber \\
 J^{NP}_{56}
 & = & 
 \frac{m^2}{\eps} \frac{\partial}{\partial m^2} J^{NP}_{52},
 \nonumber \\
 J^{NP}_{57}
 & = & 
 \frac{t}{\eps} \frac{\partial}{\partial t} J^{NP}_{52},
 \nonumber \\
 J^{NP}_{58}
 & = & 
 \frac{1}{\eps^2} \left( m^2 \frac{\partial}{\partial m^2} \right)^2 J^{NP}_{52},
 \nonumber \\
 J^{NP}_{59}
 & = & 
 4 \eps^4 \left[ 
    \left( \frac{m^2\left(-s-5t\right)+3\left(-t\right)\left(-s-t\right)}{\mu^4} \right) I^{NP}_{110111100} 
    - 2 \left( \frac{-t}{\mu^2} \right) I^{NP}_{11\left(-1\right)111100} 
 \right. \nonumber \\
 & & \left.
    + \left( \frac{-s-3t}{\mu^2} \right) I^{NP}_{1101111\left(-1\right)0} 
    - \left( \frac{-s}{\mu^2} \right) I^{NP}_{11011110\left(-1\right)}
 \right].
\eq
The bases $J$ and $J'$ are related by a rational ﬁltration-compatible transformation, hence the differential equation in the basis $J$
is filtration-compatible.
The lowest degrees in $\eps$ of the entries of the connection matrix $A$ for the basis $J$ defined in eq.~(\ref{def_basis_J_sector_123}) are
\bq
\label{ldegree_sector_123}
 \left( \begin{array}{r|rrrrr|r||r}
  1 & - & - & - & 1 & 1 & - & -\\
 \hline
  0 & 1 & 1 & 1 & 1 & 1 & - & - \\
  0 & 1 & 1 & 1 & 1 & 1 & - & - \\
  -1 & 1 & 1 & 0 & 0 & 0 & 1 & - \\
  -1 & 1 & 1 & 0 & 0 & 0 & 1 & - \\
  -1 & 1 & 1 & 0 & 0 & 0 & 1 & - \\
 \hline
  -2 & 0 & 0 & -1 & -1 & -1 & 0 & - \\
 \hline
 \hline
  - & - & - & - & - & - & - & 1 \\
 \end{array} \right).
\eq
A ``$-$'' indicates that the corresponding entry is zero.
We see that the derivatives of the first seven master integrals do not involve the eighth master integral
and that the derivative of the eighth master integral does not involve the first seven master integrals. 
With the choice of master integrals as in eq.~(\ref{def_basis_J_sector_123}), the differential equation for this basis
is in Laurent polynomial form for the full system (and not only on the maximal cut).

The integrands of $J^{NP}_{53}$, $J^{NP}_{54}$ and $J^{NP}_{59}$ are linear combinations of
a part, which belongs to $\mathrm{Gr}_{4}^{W} \Hgen^2$
and a part, which belongs to $\mathrm{Gr}_{2}^{W} \Fgeom^1 \Hgen^2$.
As we have
\bq
 \mathrm{Gr}_{4}^{W} \Hgen^2 \subset \Fcomb^1 \Hgen^2
 & \mbox{and} &
 \mathrm{Gr}_{2}^{W} \Fgeom^1 \Hgen^2 \subset \Fcomb^1 \Hgen^2
\eq
we may mix them through a rational $\Fcomb^\bullet$-compatible transformation.
In eq.~(\ref{def_basis_J_sector_123}) we used this freedom to maximise the number of entries, which are already of order ${\mathcal O}(\eps^1)$.
In the $5 \times 5$-block of eq.~(\ref{ldegree_sector_123}) there is only a $3 \times 3$ sub-matrix, which is of order
${\mathcal O}(\eps^0)$.

\subsubsection*{Derivatives as masters}

The integrand of the integral
\bq
 J^{NP}_{52}
 & = & 
 \eps^4 \left( \frac{-s m^2}{\mu^4} \right) I^{NP}_{110111100}
\eq
corresponds to the holomorphic two-form of the K3 surface:
\bq
 \iota\left(J^{NP}_{52}\right)
 & = &
 \frac{-sm^2}{(-s-t)\mu^2} \differentialform_{00000}\left[1\right].
\eq
This holomorphic two-form generates $\Hgeom^{2,0}$.
The first derivatives with respect to the kinematic variables of the holomorphic two-form are in the space $\Hgeom^{1,1}$,
but they do not span $\Hgeom^{1,1}$.
The reason is rather simple:
We have two dimensionless kinematic variables (for example $t/s$ and $m^2/s$) and therefore two independent derivatives.
However, $\dim \Hgeom^{1,1} > 2$ and therefore there exists in $\Hgeom^{1,1}$ additional cohomology classes, 
which cannot be expressed as linear combinations of the derivatives.
In order to fully span $\Hgeom^{1,1}$ we need additional cohomology classes, which are not first derivatives 
of the cohomology classes of $\Hgeom^{2,0}$.
The Laporta algorithm with a geometric order relation will find these additional cohomology classes.

\subsubsection*{The $\eps$-factorised basis}

The $\eps$-factorised basis $K$ is related to the rational filtration-compatible basis $J$ by a rotation
\bq
 J & = & R_2 K.
\eq
The rotation matrix $R_2$ may contain auxiliary (transcendental) functions.
These auxiliary functions are determined from $\eps$-independent differential equations.
The $\eps$-independent differential equations for the auxiliary functions follow from the requirement that the differential
equation for the basis $K$ is $\eps$-factorised.
To discuss this in a more concrete case, we focus on the maximal cut of sector $123$ and here on the seven-dimensional sub-space
spanned by $\langle J^{NP}_{52}, \dots, J^{NP}_{58} \rangle$.
As can be seen from eq.~(\ref{ldegree_sector_123}), the one-dimensional sub-space spanned by $\langle J^{NP}_{59} \rangle$
is already $\eps$-factorised on the maximal cut.
For this example we may write $R_2$ as
\bq
 R_2
 & = &
 R_2^{(-2)} R_2^{(-1)} R_2^{(0)},
\eq
with
\bq
 R_2^{(-2)}
 & = &
 \left( \begin{array}{r|rrrrr|r}
 R_{52,52}^{(-2)} & 0 & 0 & 0 & 0 & 0 & 0 \\
 \hline
 0 & 1 & 0 & 0 & 0 & 0 & 0 \\
 0 & 0 & 1 & 0 & 0 & 0 & 0 \\
 \frac{1}{\eps} R_{55,52}^{(-2)} & 0 & 0 & R_{55,55}^{(-2)} & R_{55,56}^{(-2)} & R_{55,57}^{(-2)} & 0 \\
 \frac{1}{\eps} R_{56,52}^{(-2)} & 0 & 0 & R_{56,55}^{(-2)} & R_{56,56}^{(-2)} & R_{56,57}^{(-2)} & 0 \\
 \frac{1}{\eps} R_{57,52}^{(-2)} & 0 & 0 & R_{57,55}^{(-2)} & R_{57,56}^{(-2)} & R_{57,57}^{(-2)} & 0 \\
 \hline
 \frac{1}{\eps^2} R_{58,52}^{(-2)} & 0 & 0 & \frac{1}{\eps} R_{58,55}^{(-2)} & \frac{1}{\eps} R_{58,56}^{(-2)} & \frac{1}{\eps} R_{58,57}^{(-2)} & R_{58,58}^{(-2)} \\
 \end{array} \right),
 \nonumber \\
 R_2^{(-1)}
 & = &
 \left( \begin{array}{r|rrrrr|r}
 1 & 0 & 0 & 0 & 0 & 0 & 0 \\
 \hline
 R_{53,52}^{(-1)} & 1 & 0 & 0 & 0 & 0 & 0 \\
 R_{54,52}^{(-1)} & 0 & 1 & 0 & 0 & 0 & 0 \\
 R_{55,52}^{(-1)} & 0 & 0 & 1 & 0 & 0 & 0 \\
 R_{56,52}^{(-1)} & 0 & 0 & 0 & 1 & 0 & 0 \\
 R_{57,52}^{(-1)} & 0 & 0 & 0 & 0 & 1 & 0 \\
 \hline
 \frac{1}{\eps} R_{58,52}^{(-1)} & R_{58,53}^{(-1)} & R_{58,54}^{(-1)} & R_{58,55}^{(-1)} & R_{58,56}^{(-1)} & R_{58,57}^{(-1)} & 1 \\
 \end{array} \right),
 \nonumber \\
 R_2^{(0)}
 & = &
 \left( \begin{array}{r|rrrrr|r}
 1 & 0 & 0 & 0 & 0 & 0 & 0 \\
 \hline
 0 & 1 & 0 & 0 & 0 & 0 & 0 \\
 0 & 0 & 1 & 0 & 0 & 0 & 0 \\
 0 & 0 & 0 & 1 & 0 & 0 & 0 \\
 0 & 0 & 0 & 0 & 1 & 0 & 0 \\
 0 & 0 & 0 & 0 & 0 & 1 & 0 \\
 \hline
 R_{58,52}^{(0)} & 0 & 0 & 0 & 0 & 0 & 1 \\
 \end{array} \right).
\eq
The auxiliary functions are denoted by $R_{i,j}^{(k)}$. 
They are determined from linear differential equations.
The system of differential equations is block-triangular.
To solve this system efficiently, we start with the auxiliary functions contained in $R_{58,52}^{(-2)}$,
followed by the ones in $R_{58,52}^{(-1)}$ and finally the remaining function in $R_{58,52}^{(0)}$. 
Within a matrix $R_2^{(k)}$ we work block-column-wise, starting with the first block-column, followed by the second block-column
and finishing with the third block-column.
For the example considered here, the widths of the block-columns are $1$, $5$ and $1$, respectively.

The auxiliary function $R_{52,52}^{(-2)}$ is a period of the K3 surface.
This auxiliary function, together with the four other auxiliary functions appearing in the first block-column of $R_2^{(-2)}$
satisfy a system of five first-order $\eps$-independent homogeneous differential equations.
This is consistent with the previous observation, discussed around eq.~(\ref{factorisation_Picard_Fuchs}), 
that the Picard-Fuchs operators for $I_{110111100}$ factorise in $D=4$ space-time dimensions 
into factors of degree $1$, $1$ and $5$, respectively.

Although we focused in the example above on the maximal cut of sector $123$, the extension
beyond the maximal cut is straightforward: Any offending term is strictly lower block triangular
and can be removed with an ansatz similar to $R_2^{(-1)}$ and $R_2^{(0)}$ (which are also strictly lower block triangular).

When we solve the differential equations for the auxiliary functions, we have to make a choice for the integration constants.
As long as the transformation $R_2$ is invertible, we are free to make any choice.
Phrased differently, this implies that the exact definition of the basis $K$ depends on the choices for the integration constants.
As there are numerous auxiliary functions associated with the sectors $123$ and $127$, this is a lot of data to specify.
For this reason, we quote in appendices~\ref{sect:master_integrals_list}
and \ref{sect:numerical_values_reference_point} the definition and the numerical values at a reference point for the rational
basis $J$. The rational filtration-compatible basis $J$ can be defined more compactly.
However, internally we work with the basis $K$.

Some of the auxiliary functions can be eliminated by requiring, in addition, constant intersection numbers on the maximal cut \cite{Bree:2026qww,Duhr:2024xsy,Duhr:2025xyy}.
Requiring constant intersection numbers will provide algebraic equations for a subset of the auxiliary functions (as opposed to differential equations).
If an algebraic equation is linear in all auxiliary functions of a block-column, we may eliminate one auxiliary function
and maintain the property that the remaining auxiliary functions are determined by linear differential equations.
However, there are also cases where the algebraic equation is not linear in all auxiliary functions of a block-column.
In this case it is simpler to keep all auxiliary functions (and in particular the property that they are determined by linear differential equations) and to impose the algebraic equation on the integration constants.
 

\section{Integration of the differential equation}
\label{sect:integration}

In this section we provide details on the integration of the differential equations.
We do this for the $\eps$-factorised basis $K$.
In a first step, we integrate the differential equations for the auxiliary functions.
In a second step, we integrate the differential equations for the master integrals.
For both integrations we need to supplement various integration constants.
For the integration of the auxiliary functions, we are free to choose these integration constants, subject to the constraint that the matrix $R_2$
is invertible.
For the integration of the master integrals, the integration constants are dictated by the physical boundary values of the master integrals.

For concreteness, we focus on one kinematic region.
We choose the kinematic region relevant for M{\o}ller scattering.
If desired, the analysis can be repeated for any other kinematic region of interest.


\subsection{Generalities}
\label{sect:generalities}

For the integration of the differential equation we follow the method used in ref.~\cite{Adams:2018kez,Walden:2020odh} (see also \cite{Baur:2026zlw,Czakon:2026tog}).
We first fix a path $\gamma$.
We denote by $\lambda$ the variable parameterising the path.
We will work with generalised series of the form
\bq
\label{expansion_terms}
 \sum\limits_{i=i_{\min}}^{\infty} \sum\limits_{j=0}^{j_{\max}} c_{ij} \lambda^i \ln^j \lambda.
\eq
We first determine all auxiliary functions.
These functions are determined by $\eps$-independent first-order linear systems of differential equations.
In essence, we only have to solve two types of differential equations:
A linear system of homogeneous first-order differential equations
\bq
\label{deq_type_1}
 \frac{d}{d\lambda} \vec{f}\left(\lambda\right) & = & B\left(\lambda\right) \cdot \vec{f}\left(\lambda\right)
\eq
and a simple differential equation of the form
\bq
\label{deq_type_2}
 \frac{d}{d\lambda} f\left(\lambda\right) & = & g\left(\lambda\right),
\eq
where the inhomogeneous term $g(\lambda)$ is a known.
We convert the system of differential equations in eq.~(\ref{deq_type_1}) to a single higher-order differential equation and solve
the latter with the Frobenius method. 
This gives us a solution in the form of eq.~(\ref{expansion_terms}).
We choose the integration constants such that holomorphic solutions are preferred.
The differential equation as in eq.~(\ref{deq_type_2}) is solved by integration.

We then expand all one-forms $\omega$ appearing in the matrix $A$ of the $\eps$-factorised differential equation for the basis $K$
\bq
 \frac{d}{d\lambda} K\left(\lambda\right) & = & \eps A\left(\lambda\right) K\left(\lambda\right)
\eq
in a series of the form
\bq
 \omega\left(\lambda\right) & = &
 \sum\limits_{i=i_{\min}}^{\infty} c_{i} \lambda^i \; d\lambda.
\eq
We find that we have $i_{\min}\ge-1$ for all one-forms, i.e. the integration kernels have at most simple poles
at the boundary point.
We also observe that no logarithms appear in the expansion of the integration kernels.

Finally, we evaluate all iterated integrals to (truncated) generalised series of the form as in eq.~(\ref{expansion_terms}).
We first truncate in all series the summation over $i$ to a sufficiently high order $i_{\max}$.
We then integrate the iterated integrals term-by-term, starting with the innermost integration.
The only integrations we have to do are of the form
\bq
 \int\limits_0^\lambda d\tilde{\lambda} \; \tilde{\lambda}^i \; \ln^j \tilde{\lambda}.
\eq
We employ the usual ``trailing zero''-prescription and set
\bq
 \int\limits_0^\lambda \frac{d\tilde{\lambda}}{\tilde{\lambda}} & = & \ln \lambda.
\eq


\subsection{Boundary values and integration path}
\label{sect:boundary}

We now specialise to the kinematic region relevant for M{\o}ller scattering.
For the \moller experiment, we are interested in the region
\bq
\label{eq_kinematic_region}
 -t \;\; \lesssim \;\; s \;\; \ll \;\; m^2.
\eq
As a boundary point, we choose
\bq
\label{def_boundary_point}
 t \; = \; 0,
 \;\;\;\;\;\;
 m^2 \; = \; \infty.
\eq
Without loss of generality we set $\mu^2=s$.
The Feynman integrals depend then only on dimensionless kinematic variables, which
we may take as
\bq
 w_t \; = \; \sqrt{\frac{-t}{s}},
 & &
 w^{-1}_{m^2} \; = \; \sqrt{\frac{s}{m^2}}.
\eq
Our chosen boundary point corresponds to
\bq
\label{def_boundary_point_w}
 \left( w_t, w^{-1}_{m^2} \right)
 & = &
 \left( 0, 0 \right).
\eq
At this boundary point the boundary constants are of uniform weight and spanned as a vector space in the lowest
weights by
\bq
\label{constants_boundary_values}
 \mbox{weight 0} &: & 1,
 \nonumber \\
 \mbox{weight 1} &: & i \pi,
 \nonumber \\
 \mbox{weight 2} &: & \zeta_2, B_2,
 \nonumber \\
 \mbox{weight 3} &: & \zeta_3, i \pi \zeta_2, B_3,
 \nonumber \\
 \mbox{weight 4} &: & \zeta_4, i \pi \zeta_3, B_4,
\eq
where
\bq
 B_2
 & = &
 3 \; \mathrm{Im} \; \mathrm{Li}_2\left(r_3\right),
 \nonumber \\
 B_3
 & = &
 \frac{24}{5} \mathrm{Im} \; \mathrm{Li}_3\left(\frac{i}{\sqrt{3}}\right)
 - \frac{17}{90} \pi^3
 - \frac{1}{10} \pi \left(\ln\left(3\right)\right)^2,
 \nonumber \\
 B_4
 & = &
 - \frac{63}{10} \mathrm{Im} \; \mathrm{Li}_4\left(r_3\right)
 + \frac{48}{5} \mathrm{Im} \; \mathrm{Li}_4\left(\frac{i}{\sqrt{3}}\right)
 + \frac{17}{90} \pi^3 \ln(3)
 + \frac{1}{30} \pi \left(\ln\left(3\right)\right)^3
\eq
and $r_3=\exp(2\pi i/3)$.
The quantities $B_2$, $B_3$ and $B_4$ enter as boundary constants in the equal-mass sunrise integral.
A significant fraction of the boundary constants can be taken from ref.~\cite{Schwanemann:2024kbg}.
The boundary constants for the sunrise integral are well-known 
and we take them from ref.~\cite{Frellesvig:2023iwr}.
The remaining missing boundary constants are all zero.

We further note that the master integrals of the basis $K$ of
both the planar and the non-planar family do not depend 
on the hypersurface $m^2=\infty$ on the Mandelstam variable $t$, 
if a suitable choice of integration constants for the auxiliary functions is made.
As an integration path, we choose a path with two segments in $(w_t,w^{-1}_{m^2})$-space.
The first segment goes from the boundary point $(0,0)$ to $(w_t,0)$.
As all Feynman integrals are constant on $w^{-1}_{m^2}=0$, there is nothing to be done for this integration.
The second segment goes from $(w_t,0)$ to $(w_t,w^{-1}_{m^2})$.
This is the only non-trivial integration.

There is a second simplification, which we are allowed to use:
Suppose we are only interested in numerical values for the basis $J$, but not in the basis $K$.
Suppose further that we only use the basis $K$ as a convenient tool to compute the master integrals as iterated integrals along a path $\gamma$
through an $\eps$-factorised differential equation.
In this case we only use the property that the differential equation is $\eps$-factorised along the path $\gamma$, but we never use the property
that the differential equation is also $\eps$-factorised in all directions normal to the path $\gamma$.
We can work with a slightly weaker requirement:
We may introduce a basis $K_\gamma$, related
to the basis $J$ by
\bq
 J & = & R_{2,\gamma} K_\gamma,
\eq
where the auxiliary functions in $R_{2,\gamma}$ satisfy exactly the same differential equations
along the path $\gamma$ as the corresponding auxiliary functions in $R_2$, but may differ
in the directions normal to the path $\gamma$.
The basis $K_\gamma$ satisfies an $\eps$-factorised differential equation along the path $\gamma$.
This is sufficient to efficiently compute $K_\gamma$.
However, in general the basis $K_\gamma$ does not satisfy an $\eps$-factorised differential
equation in the directions normal to the path $\gamma$.
The basis $J$ is independent of the auxiliary functions introduced through $R_2$ or $R_{2,\gamma}$,
hence we may compute the master integrals in this basis either through $R_2 K$ or $R_{2,\gamma} K_\gamma$.
In the former approach we need to determine the auxiliary functions through partial differential equations;
in the latter approach, only ordinary differential equations occur.
As an example, we consider the periods of the elliptic curves $C^{(a)}$-$C^{(e)}$.
Solving the ordinary differential equation with respect to $w^{-1}_{m^2}$ and requiring holomorphicity in $w^{-1}_{m^2}$
we obtain
\bq
 \psi_1^{(a)}
 & = &
 \frac{\mu^2}{s} f^{(a)}\left(w_t\right) 
 \left[ \left(w^{-1}_{m^2}\right)^2 + \frac{1}{3} w_t^2 \left(w^{-1}_{m^2}\right)^4 \right]
 + {\mathcal O}\left( \left(w^{-1}_{m^2}\right)^6 \right),
 \nonumber \\
 \psi_1^{(b)}
 & = &
 \frac{\mu^2}{s}  
 \left[ f_1^{(b)}\left(w_t\right) \left(w^{-1}_{m^2}\right)^2 
 \right. \nonumber \\
 & & \left.
        + \left( f_2^{(b)}\left(w_t\right) - \frac{27+114w_t^2+140w_t^4+64w_t^6}{\left(3+4w_t^2\right)\left(9+16w_t^2\right)} f_1^{(b)}\left(w_t\right) \right) \left(w^{-1}_{m^2}\right)^4 \right]
 + {\mathcal O}\left( \left(w^{-1}_{m^2}\right)^6 \right),
 \nonumber \\
 \psi_1^{(c)}
 & = &
 \frac{\mu^2}{s}  
 \left[ f_1^{(c)}\left(w_t\right) \left(w^{-1}_{m^2}\right)^2 
        + \left( f_2^{(c)}\left(w_t\right) + \frac{9-14w_t^2+w_t^4}{\left(9-w_t^2\right)} f_1^{(c)}\left(w_t\right) \right) \left(w^{-1}_{m^2}\right)^4 \right]
 \nonumber \\
 & &
 + {\mathcal O}\left( \left(w^{-1}_{m^2}\right)^6 \right),
 \nonumber \\
 \psi_1^{(d)}
 & = &
 \frac{\mu^2}{s}  
 \left[ f_1^{(d)}\left(w_t\right) \left(w^{-1}_{m^2}\right)^3 
        + \left( f_2^{(d)}\left(w_t\right) - \left(2+w_t^2\right) f_1^{(d)}\left(w_t\right) \right) \left(w^{-1}_{m^2}\right)^5 \right]
 + {\mathcal O}\left( \left(w^{-1}_{m^2}\right)^7 \right),
 \nonumber \\
 \psi_1^{(e)}
 & = &
 \frac{\mu^2}{s} f^{(e)}\left(w_t\right) 
 \left[ \left(w^{-1}_{m^2}\right)^2 + \frac{1}{4} \left(w^{-1}_{m^2}\right)^4 \right]
 + {\mathcal O}\left( \left(w^{-1}_{m^2}\right)^6 \right),
 \nonumber \\
\eq
The quantities $f_i^{(x)}(w_t)$ with $x \in \{a,b,c,d,e\}$ are integration constants with respect to the $w^{-1}_{m^2}$-integration.
In principle, we may determine these quantities either from the differential equations in $w_t$ or from the expansion of the periods of the elliptic curves
in the $(w^{-1}_{m^2}=0)$-limit.
These functions can be rather involved.
For example, in the case of the elliptic curve $b$ we find that $f_1^{(b)}(w_t)$ and $f_2^{(b)}(w_t)$ involve complete elliptic integrals.
For the $K_\gamma$-basis the determination of these functions is not required.
For example, we may simply set
\bq
 f_1^{(b)}(w_t) \; = \; 1,
 & &
 f_2^{(b)}(w_t) \; = \; 0.
\eq
This is a simplification.


\subsection{Numerical results}
\label{sect:numerical_results}

As a reference kinematic point, we choose the same kinematic point as in ref.~\cite{Schwanemann:2024kbg}.
\begin{align}
\label{eq:num_vals_doublebox}
s = 0.0112 \, \text{GeV}^2, \quad t = -2 \cdot 10^{-3} \, \text{GeV}^2, \quad m^2 = m_Z^2 = 8.32 \cdot 10^3 \, \text{GeV}^2.
\end{align}
The \moller experiment has a beam energy of $E_\text{beam} = 11 \, \text{GeV}$ \cite{Benesch:2014bas},
the corresponding value of the Mandelstam variable $s$ is obtained with the help of
\begin{align*}
 s = 2 m_e E_\text{beam},
\end{align*}
where $m_e$ is the mass of the electron. 
For the value of $t$ (or correspondingly the scattering angle), we choose a generic value.

The numerical results for the lowest terms of the $\eps$-expansions 
(up to including contributions of depth $4$)
of all master integrals in the basis $J$
evaluated at the point in eq.~\eqref{eq:num_vals_doublebox} are listed in appendix~\ref{sect:numerical_values_reference_point}.
The advantage of giving the numerical results for the basis $J$ lies in the fact that we do not need to specify the (numerous) integration constants for
the auxiliary functions, as the bases $K$ and $K_\gamma$ are only fixed if these integration constants are specified.
The numerical values for the basis $J$ have been obtained by first computing the numerical results for the basis $K$ or the basis $K_\gamma$ and then transforming back with the
rotation matrix $R_2$ or $R_{2,\gamma}$, respectively, to the basis $J$.
We have verified that both options  (i.e. using the basis $K$ or $K_\gamma$) yield identical results.
We have further compared all numerical values with numerical results obtained from 
the program \verb|AMFlow| \cite{Liu:2022chg,Liu:2017jxz,Liu:2022mfb} and found perfect agreement.
In addition, we compared integrals from the non-trivial non-planar sector $123$ with numerical results from sector decomposition 
using the program \verb|sector_decomposition| \cite{Bogner:2007cr}
and found perfect agreement as well.


\section{Conclusions}
\label{sect:conclusions}

In this article, we presented the calculation of two families of Feynman integrals:
the planar and the non-planar double box integrals, where three massive particles of equal mass $m$
are exchanged between two massless particles.
These integrals are relevant for the electro-weak NNLO corrections for Drell-Yan, Bhabha and M{\o}ller scattering.
Individual sectors of these integral families are related to non-trivial geometries.
In the calculation of these integrals, we encounter a genus two curve, a non-smooth K3 surface and six distinct elliptic curves.
In particular, the non-smooth K3 surface makes the analytic calculation of these integrals challenging.
We constructed for both integral families two bases of master integrals.
The first basis is a rational basis with a filtration-compatible differential equation.
This basis is useful if one solves the differential equation numerically.
The second basis puts the system of differential equations
into an $\varepsilon$-factorised form and allows us to express all master integrals in terms of iterated integrals.
Within a kinematic region we may express these iterated integrals as convergent series, possibly with logarithms.
We further showed how to algorithmically treat non-smooth geometries.
This will be useful for other problems as well.

\subsection*{Acknowledgements}

We thank Federico~Gasparotto, Antonela~Matija\v{s}i\'c, Sebastian~P\"ogel, Toni~Teschke, Xing~Wang and Xiaofeng~Xu
for useful discussions.
We also thank Saiei-Jaeyeong Matsubara-Heo for explanations on ref.~\cite{Matsubara-Heo:2019}.


\begin{appendix}

\newpage
\section{Feynman diagrams}
\label{sect:diagrams}

In this appendix we show the diagrams for all master sectors. 
Red lines correspond to particles with mass $m$ and the uncoloured lines indicate massless particles.

\subsection{The family of the planar double-box integral}
\label{sect:planar_diagrams}

\begin{figure}[H]
\begin{center}
\includegraphics[width=0.35\textwidth]{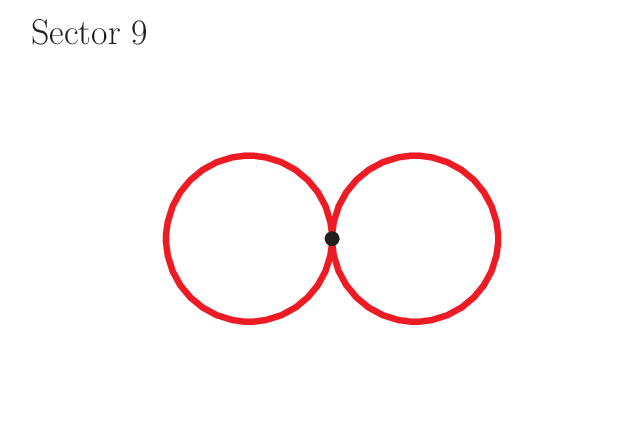}
\includegraphics[width=0.35\textwidth]{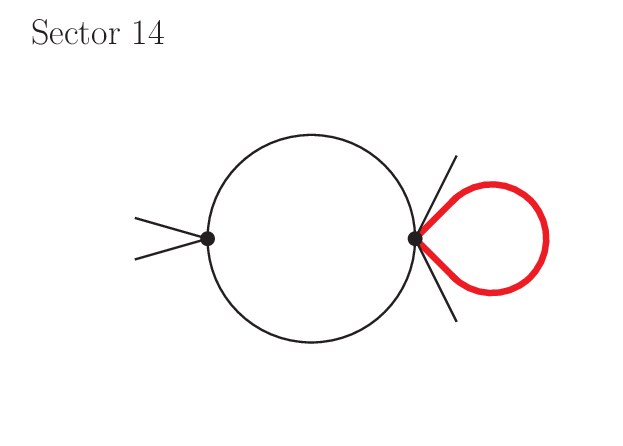}
\includegraphics[width=0.35\textwidth]{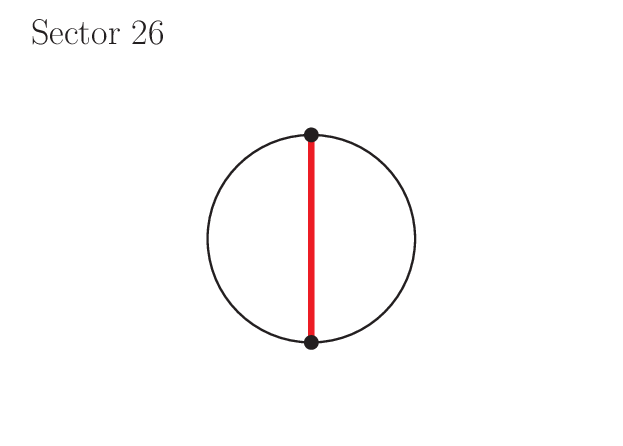}
\includegraphics[width=0.35\textwidth]{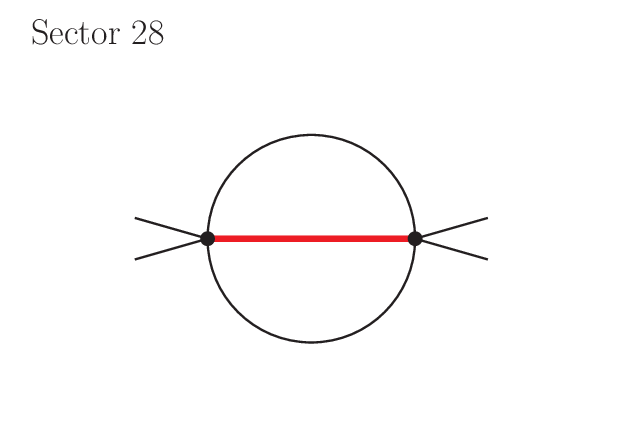}
\includegraphics[width=0.35\textwidth]{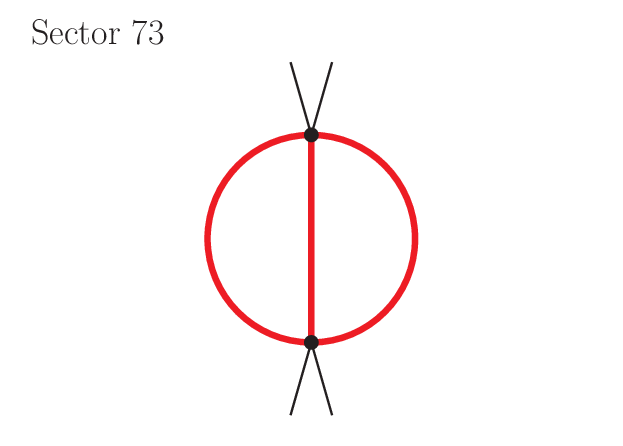}
\includegraphics[width=0.35\textwidth]{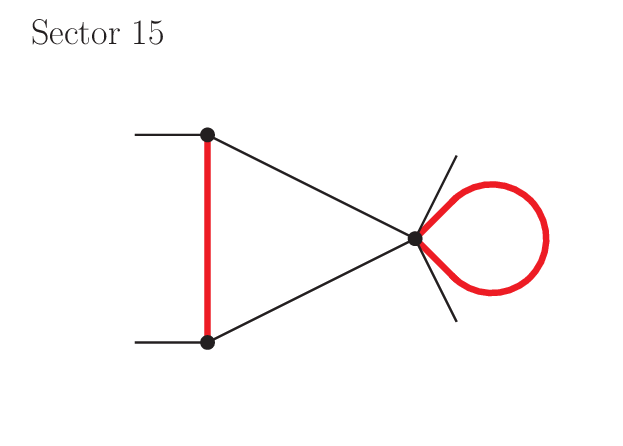}
\includegraphics[width=0.35\textwidth]{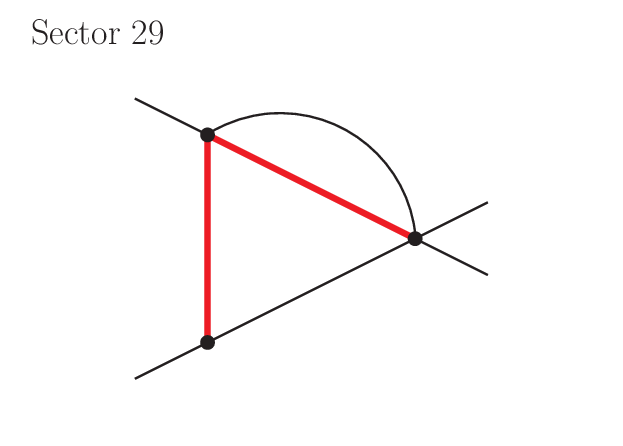}
\includegraphics[width=0.35\textwidth]{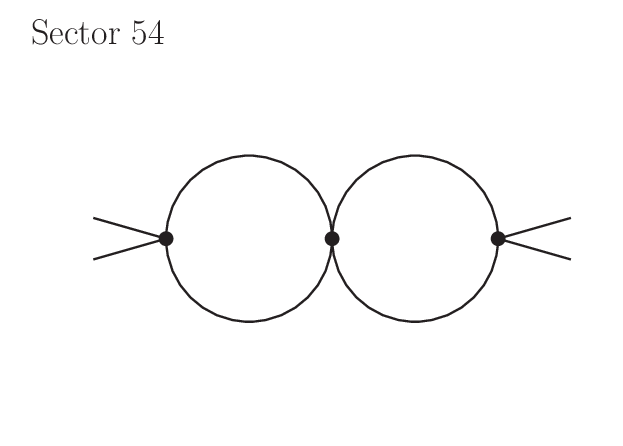}
\end{center}
\caption{\small
Master sectors for the planar double-box integral (part 1).
}
\end{figure}

\begin{figure}[H]
\begin{center}
\includegraphics[width=0.35\textwidth]{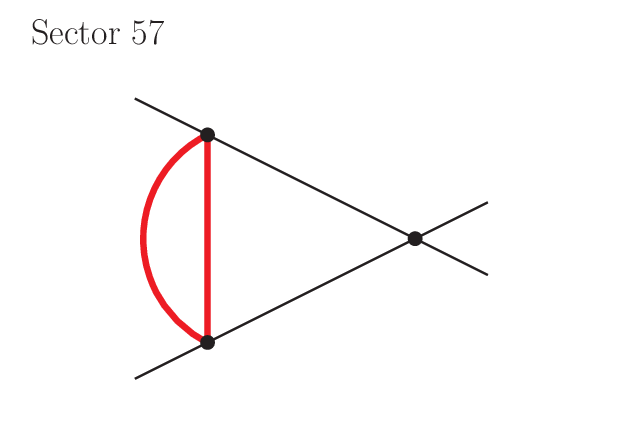}
\includegraphics[width=0.35\textwidth]{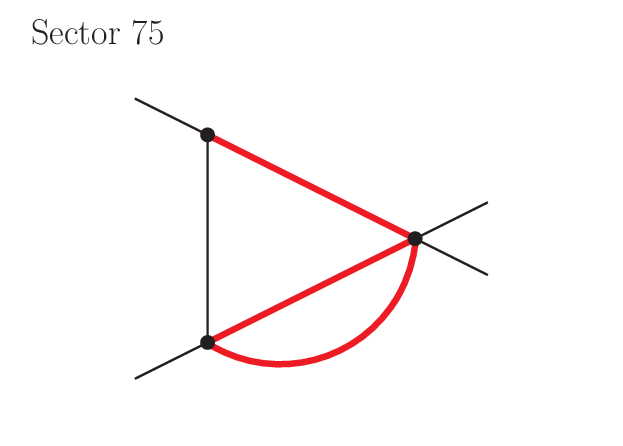}
\includegraphics[width=0.35\textwidth]{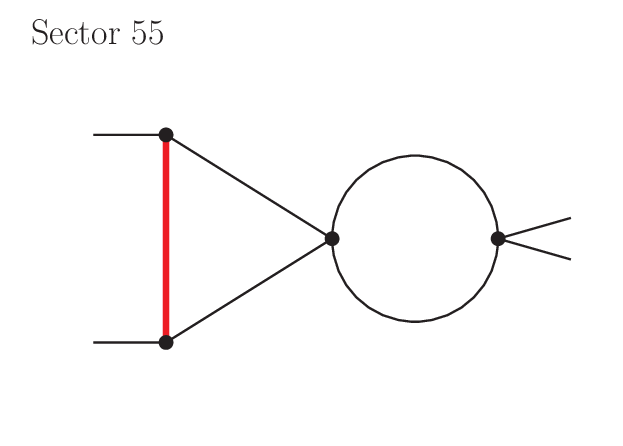}
\includegraphics[width=0.35\textwidth]{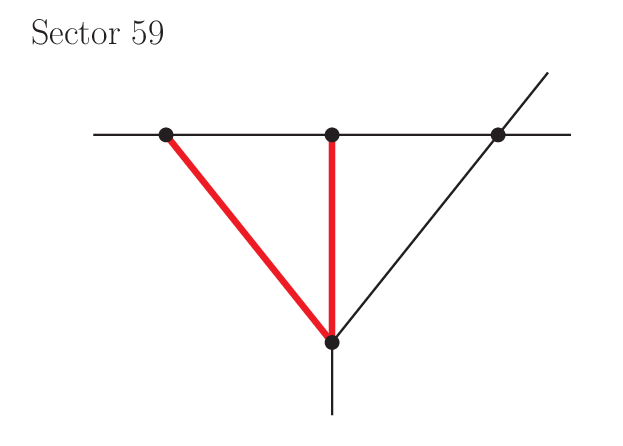}
\includegraphics[width=0.35\textwidth]{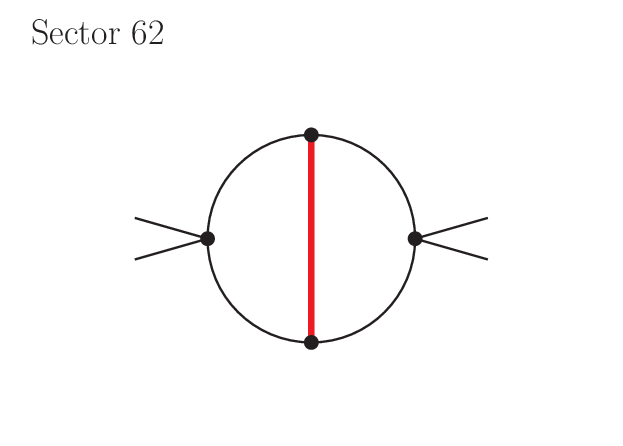}
\includegraphics[width=0.35\textwidth]{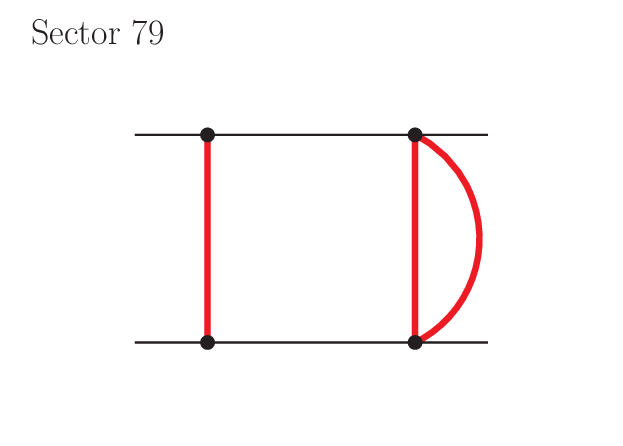}
\includegraphics[width=0.35\textwidth]{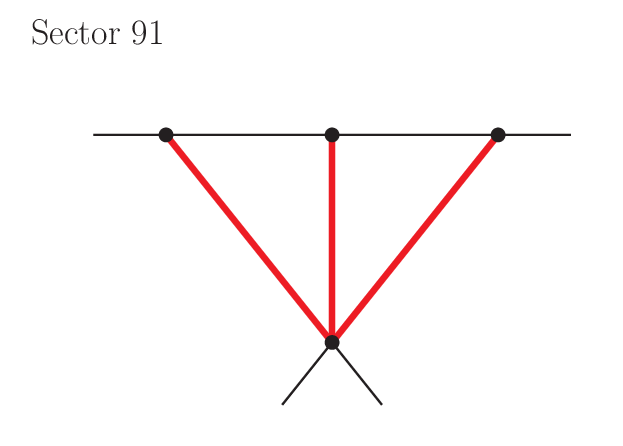}
\includegraphics[width=0.35\textwidth]{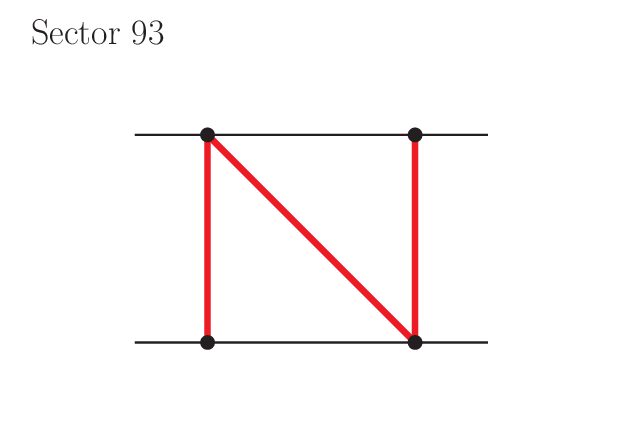}
\includegraphics[width=0.35\textwidth]{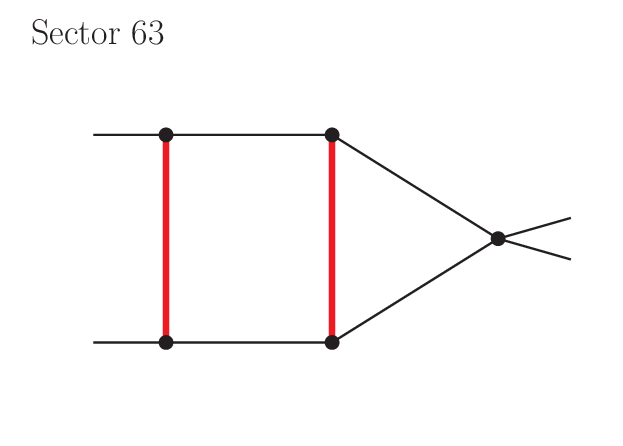}
\includegraphics[width=0.35\textwidth]{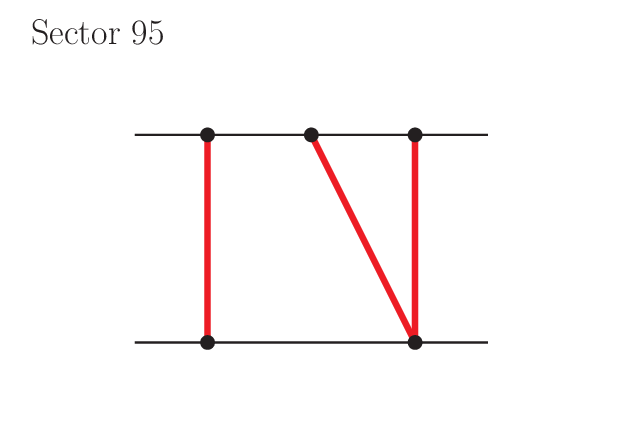}
\end{center}
\caption{\small
Master sectors for the planar double-box integral (part 2).
}
\end{figure}

\begin{figure}[H]
\begin{center}
\includegraphics[width=0.35\textwidth]{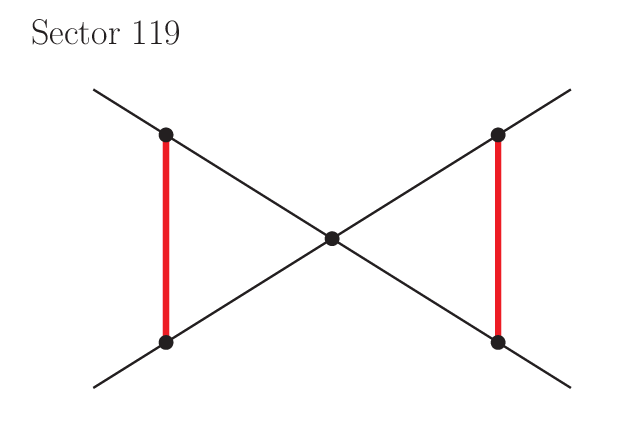}
\includegraphics[width=0.35\textwidth]{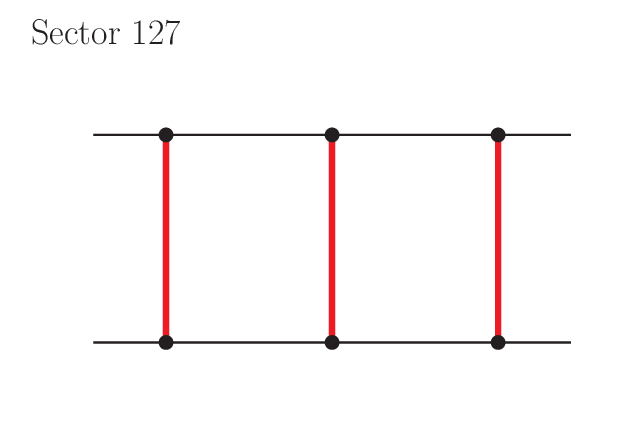}
\end{center}
\caption{\small
Master sectors for the planar double-box integral (part 3).
}
\end{figure}

\subsection{The family of the non-planar double-box integral}
\label{sect:nonplanar_diagrams}

\begin{figure}[H]
\begin{center}
\includegraphics[width=0.35\textwidth]{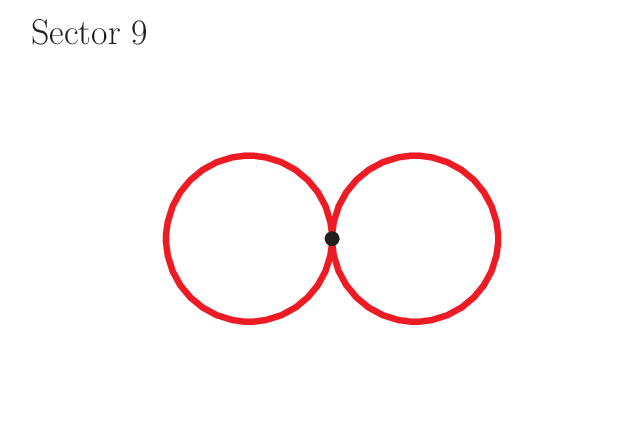}
\includegraphics[width=0.35\textwidth]{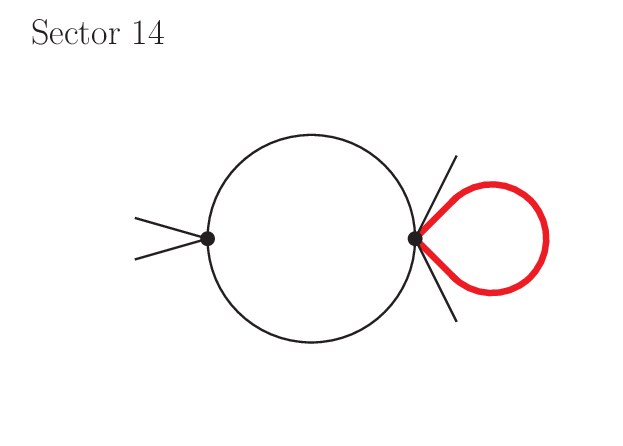}
\includegraphics[width=0.35\textwidth]{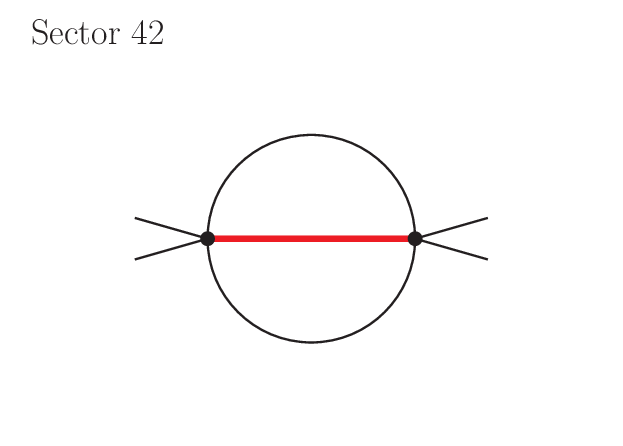}
\includegraphics[width=0.35\textwidth]{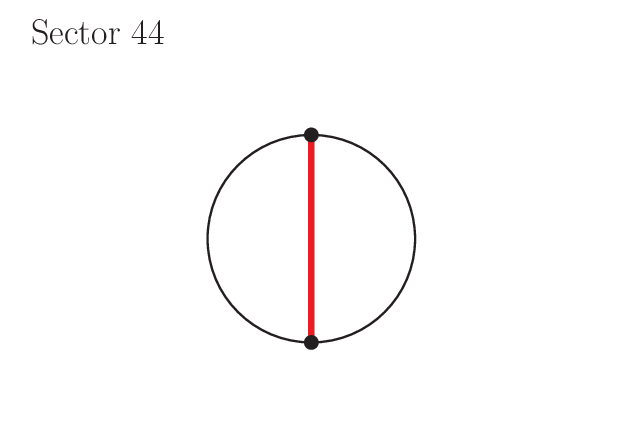}
\includegraphics[width=0.35\textwidth]{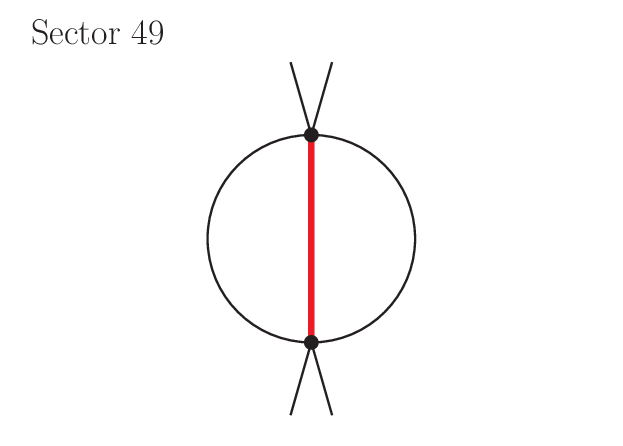}
\includegraphics[width=0.35\textwidth]{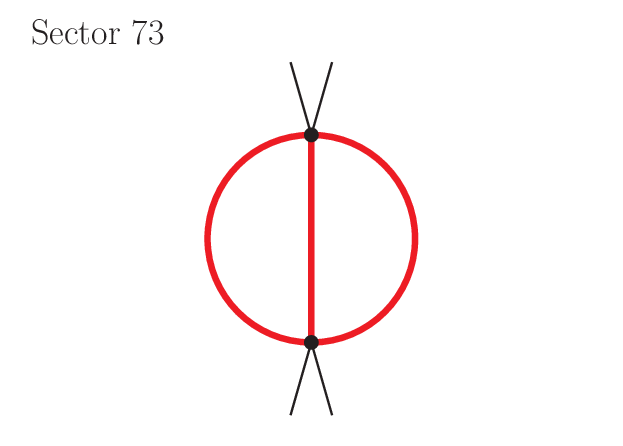}
\end{center}
\caption{\small
Master sectors for the non-planar double-box integral (part 1).
}
\end{figure}

\begin{figure}[H]
\begin{center}
\includegraphics[width=0.35\textwidth]{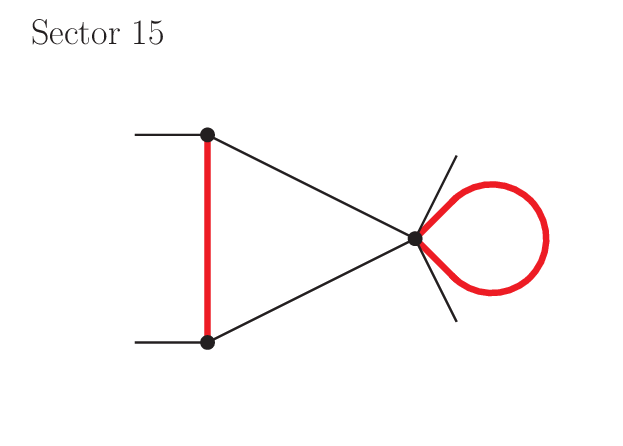}
\includegraphics[width=0.35\textwidth]{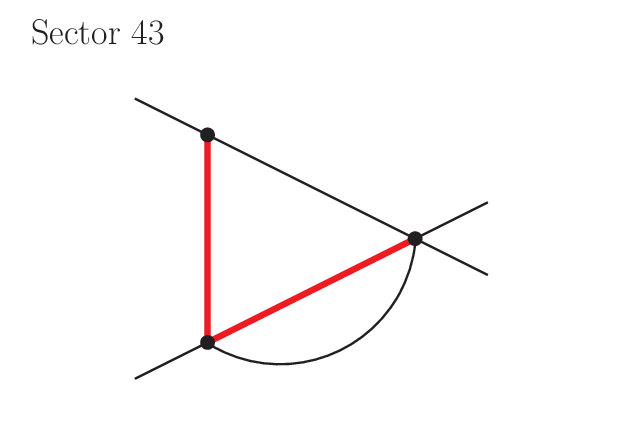}
\includegraphics[width=0.35\textwidth]{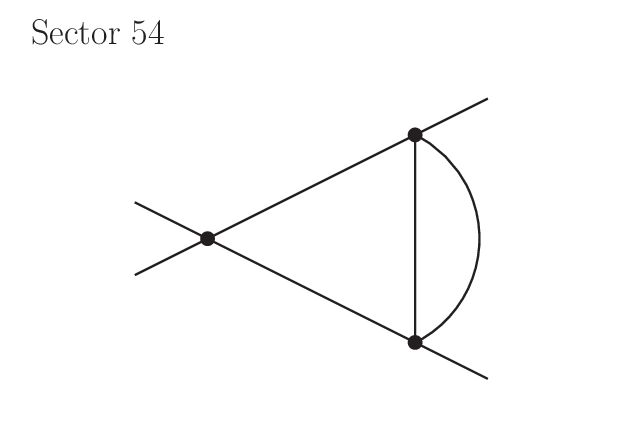}
\includegraphics[width=0.35\textwidth]{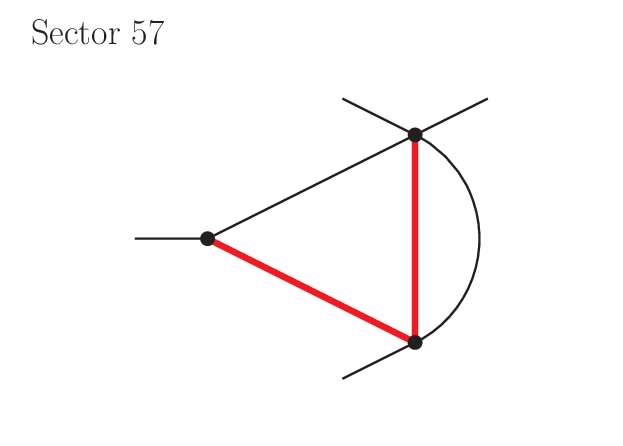}
\includegraphics[width=0.35\textwidth]{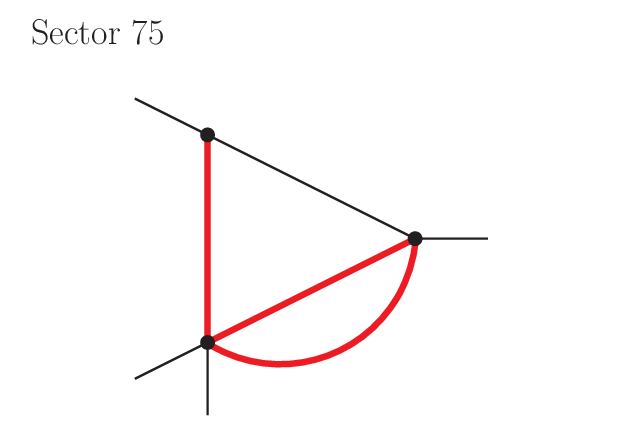}
\includegraphics[width=0.35\textwidth]{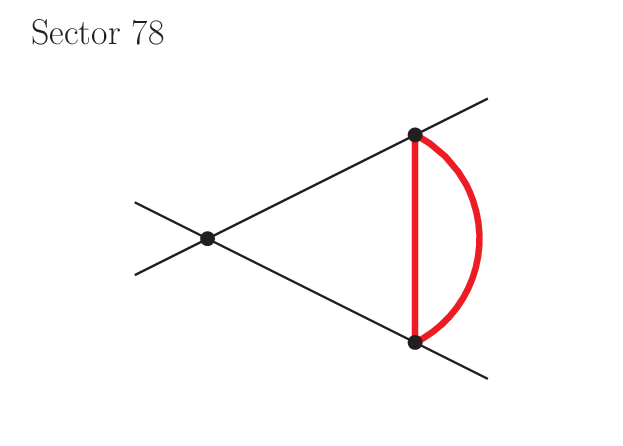}
\includegraphics[width=0.35\textwidth]{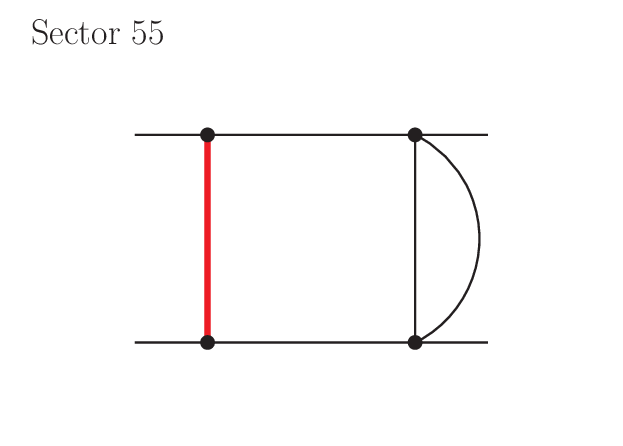}
\includegraphics[width=0.35\textwidth]{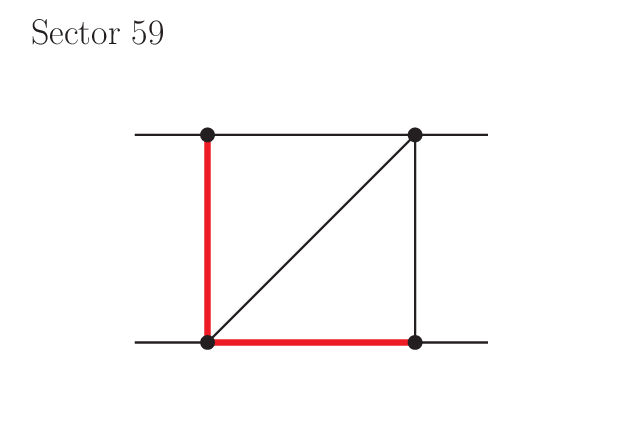}
\includegraphics[width=0.35\textwidth]{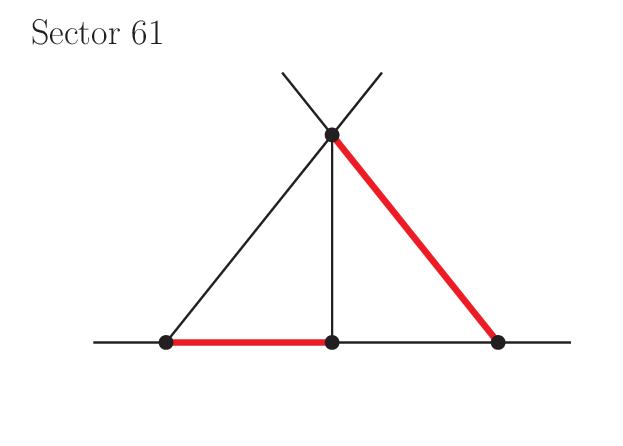}
\includegraphics[width=0.35\textwidth]{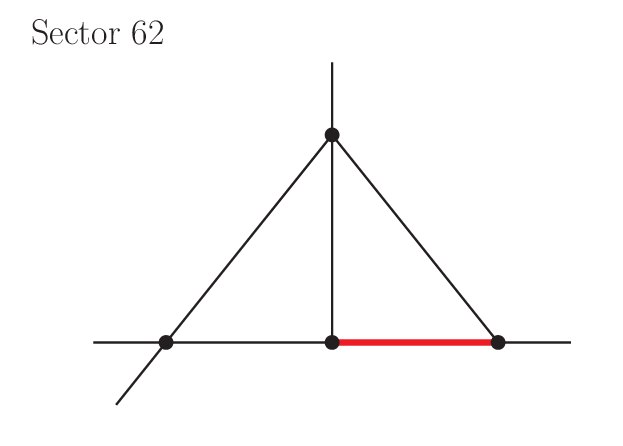}
\end{center}
\caption{\small
Master sectors for the non-planar double-box integral (part 2).
}
\end{figure}

\begin{figure}[H]
\begin{center}
\includegraphics[width=0.35\textwidth]{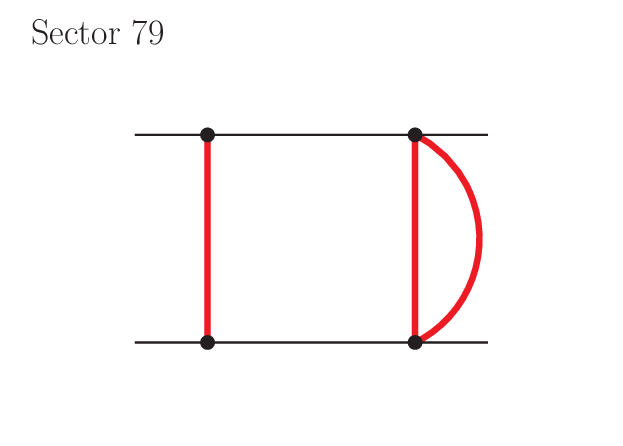}
\includegraphics[width=0.35\textwidth]{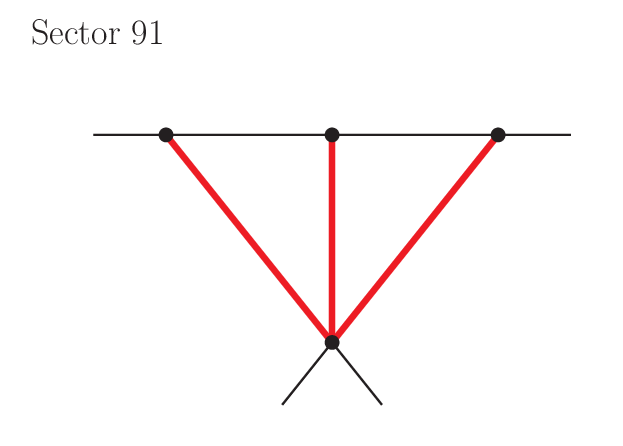}
\includegraphics[width=0.35\textwidth]{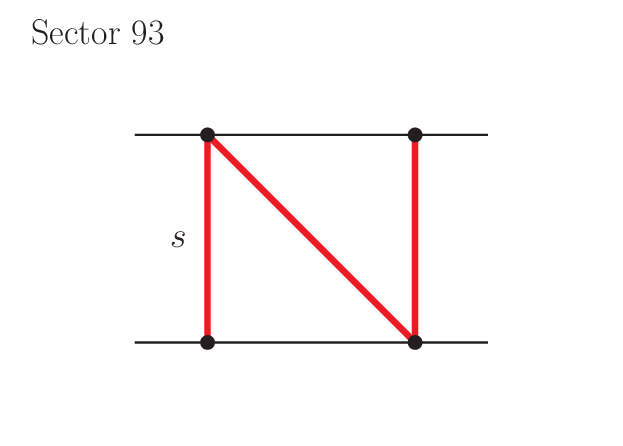}
\includegraphics[width=0.35\textwidth]{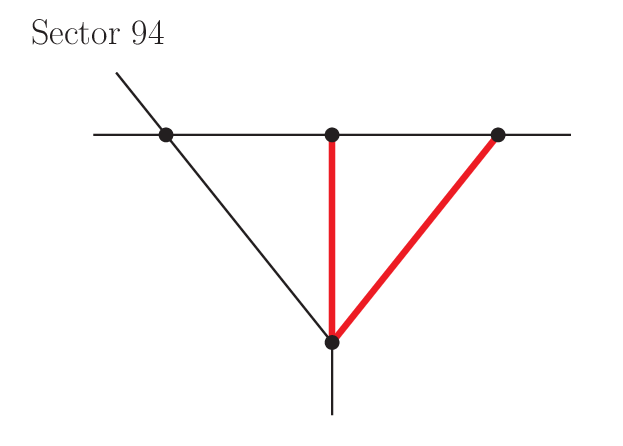}
\includegraphics[width=0.35\textwidth]{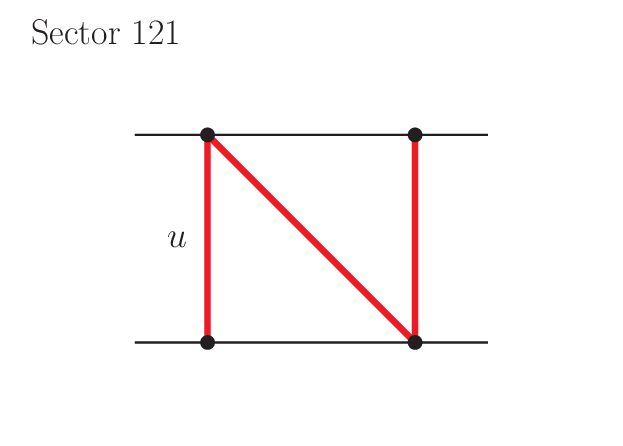}
\includegraphics[width=0.35\textwidth]{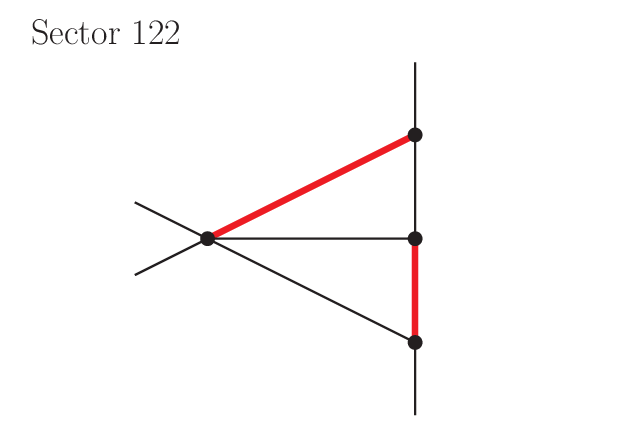}
\includegraphics[width=0.35\textwidth]{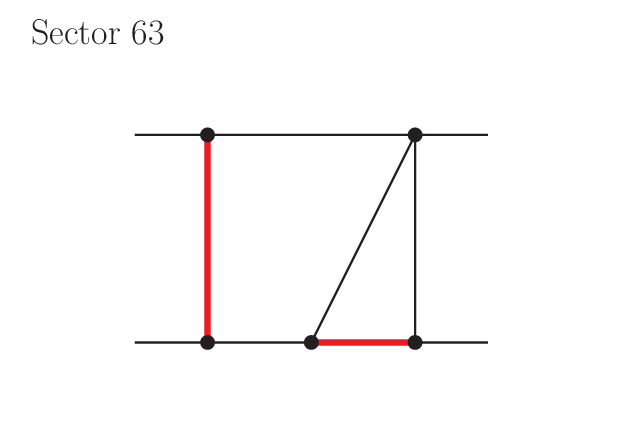}
\includegraphics[width=0.35\textwidth]{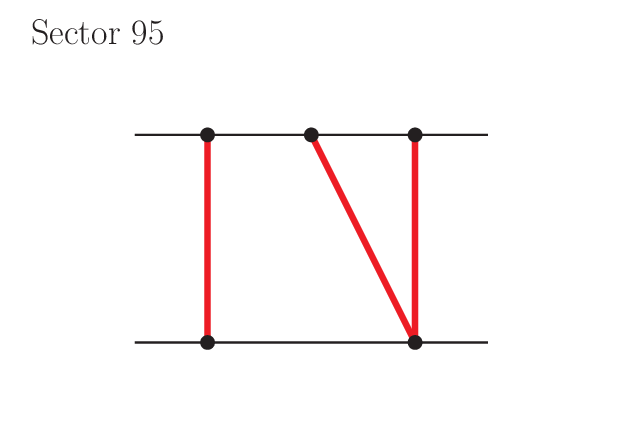}
\end{center}
\caption{\small
Master sectors for the non-planar double-box integral (part 3).
}
\end{figure}

\begin{figure}[H]
\begin{center}
\includegraphics[width=0.35\textwidth]{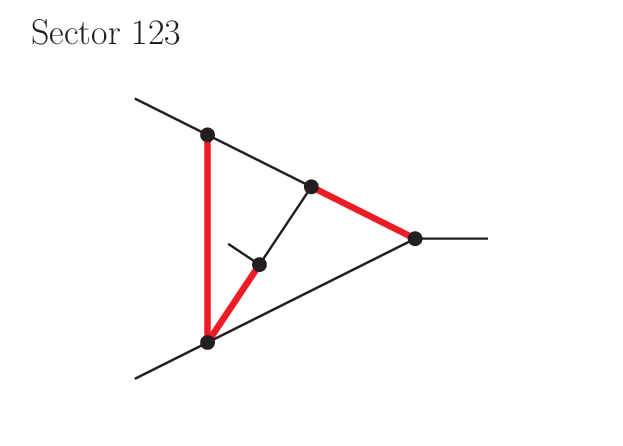}
\includegraphics[width=0.35\textwidth]{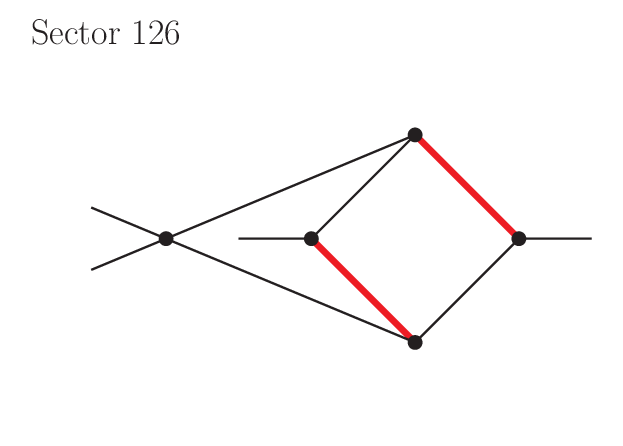}
\includegraphics[width=0.35\textwidth]{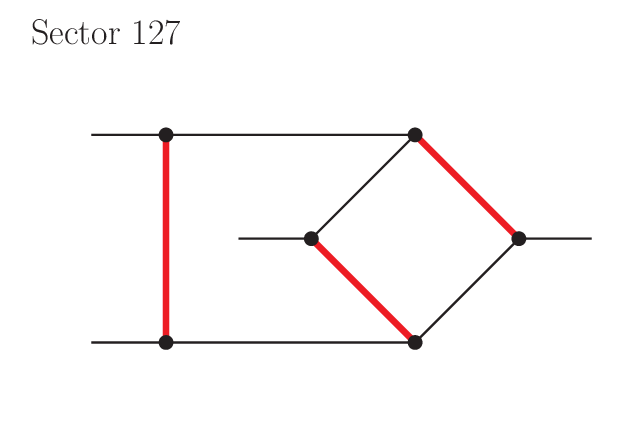}
\end{center}
\caption{\small
Master sectors for the non-planar double-box integral (part 4).
}
\end{figure}


\section{List of master integrals}
\label{sect:master_integrals_list}

In this appendix, we present the master integrals, which lead to a filtration-compatible differential equation.

\subsection{The family of the planar double-box integral}
\label{sect:planar_master_integrals_list}

For the planar family, we use for the filtration-compatible basis the following master integrals:
\begin{alignat}{2}
 \mbox{Sector 9:} \;\;\;\; &
 J^{P}_{1}
 & = \;\; & 
 \eps^2  \; \mathbf{D^-} I^{P}_{100100000},
 \nonumber \\
 \mbox{Sector 14:} \;\;\;\; &
 J^{P}_{2}
 & = \;\; & 
 \eps^2 \left(\frac{-s}{\mu^2}\right) \; \mathbf{D^-} I^{P}_{011100000},
 \nonumber \\
 \mbox{Sector 26:} \;\;\;\; &
 J^{P}_{3}
 & = \;\; & 
 \eps^2 \left(\frac{m^2}{\mu^2}\right) \; \mathbf{D^-} I^{P}_{010110000},
 \nonumber \\
 \mbox{Sector 28:} \;\;\;\; &
 J^{P}_{4}
 & = \;\; & 
 \eps^2 \left(\frac{m^2-s}{\mu^2}\right) \; \mathbf{D^-} I^{P}_{001110000},
 \nonumber \\
 &
 J^{P}_{5}
 & = \;\; & 
 \eps^2 \left[\left(\frac{m^2}{\mu^2}\right) \; \mathbf{D^-} I^{P}_{001110000} + \mathbf{D^-} I^{P}_{00111(-1)000}\right],
 \nonumber \\
 \mbox{Sector 73:} \;\;\;\; &
 J^{P}_{6}
 & = \;\; & 
 \eps^2 \; \mathbf{D^-} I^{P}_{100100100},
 \nonumber \\
 &
 J^{P}_{7}
 & = \;\; & 
 \frac{m^2}{\eps} \frac{\partial}{\partial m^2} J^{P}_{6},
 \nonumber \\
 \mbox{Sector 15:} \;\;\;\; &
 J^{P}_{8}
 & = \;\; & 
 \eps^3 \left(\frac{-s}{\mu^2}\right) I^{P}_{111200000},
 \nonumber \\
 \mbox{Sector 29:} \;\;\;\; &
 J^{P}_{9}
 & = \;\; & 
 \eps^2 \left(\frac{-s}{\mu^2}\right)
 \left[ \left(\frac{m^2}{\mu^2}\right) \; \mathbf{D^-} I^{P}_{101110000} 
        - I^{P}_{002120000} + \frac{1}{2} I^{P}_{002210000}
 \right],
 \nonumber \\
 &
 J^{P}_{10}
 & = \;\; & 
 \eps^3 \left(\frac{-s}{\mu^2}\right) I^{P}_{101210000},
 \nonumber \\
 \mbox{Sector 54:} \;\;\;\; &
 J^{P}_{11}
 & = \;\; & 
 \eps^2 \left(\frac{s^2}{\mu^4}\right) \mathbf{D^-} I^{P}_{011011000},
 \nonumber \\
 \mbox{Sector 57:} \;\;\;\; &
 J^{P}_{12}
 & = \;\; & 
 \eps^2 
 \left[\left(\frac{-s}{\mu^2}\right) I^{P}_{200121000} + \frac{\eps}{2(1+2\eps)} \left(\frac{\mu^2}{m^2}\right) I^{P}_{200200000}\right],
 \nonumber \\
 &
 J^{P}_{13}
 & = \;\; & 
 \eps^3 \left(\frac{-s}{\mu^2}\right) I^{P}_{200111000},
 \nonumber \\
 \mbox{Sector 75:} \;\;\;\; &
 J^{P}_{14}
 & = \;\; & 
 \eps^3 \left(\frac{-t}{\mu^2}\right) I^{P}_{110200100},
 \nonumber \\
 \mbox{Sector 55:} \;\;\;\; &
 J^{P}_{15}
 & = \;\; & 
 \eps^3 \left(\frac{s^2}{\mu^4}\right) I^{P}_{111021000},
 \nonumber \\
 \mbox{Sector 59:} \;\;\;\; &
 J^{P}_{16}
 & = \;\; & 
 \eps^4 \left(\frac{-s}{\mu^2}\right) I^{P}_{110111000},
 \nonumber \\
 \mbox{Sector 62:} \;\;\;\; &
 J^{P}_{17}
 & = \;\; & 
 \eps^3 \left(1-2\eps\right) \left(\frac{-s}{\mu^2}\right) I^{P}_{011111000},
 \nonumber \\
 \mbox{Sector 79:} \;\;\;\; &
 J^{P}_{18}
 & = \;\; & 
 \eps^3 \left(\frac{-s}{\mu^2}\right) I^{P}_{111200100},
 \nonumber \\
 &
 J^{P}_{19}
 & = \;\; & 
 \eps^3 \left(1-2\eps\right) \left(\frac{-s}{\mu^2}\right) I^{P}_{111100100},
 \nonumber \\
 &
 J^{P}_{20}
 & = \;\; & 
 \frac{m^2}{\eps} \frac{\partial}{\partial m^2} J^{P}_{18},
 \nonumber \\
 \mbox{Sector 91:} \;\;\;\; &
 J^{P}_{21}
 & = \;\; & 
 \eps^4 \left(\frac{-t}{\mu^2}\right) I^{P}_{110110100},
 \nonumber \\
 &
 J^{P}_{22}
 & = \;\; & 
 \eps^3 \left(\frac{-t}{\mu^2}\right) \left(\frac{m^2}{\mu^2}\right) I^{P}_{110210100},
 \nonumber \\
 \mbox{Sector 93:} \;\;\;\; &
 J^{P}_{23}
 & = \;\; & 
 \eps^3 \left(\frac{-s}{\mu^2}\right) I^{P}_{101210100},
 \nonumber \\
 &
 J^{P}_{24}
 & = \;\; & 
 \eps^4 \left(\frac{-s-t}{\mu^2}\right) I^{P}_{101110100},
 \nonumber \\
 &
 J^{P}_{25}
 & = \;\; & 
 \eps^3 \left(\frac{-s-t}{\mu^2}\right) \left(\frac{m^2}{\mu^2}\right) I^{P}_{101110200},
 \nonumber \\
 &
 J^{P}_{26}
 & = \;\; & 
 \eps^3 \left(\frac{-s}{\mu^2}\right) \left(\frac{m^2}{\mu^2}\right) \left( I^{P}_{101120100} + I^{P}_{101110200} \right),
 \nonumber \\
 &
 J^{P}_{27}
 & = \;\; & 
 \frac{m^2}{\eps} \frac{\partial}{\partial m^2} J^{P}_{23},
 \nonumber \\
 \mbox{Sector 63:} \;\;\;\; &
 J^{P}_{28}
 & = \;\; & 
 \eps^4 \left(\frac{s^2}{\mu^4}\right) I^{P}_{111111000},
 \nonumber \\
 \mbox{Sector 95:} \;\;\;\; &
 J^{P}_{29}
 & = \;\; & 
 \eps^4 \left(\frac{-s}{\mu^2}\right) \left(\frac{m^2-t}{\mu^2}\right) I^{P}_{111110100},
 \nonumber \\
 &
 J^{P}_{30}
 & = \;\; & 
 \eps^4 \left(\frac{-s}{\mu^2}\right) I^{P}_{1111101\left(-1\right)0},
 \nonumber \\
 \mbox{Sector 119:} \;\;\;\; &
 J^{P}_{31}
 & = \;\; & 
 \eps^4 \left(\frac{s^2}{\mu^4}\right) I^{P}_{111011100},
 \nonumber \\
 \mbox{Sector 127:} \;\;\;\; &
 J^{P}_{32}
 & = \;\; & 
 \eps^4 \left(\frac{s^2}{\mu^4}\right) I^{P}_{111111100},
 \nonumber \\
 &
 J^{P}_{33}
 & = \;\; & 
 \eps^4 \left(\frac{s^2}{\mu^4}\right) I^{P}_{1111111(-1)0}
 - \frac{2m^2+s}{m^2-t} J^{P}_{29},
 \nonumber \\
 &
 J^{P}_{34}
 & = \;\; & 
 \eps^4 \left(\frac{-s}{\mu^2}\right) \left( I^{P}_{1111111(-1)(-1)} + 2 \frac{\left(m^2-t\right)}{\mu^2} I^{P}_{1111111(-1)0} \right)
 \nonumber \\
 & & & 
 - \frac{t}{s} J^{P}_{31}
 - \frac{2\left(2m^2\left(s+t\right)+st\right)}{s^2} J^{P}_{28}
 - \frac{s}{t} J^{P}_{21}
 - \frac{2}{s} \left( \frac{s+t}{1-2\eps} - t \right)  J^{P}_{17}
 + \frac{4t}{s} J^{P}_{16},
 \nonumber \\
 &
 J^{P}_{35}
 & = \;\; & 
 \frac{m^2}{\eps} \frac{\partial}{\partial m^2} J^{P}_{32}.
\end{alignat}

\subsection{The family of the non-planar double-box integral}
\label{sect:nonplanar_master_integrals_list}

For the non-planar double box integral, we use the following basis of master integrals:
\begin{alignat}{2}
 \mbox{Sector 9:} \;\;\;\; &
 J^{NP}_{1}
 & = \;\; & 
 \eps^2  \; \mathbf{D^-} I^{NP}_{100100000},
 \nonumber \\
 \mbox{Sector 14:} \;\;\;\; &
 J^{NP}_{2}
 & = \;\; & 
 \eps^2 \left(\frac{-s}{\mu^2}\right) \; \mathbf{D^-} I^{NP}_{011100000},
 \nonumber \\
 \mbox{Sector 42:} \;\;\;\; &
 J^{NP}_{3}
 & = \;\; & 
 \eps^2 \left(\frac{m^2-s}{\mu^2}\right) \; \mathbf{D^-} I^{NP}_{010101000},
 \nonumber \\
 &
 J^{NP}_{4}
 & = \;\; & 
 \eps^2 \left[ \mathbf{D^-} I^{NP}_{(-1)10101000} - \left(\frac{m^2}{\mu^2}\right) \; \mathbf{D^-} I^{NP}_{010101000} \right],
 \nonumber \\
 \mbox{Sector 44:} \;\;\;\; &
 J^{NP}_{5}
 & = \;\; & 
 \eps^2 \left(\frac{m^2}{\mu^2}\right) \; \mathbf{D^-} I^{NP}_{001101000},
 \nonumber \\
 \mbox{Sector 49:} \;\;\;\; &
 J^{NP}_{6}
 & = \;\; & 
 \eps^2 \left(\frac{m^2+s+t}{\mu^2}\right) \; \mathbf{D^-} I^{NP}_{100011000},
 \nonumber \\
 &
 J^{NP}_{7}
 & = \;\; & 
 \eps^2 \; \mathbf{D^-} I^{NP}_{1(-1)0011000},
 \nonumber \\
 \mbox{Sector 73:} \;\;\;\; &
 J^{NP}_{8}
 & = \;\; & 
 \eps^2 \; \mathbf{D^-} I^{NP}_{100100100},
 \nonumber \\
 &
 J^{NP}_{9}
 & = \;\; & 
 \frac{m^2}{\eps} \frac{\partial}{\partial m^2} J^{NP}_{8},
 \nonumber \\
 \mbox{Sector 15:} \;\;\;\; &
 J^{NP}_{10}
 & = \;\; & 
 \eps^3 \left(\frac{-s}{\mu^2}\right) I^{NP}_{111200000},
 \nonumber \\
 \mbox{Sector 43:} \;\;\;\; &
 J^{NP}_{11}
 & = \;\; & 
 \eps^3 \left(\frac{-s}{\mu^2}\right) I^{NP}_{110201000},
 \nonumber \\
 &
 J^{NP}_{12}
 & = \;\; & 
 \eps^3 \left(\frac{-s}{\mu^2}\right) I^{NP}_{110102000},
 \nonumber \\
 \mbox{Sector 54:} \;\;\;\; &
 J^{NP}_{13}
 & = \;\; & 
 \eps^3 \left(\frac{-s}{\mu^2}\right) I^{NP}_{011021000},
 \nonumber \\
 \mbox{Sector 57:} \;\;\;\; &
 J^{NP}_{14}
 & = \;\; & 
 \eps^3 \left(\frac{s+t}{\mu^2}\right) I^{NP}_{200111000},
 \nonumber \\
 &
 J^{NP}_{15}
 & = \;\; & 
 \eps^3 \left(\frac{s+t}{\mu^2}\right) I^{NP}_{100112000},
 \nonumber \\
 \mbox{Sector 75:} \;\;\;\; &
 J^{NP}_{16}
 & = \;\; & 
 \eps^3 \left(\frac{-t}{\mu^2}\right) I^{NP}_{110200100},
 \nonumber \\
 \mbox{Sector 78:} \;\;\;\; &
 J^{NP}_{17}
 & = \;\; & 
 \eps^2 \left[\left(\frac{-s}{\mu^2}\right) I^{NP}_{021100200} + \left(\frac{\mu^2}{m^2}\right) \frac{\eps}{2(1+2\eps)} I^{NP}_{000200200}\right],
 \nonumber \\
 &
 J^{NP}_{18}
 & = \;\; & 
 \eps^3 \left(\frac{-s}{\mu^2}\right) I^{NP}_{011100200},
 \nonumber \\
 \mbox{Sector 55:} \;\;\;\; &
 J^{NP}_{19}
 & = \;\; & 
 \eps^3 (1 - 2 \eps) \left(\frac{-s}{\mu^2}\right) I^{NP}_{111011000},
 \nonumber \\
 &
 J^{NP}_{20}
 & = \;\; & 
 \eps^3 \left(\frac{-s}{\mu^2}\right) \left(\frac{m^2+s+t}{\mu^2}\right) I^{NP}_{111021000},
 \nonumber \\
 \mbox{Sector 59:} \;\;\;\; &
 J^{NP}_{21}
 & = \;\; & 
 \eps^4 \left(\frac{-t}{\mu^2}\right) I^{NP}_{110111000},
 \nonumber \\
 &
 J^{NP}_{22}
 & = \;\; & 
 \eps^3 \left(\frac{m^2}{\mu^2}\right) \left(\frac{-t}{\mu^2}\right) I^{NP}_{210111000},
 \nonumber \\
 &
 J^{NP}_{23}
 & = \;\; & 
 \eps^3 \left(\frac{-m^2 t + s^2 + s t}{\mu^4}\right) I^{NP}_{110112000},
 \nonumber \\
 &
 J^{NP}_{24}
 & = \;\; & 
 \eps^3 \left(\frac{m^2}{\mu^2}\right) \left(\frac{-t}{\mu^2}\right) I^{NP}_{110211000},
 \nonumber \\
 \mbox{Sector 61:} \;\;\;\; &
 J^{NP}_{25}
 & = \;\; & 
 \eps^4 \left(\frac{-s-t}{\mu^2}\right) I^{NP}_{101111000},
 \nonumber \\
 &
 J^{NP}_{26}
 & = \;\; & 
 \eps^3 \left(\frac{m^2}{\mu^2}\right) \left(\frac{-s-t}{\mu^2}\right) I^{NP}_{101112000},
 \nonumber \\
 \mbox{Sector 62:} \;\;\;\; &
 J^{NP}_{27}
 & = \;\; & 
 \eps^4 \left(\frac{-s}{\mu^2}\right) I^{NP}_{011111000},
 \nonumber \\
 &
 J^{NP}_{28}
 & = \;\; & 
 \eps^3 \left(\frac{m^2}{\mu^2}\right) \left(\frac{-s}{\mu^2}\right) I^{NP}_{011112000},
 \nonumber \\
 \mbox{Sector 79:} \;\;\;\; &
 J^{NP}_{29}
 & = \;\; & 
 \eps^3 \left(\frac{-s}{\mu^2}\right) I^{NP}_{111200100},
 \nonumber \\
 &
 J^{NP}_{30}
 & = \;\; & 
 \eps^3 \left(1-2\eps\right) \left(\frac{-s}{\mu^2}\right) I^{NP}_{111100100},
 \nonumber \\
 &
 J^{NP}_{31}
 & = \;\; & 
 \frac{m^2}{\eps} \frac{\partial}{\partial m^2} J^{NP}_{29},
 \nonumber \\
 \mbox{Sector 91:} \;\;\;\; &
 J^{NP}_{32}
 & = \;\; & 
 \eps^4 \left(\frac{-t}{\mu^2}\right) I^{NP}_{110110100},
 \nonumber \\
 &
 J^{NP}_{33}
 & = \;\; & 
 \eps^3 \left(\frac{-t}{\mu^2}\right) \left(\frac{m^2}{\mu^2}\right) I^{NP}_{110210100},
 \nonumber \\
 \mbox{Sector 93:} \;\;\;\; &
 J^{NP}_{34}
 & = \;\; & 
 \eps^3 \left(\frac{-s}{\mu^2}\right) I^{NP}_{101110200},
 \nonumber \\
 &
 J^{NP}_{35}
 & = \;\; & 
 \eps^4 \left(\frac{-s-t}{\mu^2}\right) I^{NP}_{101110100},
 \nonumber \\
 &
 J^{NP}_{36}
 & = \;\; & 
 \eps^3 \left(\frac{-s-t}{\mu^2}\right) \left(\frac{m^2}{\mu^2}\right) I^{NP}_{101210100},
 \nonumber \\
 &
 J^{NP}_{37}
 & = \;\; & 
 \eps^3 \left(\frac{-s}{\mu^2}\right) \left(\frac{m^2}{\mu^2}\right) \left( I^{NP}_{101120100} + I^{NP}_{101210100} \right),
 \nonumber \\
 &
 J^{NP}_{38}
 & = \;\; & 
 \frac{m^2}{\eps} \frac{\partial}{\partial m^2} J^{NP}_{34},
 \nonumber \\
 \mbox{Sector 94:} \;\;\;\; &
 J^{NP}_{39}
 & = \;\; & 
 \eps^4 \left(\frac{-s}{\mu^2}\right) I^{NP}_{011110100},
 \nonumber \\
 \mbox{Sector 121:} \;\;\;\; &
 J^{NP}_{40}
 & = \;\; & 
 \eps^3 \left(\frac{s+t}{\mu^2}\right) I^{NP}_{200111100},
 \nonumber \\
 &
 J^{NP}_{41}
 & = \;\; & 
 \eps^4 \left(\frac{s}{\mu^2}\right) I^{NP}_{100111100},
 \nonumber \\
 &
 J^{NP}_{42}
 & = \;\; & 
 \eps^3 \left(\frac{s}{\mu^2}\right) \left(\frac{m^2}{\mu^2}\right) I^{NP}_{100211100},
 \nonumber \\
 &
 J^{NP}_{43}
 & = \;\; & 
 \eps^3 \left(\frac{s+t}{\mu^2}\right) \left(\frac{m^2}{\mu^2}\right) \left( I^{NP}_{100121100} + I^{NP}_{100211100} \right),
 \nonumber \\
 &
 J^{NP}_{44}
 & = \;\; & 
 \frac{m^2}{\eps} \frac{\partial}{\partial m^2} J^{NP}_{40},
 \nonumber \\
 \mbox{Sector 122:} \;\;\;\; &
 J^{NP}_{45}
 & = \;\; & 
 \eps^4 \left(\frac{-s}{\mu^2}\right) I^{NP}_{010111100},
 \nonumber \\
 &
 J^{NP}_{46}
 & = \;\; & 
 \eps^3 \left(\frac{-s}{\mu^2}\right) \left(\frac{m^2}{\mu^2}\right) I^{NP}_{020111100},
 \nonumber \\
 \mbox{Sector 63:} \;\;\;\; &
 J^{NP}_{47}
 & = \;\; & 
  \eps^4 \left(\frac{-s}{\mu^2}\right) \left(\frac{m^2+s+t}{\mu^2}\right) I^{NP}_{111111000},
 \nonumber \\
 &
 J^{NP}_{48}
 & = \;\; & 
  \eps^3 \left(\frac{m^2}{\mu^2}\right) \left( 2 I^{NP}_{111112000} + I^{NP}_{111211000} \right),
 \nonumber \\
 &
 J^{NP}_{49}
 & = \;\; & 
  \eps^4 \left(\frac{-s}{\mu^2}\right) \left( I^{NP}_{1111110\left(-1\right)0} + \frac{2m^2}{\mu^2} I^{NP}_{111111000} \right),
 \nonumber \\
 \mbox{Sector 95:} \;\;\;\; &
 J^{NP}_{50}
 & = \;\; & 
 \eps^4 \left(\frac{-s}{\mu^2}\right) \left(\frac{m^2-t}{\mu^2}\right) I^{NP}_{111110100},
 \nonumber \\
 &
 J^{NP}_{51}
 & = \;\; & 
 \eps^4 \left(\frac{-s}{\mu^2}\right) I^{NP}_{1111101\left(-1\right)0},
 \nonumber \\
 \mbox{Sector 123:} \;\;\;\; &
 J^{NP}_{52}
 & = \;\; & 
 \eps^4 \left( \frac{-s m^2}{\mu^4} \right) I^{NP}_{110111100},
 \nonumber \\
 &
 J^{NP}_{53}
 & = \;\; & 
 4 \eps^4 \left[ 
  \left( \frac{-t}{\mu^2} \right) I^{NP}_{11\left(-1\right)111100}
  + \left( \frac{-s}{\mu^2} \right) I^{NP}_{1101111\left(-1\right)0}
 \right],
 \nonumber \\
 &
 J^{NP}_{54}
 & = \;\; & 
 4 \eps^4 \left[
     \left( \frac{-s-t}{\mu^2} \right) I^{NP}_{1101111\left(-1\right)0}
     + \left( \frac{-s}{\mu^2} \right) I^{NP}_{11011110\left(-1\right)}
 \right],
 \nonumber \\
 &
 J^{NP}_{55}
 & = \;\; & 
 \eps^3 \left( \frac{\left(-s\right)m^2\left(m^2-s-t\right)}{\mu^6} \right) I^{NP}_{110211100},
 \nonumber \\
 &
 J^{NP}_{56}
 & = \;\; & 
 \frac{m^2}{\eps} \frac{\partial}{\partial m^2} J^{NP}_{52},
 \nonumber \\
 &
 J^{NP}_{57}
 & = \;\; & 
 \frac{t}{\eps} \frac{\partial}{\partial t} J^{NP}_{52},
 \nonumber \\
 &
 J^{NP}_{58}
 & = \;\; & 
 \frac{1}{\eps^2} \left( m^2 \frac{\partial}{\partial m^2} \right)^2 J^{NP}_{52},
 \nonumber \\
 &
 J^{NP}_{59}
 & = \;\; & 
 4 \eps^4 \left[ 
    \left( \frac{m^2\left(-s-5t\right)+3\left(-t\right)\left(-s-t\right)}{\mu^4} \right) I^{NP}_{110111100} 
    - 2 \left( \frac{-t}{\mu^2} \right) I^{NP}_{11\left(-1\right)111100} 
 \right. \nonumber \\
 & & & \left.
    + \left( \frac{-s-3t}{\mu^2} \right) I^{NP}_{1101111\left(-1\right)0} 
    - \left( \frac{-s}{\mu^2} \right) I^{NP}_{11011110\left(-1\right)}
 \right],
 \nonumber \\
 \mbox{Sector 126:} \;\;\;\; &
 J^{NP}_{60}
 & = \;\; & 
 \eps^4 \left(\frac{-s}{\mu^2}\right) I^{NP}_{011111100},
 \nonumber \\
 &
 J^{NP}_{61}
 & = \;\; & 
 \eps^4 \left(\frac{s}{s+2t}\right) 
 \left[ \left(\frac{-s}{\mu^2}\right) I^{NP}_{(-1)11111100} 
        + \frac{\left(2s+m^2\right)s-\left(4m^2-s\right) t}{3 \mu^4} I^{NP}_{011111100} 
 \right]
 \nonumber \\
 & & &
 - \left(\frac{s}{s+2t}\right) J^{NP}_{45},
 \nonumber \\
 &
 J^{NP}_{62}
 & = \;\; & 
 \frac{m^2}{\eps} \frac{\partial}{\partial m^2} J^{NP}_{60},
 \nonumber \\
 \mbox{Sector 127:} \;\;\;\; &
 J^{NP}_{63}
 & = \;\; & 
 \eps^4 \left( \frac{-s}{\mu^2} \right) I^{NP}_{111111100},
 \nonumber \\
 &
 J^{NP}_{64}
 & = \;\; & 
 \eps^4 \left( \frac{-s}{\mu^2} \right) \left( I^{NP}_{1111111\left(-1\right)0} + \frac{m^2-t}{\mu^2} I^{NP}_{111111100} \right),
 \nonumber \\
 &
 J^{NP}_{65}
 & = \;\; & 
 4 \eps^4 \left( 
                            \frac{-s}{\mu^2} \right) \left( I^{NP}_{1111111\left(-2\right)0}
                            + 2 \frac{\left(m^2-t\right)}{\mu^2} I^{NP}_{1111111\left(-1\right)0}
                            + \frac{\left(m^2-t\right)^2}{\mu^4} I^{NP}_{111111100} 
                      \right),
 \nonumber \\
 &
 J^{NP}_{66}
 & = \;\; & 
 \frac{m^2}{\eps} \frac{\partial}{\partial m^2} J^{NP}_{63},
 \nonumber \\
 &
 J^{NP}_{67}
 & = \;\; & 
 \frac{m^2}{\eps} \frac{\partial}{\partial m^2} J^{NP}_{64}.
\end{alignat}

\section{Numerical values at the reference point}
\label{sect:numerical_values_reference_point}

In this appendix we give the numerical values of all master integrals in the basis $J$ at the
reference kinematic point defined by eq.~(\ref{eq:num_vals_doublebox}).
The values for the planar family are given in table~\ref{table_numerical_results_topo_P},
the values for the non-planar family are given in table~\ref{table_numerical_results_topo_NP}.

{\small
\begin{longtable}{|l|lllll|}
 \hline 
 & $\eps^0$ & $\eps^1$ & $\eps^2$ & $\eps^3$ & $\eps^4$ \\
 \hline 
$J^{P}_{ 1}$ & $        1$ & $-27.036518$ & $ 367.13159$ & $-3339.1035$ & $ 22888.178$ \\ 
$J^{P}_{ 2}$ & $       -2$ & $ 27.036518$ & $-172.87372$ & $ 696.44831$ & $-1969.4134$ \\ 
 &  & $-6.2831853 i$ & $+  84.937727 i$ & $-563.76967 i$ & $+  2467.3908 i$ \\ 
$J^{P}_{ 3}$ & $        1$ & $-27.036518$ & $ 370.42146$ & $-3430.4542$ & $ 24170.732$ \\ 
$J^{P}_{ 4}$ & $        1$ & $-27.036513$ & $ 370.42132$ & $-3430.4524$ & $ 24170.716$ \\ 
$J^{P}_{ 5}$ & $        1$ & $-27.036515$ & $ 370.42139$ & $-3430.4533$ & $ 24170.724$ \\ 
$J^{P}_{ 6}$ & $        0$ & $        0$ & $ 3.1552597e-06$ & $-9.0742435e-05$ & $ 0.0013161709$ \\ 
$J^{P}_{ 7}$ & $        0$ & $-3.1552597e-06$ & $ 8.4431914e-05$ & $-0.001134686$ & depth $5$ \\ 
$J^{P}_{ 8}$ & $        0$ & $        0$ & $-1.9543798e-05$ & $ 0.00037381959$ & $-0.0037377082$ \\ 
 &  &  & $-4.2290642e-06 i$ & $+  4.8711457e-05 i$ & $-0.00028203719 i$ \\ 
$J^{P}_{ 9}$ & $        0$ & $ 2.0192321e-06$ & $-4.8535306e-05$ & $ 0.00058659725$ & $-0.0047460836$ \\ 
$J^{P}_{ 10}$ & $        0$ & $        0$ & $        0$ & $-2.2143346e-06$ & $ 5.9271717e-05$ \\ 
$J^{P}_{ 11}$ & $        4$ & $ 25.132741 i$ & $-85.536571$ & $-22.438396$ & $ 366.90758$ \\ 
 &  &  &  & $-206.70851 i$ & $-140.9846 i$ \\ 
$J^{P}_{ 12}$ & $        0$ & $        0$ & $-1.0444980e-05$ & $ 0.00022801672$ & $-0.0025854823$ \\ 
 &  &  & $-2.1145330e-06 i$ & $+  2.8584806e-05 i$ & $-0.00018973015 i$ \\ 
$J^{P}_{ 13}$ & $        0$ & $        0$ & $        0$ & $-1.1118058e-05$ & $ 0.00022465136$ \\ 
 &  &  &  & $-2.1145333e-06 i$ & $+  2.4355742e-05 i$ \\ 
$J^{P}_{ 14}$ & $        0$ & $        0$ & $        0$ & $ 2.8171962e-07$ & $-7.8202835e-06$ \\ 
$J^{P}_{ 15}$ & $        0$ & $        0$ & $ 1.9543798e-05$ & $-0.00012290746$ & $ 0.00031490245$ \\ 
 &  &  & $+  4.2290642e-06 i$ & $+  6.9856779e-05 i$ & $-0.0003622524 i$ \\ 
$J^{P}_{ 16}$ & $        0$ & $        0$ & $        0$ & $        0$ & $-2.1367936e-05$ \\ 
 &  &  &  &  & $-4.2290668e-06 i$ \\ 
$J^{P}_{ 17}$ & $        0$ & $        0$ & $        0$ & $-0.00027353844$ & $ 0.0038636584$ \\ 
 &  &  &  & $-0.0001227973 i$ & $+  0.00068877199 i$ \\ 
$J^{P}_{ 18}$ & $        0$ & $        0$ & $        0$ & $-1.2842875e-11$ & $ 2.4346222e-10$ \\ 
 &  &  &  & $-2.8464852e-12 i$ & $+  3.2786554e-11 i$ \\ 
$J^{P}_{ 19}$ & $        0$ & $        0$ & $-1.9543798e-05$ & $ 0.00041355891$ & $-0.0045049325$ \\ 
 &  &  & $-4.2290642e-06 i$ & $+  5.7169586e-05 i$ & $-0.00037946011 i$ \\ 
$J^{P}_{ 20}$ & $        0$ & $        0$ & $ 2.4779676e-11$ & $-4.5080223e-10$ & depth $5$ \\ 
 &  &  & $+  5.6929681e-12 i$ & $-6.2726598e-11 i$ &  \\ 
$J^{P}_{ 21}$ & $        0$ & $        0$ & $        0$ & $        0$ & $ 4.4974202e-07$ \\ 
$J^{P}_{ 22}$ & $        0$ & $        0$ & $        0$ & $ 1.1369722e-07$ & $-2.7639502e-06$ \\ 
$J^{P}_{ 23}$ & $        0$ & $        0$ & $        0$ & $-8.5710236e-13$ & $ 2.0835937e-11$ \\ 
$J^{P}_{ 24}$ & $        0$ & $        0$ & $        0$ & $        0$ & $-2.0688134e-06$ \\ 
$J^{P}_{ 25}$ & $        0$ & $        0$ & $        0$ & $-7.7290311e-07$ & $ 1.9121509e-05$ \\ 
$J^{P}_{ 26}$ & $        0$ & $        0$ & $ 1.3461543e-06$ & $-3.3949512e-05$ & $ 0.00043158419$ \\ 
$J^{P}_{ 27}$ & $        0$ & $        0$ & $ 1.7142049e-12$ & $-3.9957674e-11$ & depth $5$ \\ 
$J^{P}_{ 28}$ & $        0$ & $        0$ & $        0$ & $        0$ & $ 3.3946007e-10$ \\ 
 &  &  &  &  & $+  1.5961098e-10 i$ \\ 
$J^{P}_{ 29}$ & $        0$ & $        0$ & $        0$ & $        0$ & $-1.8849373e-05$ \\ 
 &  &  &  &  & $-4.2290650e-06 i$ \\ 
$J^{P}_{ 30}$ & $        0$ & $        0$ & $        0$ & $        0$ & $-2.5185755e-06$ \\ 
 &  &  &  &  & $-4.6763677e-12 i$ \\ 
$J^{P}_{ 31}$ & $        0$ & $        0$ & $        0$ & $        0$ & $ 3.6407504e-10$ \\ 
 &  &  &  &  & $+  1.6530395e-10 i$ \\ 
$J^{P}_{ 32}$ & $        0$ & $        0$ & $        0$ & $        0$ & $ 4.2280769e-16$ \\ 
 &  &  &  &  & $+  2.0719718e-16 i$ \\ 
$J^{P}_{ 33}$ & $        0$ & $        0$ & $        0$ & $        0$ & $ 3.7698787e-05$ \\ 
 &  &  &  &  & $+  8.4581393e-06 i$ \\ 
$J^{P}_{ 34}$ & $        0$ & $        0$ & $        0$ & $ 0.00054707688$ & $-0.0076795436$ \\ 
 &  &  &  & $+  0.0002455946 i$ & $-0.0013690858 i$ \\ 
$J^{P}_{ 35}$ & $        0$ & $        0$ & $        0$ & $-1.2024693e-15$ & depth $5$ \\ 
 &  &  &  & $-6.0626391e-16 i$ &  \\ 
 \hline 
\caption{
Numerical results for the $\eps$-expansion of the master integrals $J^{P}_{1}$-$J^{P}_{35}$ 
for the kinematic point specified by eq.~(\ref{eq:num_vals_doublebox}) up to contributions of depth $4$.
}
\label{table_numerical_results_topo_P}
\end{longtable}
}

{\small
\begin{longtable}{|l|lllll|}
 \hline 
 & $\eps^0$ & $\eps^1$ & $\eps^2$ & $\eps^3$ & $\eps^4$ \\
 \hline 
$J^{NP}_{ 1}$ & $        1$ & $-27.036518$ & $ 367.13159$ & $-3339.1035$ & $ 22888.178$ \\ 
$J^{NP}_{ 2}$ & $       -2$ & $ 27.036518$ & $-172.87372$ & $ 696.44831$ & $-1969.4134$ \\ 
 &  & $-6.2831853 i$ & $+  84.937727 i$ & $-563.76967 i$ & $+  2467.3908 i$ \\ 
$J^{NP}_{ 3}$ & $        1$ & $-27.036513$ & $ 370.42132$ & $-3430.4524$ & $ 24170.716$ \\ 
$J^{NP}_{ 4}$ & $        0$ & $-1.3461548e-06$ & $ 3.5049179e-05$ & $-0.00046359534$ & $ 0.0041543258$ \\ 
$J^{NP}_{ 5}$ & $        1$ & $-27.036518$ & $ 370.42146$ & $-3430.4542$ & $ 24170.732$ \\ 
$J^{NP}_{ 6}$ & $        1$ & $-27.036522$ & $ 370.42157$ & $-3430.4557$ & $ 24170.745$ \\ 
$J^{NP}_{ 7}$ & $       -1$ & $ 27.03652$ & $-370.42151$ & $ 3430.4549$ & $-24170.738$ \\ 
$J^{NP}_{ 8}$ & $        0$ & $        0$ & $ 3.1552597e-06$ & $-9.0742435e-05$ & $ 0.0013161709$ \\ 
$J^{NP}_{ 9}$ & $        0$ & $-3.1552597e-06$ & $ 8.4431914e-05$ & $-0.001134686$ & depth $5$ \\ 
$J^{NP}_{ 10}$ & $        0$ & $        0$ & $-1.9543798e-05$ & $ 0.00037381959$ & $-0.0037377082$ \\ 
 &  &  & $-4.2290642e-06 i$ & $+  4.8711457e-05 i$ & $-0.00028203719 i$ \\ 
$J^{NP}_{ 11}$ & $        0$ & $        0$ & $        0$ & $-2.2143346e-06$ & $ 5.9271717e-05$ \\ 
$J^{NP}_{ 12}$ & $        0$ & $        0$ & $ 1.3461543e-06$ & $-3.5527143e-05$ & $ 0.00047537778$ \\ 
$J^{NP}_{ 13}$ & $    -0.25$ & $-1.5707963 i$ & $ 4.5235687$ & $ 2.6044566$ & $-5.343971$ \\ 
 &  &  &  & $+  7.7515692 i$ & $+  16.364284 i$ \\ 
$J^{NP}_{ 14}$ & $        0$ & $        0$ & $        0$ & $ 1.8189173e-06$ & $-4.8687470e-05$ \\ 
$J^{NP}_{ 15}$ & $        0$ & $        0$ & $-1.1057689e-06$ & $ 2.9182995e-05$ & $-0.00039048872$ \\ 
$J^{NP}_{ 16}$ & $        0$ & $        0$ & $        0$ & $ 2.8171962e-07$ & $-7.8202835e-06$ \\ 
$J^{NP}_{ 17}$ & $        0$ & $        0$ & $-1.0444980e-05$ & $ 0.00022801672$ & $-0.0025854823$ \\ 
 &  &  & $-2.1145330e-06 i$ & $+  2.8584806e-05 i$ & $-0.00018973015 i$ \\ 
$J^{NP}_{ 18}$ & $        0$ & $        0$ & $        0$ & $-1.1118058e-05$ & $ 0.00022465136$ \\ 
 &  &  &  & $-2.1145333e-06 i$ & $+  2.4355742e-05 i$ \\ 
$J^{NP}_{ 19}$ & $        0$ & $        0$ & $-1.9543798e-05$ & $ 0.00023791856$ & $-0.0020517854$ \\ 
 &  &  & $-4.2290642e-06 i$ & $-1.2687192e-05 i$ & $-1.7191978e-05 i$ \\ 
$J^{NP}_{ 20}$ & $    -0.25$ & $ 1.1057686e-06$ & $ 4.5235525$ & $ 2.6046845$ & $-5.3460644$ \\ 
 &  & $-1.5707963 i$ & $+  2.7186850e-06 i$ & $+  7.7515773 i$ & $+  16.364295 i$ \\ 
$J^{NP}_{ 21}$ & $        0$ & $        0$ & $        0$ & $        0$ & $ 7.9083370e-07$ \\ 
$J^{NP}_{ 22}$ & $        0$ & $        0$ & $        0$ & $ 3.9541681e-07$ & $-9.0025658e-06$ \\ 
$J^{NP}_{ 23}$ & $        0$ & $ 1.2019307e-07$ & $-2.8890228e-06$ & $ 3.5048510e-05$ & $-0.00028603471$ \\ 
$J^{NP}_{ 24}$ & $        0$ & $        0$ & $        0$ & $ 3.9541690e-07$ & $-9.0025675e-06$ \\ 
$J^{NP}_{ 25}$ & $        0$ & $        0$ & $        0$ & $        0$ & $-3.6378346e-06$ \\ 
$J^{NP}_{ 26}$ & $        0$ & $-5.5288431e-07$ & $ 1.3289414e-05$ & $-0.00016122206$ & $ 0.0013157509$ \\ 
$J^{NP}_{ 27}$ & $        0$ & $        0$ & $        0$ & $        0$ & $-0.0001612198$ \\ 
 &  &  &  &  & $-6.5627778e-05 i$ \\ 
$J^{NP}_{ 28}$ & $    -0.25$ & $ 6.7307738e-07$ & $ 4.5235518$ & $ 2.6048112$ & $-5.3474596$ \\ 
 &  & $-1.5707963 i$ &  & $+  7.7516306 i$ & $+  16.364084 i$ \\ 
$J^{NP}_{ 29}$ & $        0$ & $        0$ & $        0$ & $-1.2842875e-11$ & $ 2.4346222e-10$ \\ 
 &  &  &  & $-2.8464852e-12 i$ & $+  3.2786554e-11 i$ \\ 
$J^{NP}_{ 30}$ & $        0$ & $        0$ & $-1.9543798e-05$ & $ 0.00041355891$ & $-0.0045049325$ \\ 
 &  &  & $-4.2290642e-06 i$ & $+  5.7169586e-05 i$ & $-0.00037946011 i$ \\ 
$J^{NP}_{ 31}$ & $        0$ & $        0$ & $ 2.4779676e-11$ & $-4.5080223e-10$ & depth $5$ \\ 
 &  &  & $+  5.6929681e-12 i$ & $-6.2726598e-11 i$ &  \\ 
$J^{NP}_{ 32}$ & $        0$ & $        0$ & $        0$ & $        0$ & $ 4.4974202e-07$ \\ 
$J^{NP}_{ 33}$ & $        0$ & $        0$ & $        0$ & $ 1.6802240e-07$ & $-4.1568493e-06$ \\ 
$J^{NP}_{ 34}$ & $        0$ & $        0$ & $        0$ & $-8.5710236e-13$ & $ 2.0835937e-11$ \\ 
$J^{NP}_{ 35}$ & $        0$ & $        0$ & $        0$ & $        0$ & $-2.0688134e-06$ \\ 
$J^{NP}_{ 36}$ & $        0$ & $        0$ & $        0$ & $-7.7290311e-07$ & $ 1.9121509e-05$ \\ 
$J^{NP}_{ 37}$ & $        0$ & $        0$ & $ 1.3461543e-06$ & $-3.3949512e-05$ & $ 0.00043158419$ \\ 
$J^{NP}_{ 38}$ & $        0$ & $        0$ & $ 1.7142049e-12$ & $-3.9957674e-11$ & depth $5$ \\ 
$J^{NP}_{ 39}$ & $        0$ & $        0$ & $        0$ & $        0$ & $-2.1367936e-05$ \\ 
 &  &  &  &  & $-4.2290668e-06 i$ \\ 
$J^{NP}_{ 40}$ & $        0$ & $        0$ & $        0$ & $ 7.0404803e-13$ & $-1.7115227e-11$ \\ 
$J^{NP}_{ 41}$ & $        0$ & $        0$ & $        0$ & $        0$ & $ 2.5185551e-06$ \\ 
$J^{NP}_{ 42}$ & $        0$ & $        0$ & $        0$ & $ 9.4092533e-07$ & $-2.3278354e-05$ \\ 
$J^{NP}_{ 43}$ & $        0$ & $        0$ & $-1.1057689e-06$ & $ 2.7887084e-05$ & $-0.00035451542$ \\ 
$J^{NP}_{ 44}$ & $        0$ & $        0$ & $-1.4080959e-12$ & $ 3.2822354e-11$ & depth $5$ \\ 
$J^{NP}_{ 45}$ & $        0$ & $        0$ & $        0$ & $        0$ & $-4.4286691e-06$ \\ 
$J^{NP}_{ 46}$ & $        0$ & $-6.7307738e-07$ & $ 1.6178435e-05$ & $-0.00019627053$ & $ 0.0016017851$ \\ 
$J^{NP}_{ 47}$ & $        0$ & $        0$ & $        0$ & $        0$ & $-0.0001567912$ \\ 
 &  &  &  &  & $-6.5627806e-05 i$ \\ 
$J^{NP}_{ 48}$ & $J^{NP,(0)}_{ 48}$ & $-4.7891965e-12$ & $-1.2178740e-05$ & $-7.0132774e-06$ & $ 1.4399420e-05$ \\ 
 &  & $+  4.2290624e-06 i$ & $-7.3195283e-12 i$ & $-2.0869691e-05 i$ & $-4.4057311e-05 i$ \\ 
$J^{NP}_{ 49}$ & $        0$ & $        0$ & $        0$ & $        0$ & $-0.0003180109$ \\ 
 &  &  &  &  & $-0.00013125554 i$ \\ 
$J^{NP}_{ 50}$ & $        0$ & $        0$ & $        0$ & $        0$ & $-1.8849373e-05$ \\ 
 &  &  &  &  & $-4.2290650e-06 i$ \\ 
$J^{NP}_{ 51}$ & $        0$ & $        0$ & $        0$ & $        0$ & $-2.5185755e-06$ \\ 
 &  &  &  &  & $-4.6763677e-12 i$ \\ 
$J^{NP}_{ 52}$ & $        0$ & $        0$ & $        0$ & $        0$ & $-1.9101134e-06$ \\ 
$J^{NP}_{ 53}$ & $        0$ & $        0$ & $        0$ & $        0$ & $-8.2752568e-06$ \\ 
$J^{NP}_{ 54}$ & $        0$ & $        0$ & $        0$ & $        0$ & $-1.8349481e-05$ \\ 
$J^{NP}_{ 55}$ & $        0$ & $        0$ & $        0$ & $-1.2734077e-06$ & depth $5$ \\ 
$J^{NP}_{ 56}$ & $        0$ & $        0$ & $        0$ & $ 1.9101134e-06$ & depth $5$ \\ 
$J^{NP}_{ 57}$ & $        0$ & $        0$ & $        0$ & $-4.9885647e-14$ & depth $5$ \\ 
$J^{NP}_{ 58}$ & $        0$ & $        0$ & $-1.9101135e-06$ & depth $5$ & depth $6$ \\ 
$J^{NP}_{ 59}$ & $        0$ & $        0$ & $        0$ & $        0$ & $ 9.8034855e-07$ \\ 
$J^{NP}_{ 60}$ & $        0$ & $        0$ & $        0$ & $        0$ & $-1.8826218e-10$ \\ 
 &  &  &  &  & $-8.2652137e-11 i$ \\ 
$J^{NP}_{ 61}$ & $        0$ & $        0$ & $        0$ & $        0$ & $-9.3234579e-05$ \\ 
 &  &  &  &  & $-4.0932474e-05 i$ \\ 
$J^{NP}_{ 62}$ & $        0$ & $        0$ & $        0$ & $ 3.5021549e-10$ & depth $5$ \\ 
 &  &  &  & $+  1.5961135e-10 i$ &  \\ 
$J^{NP}_{ 63}$ & $        0$ & $        0$ & $        0$ & $        0$ & $-2.4996831e-16$ \\ 
 &  &  &  &  & $-1.1126242e-16 i$ \\ 
$J^{NP}_{ 64}$ & $        0$ & $        0$ & $        0$ & $        0$ & $-1.8826231e-10$ \\ 
 &  &  &  &  & $-8.2652194e-11 i$ \\ 
$J^{NP}_{ 65}$ & $        0$ & $        0$ & $        0$ & $        0$ & $-0.00057712349$ \\ 
 &  &  &  &  & $-0.00024559543 i$ \\ 
$J^{NP}_{ 66}$ & $        0$ & $        0$ & $        0$ & $ 7.1448899e-16$ & depth $5$ \\ 
 &  &  &  & $+  3.2612362e-16 i$ &  \\ 
$J^{NP}_{ 67}$ & $        0$ & $        0$ & $        0$ & $ 3.5021587e-10$ & depth $5$ \\ 
 &  &  &  & $+  1.5961152e-10 i$ &  \\ 
 \hline 
\caption{
Numerical results for the $\eps$-expansion of the master integrals $J^{NP}_{1}$-$J^{NP}_{67}$ 
for the kinematic point specified by eq.~(\ref{eq:num_vals_doublebox}) up to contributions of depth $4$.
For formatting reasons we list the value of $J^{NP,(0)}_{ 48}$ separately.
It is given by $J^{NP,(0)}_{ 48} = 6.7307618e-07$.
}
\label{table_numerical_results_topo_NP}
\end{longtable}
}

\end{appendix}

{\footnotesize
\bibliography{/home/stefanw/notes/biblio}

\begin{thebibliography}{100}

\bibitem{Dubovyk:2016aqv}
I.~Dubovyk, A.~Freitas, J.~Gluza, T.~Riemann, and J.~Usovitsch,
\newblock Phys. Lett. B {\bf 762}, 184 (2016), arXiv:1607.08375.

\bibitem{Du:2019evk}
Y.~Du, A.~Freitas, H.~H. Patel, and M.~J. Ramsey-Musolf,
\newblock Phys. Rev. Lett. {\bf 126}, 131801 (2021), arXiv:1912.08220.

\bibitem{Dubovyk:2022frj}
I.~Dubovyk {\em et~al.},
\newblock Phys. Rev. D {\bf 106}, L111301 (2022), arXiv:2201.02576.

\bibitem{Aleksejevs:2015dba}
A.~G. Aleksejevs, S.~G. Barkanova, Y.~M. Bystritskiy, E.~A. Kuraev, and V.~A.
  Zykunov,
\newblock Phys. Part. Nucl. Lett. {\bf 12}, 645 (2015), arXiv:1504.03560.

\bibitem{Aleksejevs:2012xua}
A.~G. Aleksejevs {\em et~al.},
\newblock Eur. Phys. J. C {\bf 72}, 2249 (2012).

\bibitem{Freitas:2025vax}
A.~Freitas and E.~J. Wallace,
\newblock JHEP {\bf 05}, 013 (2026), arXiv:2512.15700,
\newblock [Erratum: JHEP 12, 086 (2026)].

\bibitem{Chen:2026qcq}
L.~Chen, J.~Erler, A.~Freitas, and J.~Kwak,
\newblock (2026), arXiv:2610.12287.

\bibitem{Armadillo:2025mfx}
T.~Armadillo, S.~Devoto, M.~Dradi, and A.~Vicini,
\newblock JHEP {\bf 08}, 135 (2026), arXiv:2511.20365.

\bibitem{Armadillo:2026wdb}
T.~Armadillo, S.~Devoto, M.~Dradi, and A.~Vicini,
\newblock JHEP {\bf 10}, 058 (2026), arXiv:2605.28667.

\bibitem{Huss:2025nlt}
A.~Huss, J.~Huston, S.~Jones, M.~Pellen, and R.~R{\"o}ntsch,
\newblock (2025), arXiv:2504.06689.

\bibitem{FCC:2025lpp}
FCC, M.~Benedikt {\em et~al.},
\newblock Eur. Phys. J. C {\bf 85}, 1468 (2025), arXiv:2505.00272,
\newblock [Erratum: Eur.Phys.J.C 86, 844 (2026)].

\bibitem{Benesch:2014bas}
MOLLER, J.~Benesch {\em et~al.},
\newblock (2014), arXiv:1411.4088.

\bibitem{Schwanemann:2024kbg}
N.~Schwanemann and S.~Weinzierl,
\newblock SciPost Phys. {\bf 18}, 172 (2025), arXiv:2412.07522.

\bibitem{Tkachov:1981wb}
F.~V. Tkachov,
\newblock Phys. Lett. B {\bf 100}, 65 (1981).

\bibitem{Chetyrkin:1981qh}
K.~G. Chetyrkin and F.~V. Tkachov,
\newblock Nucl. Phys. B {\bf 192}, 159 (1981).

\bibitem{Laporta:2001dd}
S.~Laporta,
\newblock Int. J. Mod. Phys. {\bf A15}, 5087 (2000), hep-ph/0102033.

\bibitem{Kotikov:1990kg}
A.~V. Kotikov,
\newblock Phys. Lett. B {\bf 254}, 158 (1991).

\bibitem{Kotikov:1991pm}
A.~V. Kotikov,
\newblock Phys. Lett. B {\bf 267}, 123 (1991),
\newblock [Erratum: Phys.Lett.B 295, 409--409 (1992)].

\bibitem{Remiddi:1997ny}
E.~Remiddi,
\newblock Nuovo Cim. A {\bf 110}, 1435 (1997), arXiv:hep-th/9711188.

\bibitem{Gehrmann:1999as}
T.~Gehrmann and E.~Remiddi,
\newblock Nucl. Phys. B {\bf 580}, 485 (2000), arXiv:hep-ph/9912329.

\bibitem{Henn:2013pwa}
J.~M. Henn,
\newblock Phys. Rev. Lett. {\bf 110}, 251601 (2013), arXiv:1304.1806.

\bibitem{e-collaboration:2025frv}
{\ensuremath{\varepsilon}-collaboration}, I.~Bree {\em et~al.},
\newblock Phys. Rev. Lett. {\bf 136}, 241602 (2026), arXiv:2506.09124.

\bibitem{Bree:2025tug}
{\ensuremath{\varepsilon}-collaboration}, I.~Bree {\em et~al.},
\newblock Phys. Rev. D {\bf 113}, 116019 (2026), arXiv:2511.15381.

\bibitem{Henn:2025xrc}
J.~Henn {\em et~al.},
\newblock Phys. Rev. Lett. {\bf 135}, 031601 (2025), arXiv:2501.01847.

\bibitem{Adams:2018yfj}
L.~Adams and S.~Weinzierl,
\newblock Phys. Lett. {\bf B781}, 270 (2018), arXiv:1802.05020.

\bibitem{Honemann:2018mrb}
I.~Hönemann, K.~Tempest, and S.~Weinzierl,
\newblock Phys. Rev. {\bf D98}, 113008 (2018), arXiv:1811.09308.

\bibitem{Bogner:2019lfa}
C.~Bogner, S.~Müller-Stach, and S.~Weinzierl,
\newblock Nucl. Phys. B {\bf 954}, 114991 (2020), arXiv:1907.01251.

\bibitem{Besier:2019hqd}
M.~Besier, D.~Festi, M.~Harrison, and B.~Naskr\k{e}cki,
\newblock Commun. Num. Theor. Phys. {\bf 14}, 863 (2020), arXiv:1908.01079.

\bibitem{Muller:2022gec}
H.~M\"uller and S.~Weinzierl,
\newblock JHEP {\bf 07}, 101 (2022), arXiv:2205.04818.

\bibitem{Giroux:2022wav}
M.~Giroux and A.~Pokraka,
\newblock JHEP {\bf 03}, 155 (2023), arXiv:2210.09898.

\bibitem{Dlapa:2022wdu}
C.~Dlapa, J.~M. Henn, and F.~J. Wagner,
\newblock JHEP {\bf 08}, 120 (2023), arXiv:2211.16357.

\bibitem{Gorges:2023zgv}
L.~G\"orges, C.~Nega, L.~Tancredi, and F.~J. Wagner,
\newblock JHEP {\bf 07}, 206 (2023), arXiv:2305.14090.

\bibitem{Delto:2023kqv}
M.~Delto, C.~Duhr, L.~Tancredi, and Y.~J. Zhu,
\newblock Phys. Rev. Lett. {\bf 132}, 231904 (2024), arXiv:2311.06385.

\bibitem{Jiang:2023jmk}
X.~Jiang, X.~Wang, L.~L. Yang, and J.~Zhao,
\newblock JHEP {\bf 09}, 187 (2023), arXiv:2305.13951.

\bibitem{Ahmed:2024tsg}
T.~Ahmed, E.~Chaubey, M.~Kaur, and S.~Maggio,
\newblock JHEP {\bf 05}, 064 (2024), arXiv:2402.07311.

\bibitem{Giroux:2024yxu}
M.~Giroux, A.~Pokraka, F.~Porkert, and Y.~Sohnle,
\newblock JHEP {\bf 05}, 239 (2024), arXiv:2401.14307.

\bibitem{Duhr:2024bzt}
C.~Duhr, F.~Gasparotto, C.~Nega, L.~Tancredi, and S.~Weinzierl,
\newblock JHEP {\bf 11}, 020 (2024), arXiv:2408.05154.

\bibitem{Marzucca:2025eak}
R.~Marzucca, A.~J. McLeod, and C.~Nega,
\newblock Phys. Rev. D {\bf 112}, 113007 (2025), arXiv:2501.14435.

\bibitem{Becchetti:2025oyb}
M.~Becchetti, C.~Dlapa, and S.~Zoia,
\newblock Phys. Rev. D {\bf 112}, L031501 (2025), arXiv:2503.03603.

\bibitem{Becchetti:2025rrz}
M.~Becchetti, F.~Coro, C.~Nega, L.~Tancredi, and F.~J. Wagner,
\newblock JHEP {\bf 06}, 033 (2025), arXiv:2502.00118.

\bibitem{Ahmed:2025osb}
T.~Ahmed, A.~Chakraborty, E.~Chaubey, and M.~Kaur,
\newblock JHEP {\bf 12}, 106 (2025), arXiv:2502.03282.

\bibitem{Chen:2025hzq}
J.~Chen, L.~L. Yang, and Y.~Zhang,
\newblock JHEP {\bf 04}, 077 (2026), arXiv:2503.23720.

\bibitem{Coro:2025vgn}
F.~Coro, C.~Nega, L.~Tancredi, and F.~J. Wagner,
\newblock JHEP {\bf 01}, 090 (2026), arXiv:2509.15315.

\bibitem{Pogel:2022vat}
S.~P\"ogel, X.~Wang, and S.~Weinzierl,
\newblock JHEP {\bf 04}, 117 (2023), arXiv:2212.08908.

\bibitem{Pogel:2022yat}
S.~P\"ogel, X.~Wang, and S.~Weinzierl,
\newblock JHEP {\bf 09}, 062 (2022), arXiv:2207.12893.

\bibitem{Pogel:2022ken}
S.~P\"ogel, X.~Wang, and S.~Weinzierl,
\newblock Phys. Rev. Lett. {\bf 130}, 101601 (2023), arXiv:2211.04292.

\bibitem{Duhr:2022dxb}
C.~Duhr, A.~Klemm, C.~Nega, and L.~Tancredi,
\newblock JHEP {\bf 02}, 228 (2023), arXiv:2212.09550.

\bibitem{Forner:2024ojj}
F.~Forner, C.~Nega, and L.~Tancredi,
\newblock JHEP {\bf 03}, 148 (2025), arXiv:2411.19042.

\bibitem{Frellesvig:2024rea}
H.~Frellesvig, R.~Morales, S.~P\"ogel, S.~Weinzierl, and M.~Wilhelm,
\newblock JHEP {\bf 02}, 209 (2025), arXiv:2412.12057.

\bibitem{Duhr:2025lbz}
C.~Duhr {\em et~al.},
\newblock JHEP {\bf 06}, 128 (2025), arXiv:2503.20655.

\bibitem{Maggio:2025jel}
S.~Maggio and Y.~Sohnle,
\newblock JHEP {\bf 10}, 202 (2025), arXiv:2504.17757.

\bibitem{Duhr:2025kkq}
C.~Duhr, S.~Maggio, F.~Porkert, C.~Semper, and S.~F. Stawinski,
\newblock JHEP {\bf 12}, 034 (2025), arXiv:2507.23061.

\bibitem{Pogel:2025bca}
S.~P{\"o}gel, T.~Teschke, X.~Wang, and S.~Weinzierl,
\newblock JHEP {\bf 01}, 021 (2026), arXiv:2507.23594.

\bibitem{Duhr:2024uid}
C.~Duhr, F.~Porkert, and S.~F. Stawinski,
\newblock JHEP {\bf 02}, 014 (2025), arXiv:2412.02300.

\bibitem{Chen:2020uyk}
J.~Chen, X.~Jiang, X.~Xu, and L.~L. Yang,
\newblock Phys. Lett. B {\bf 814}, 136085 (2021), arXiv:2008.03045.

\bibitem{Chen:2022lzr}
J.~Chen, X.~Jiang, C.~Ma, X.~Xu, and L.~L. Yang,
\newblock JHEP {\bf 07}, 066 (2022), arXiv:2202.08127.

\bibitem{Marzucca:2023gto}
R.~Marzucca, A.~J. McLeod, B.~Page, S.~P\"ogel, and S.~Weinzierl,
\newblock Phys. Rev. D {\bf 109}, L031901 (2024), arXiv:2307.11497.

\bibitem{delaCruz:2024xit}
L.~de~la Cruz and P.~Vanhove,
\newblock Lett. Math. Phys. {\bf 114}, 89 (2024), arXiv:2401.09908.

\bibitem{Baune:2024biq}
K.~Baune, J.~Broedel, E.~Im, A.~Lisitsyn, and F.~Zerbini,
\newblock J. Phys. A {\bf 57}, 445202 (2024), arXiv:2406.10051.

\bibitem{Baune:2024ber}
K.~Baune, J.~Broedel, E.~Im, A.~Lisitsyn, and Y.~Moeckli,
\newblock SciPost Phys. {\bf 18}, 093 (2025), arXiv:2409.08208.

\bibitem{Jockers:2024uan}
H.~Jockers {\em et~al.},
\newblock JHEP {\bf 01}, 030 (2025), arXiv:2404.05785.

\bibitem{Gehrmann:2024tds}
T.~Gehrmann {\em et~al.},
\newblock JHEP {\bf 12}, 215 (2024), arXiv:2410.19088.

\bibitem{Pogel:2024sdi}
S.~P\"ogel, X.~Wang, S.~Weinzierl, K.~Wu, and X.~Xu,
\newblock JHEP {\bf 09}, 084 (2024), arXiv:2407.08799.

\bibitem{Duhr:2024xsy}
C.~Duhr, F.~Porkert, C.~Semper, and S.~F. Stawinski,
\newblock JHEP {\bf 03}, 053 (2025), arXiv:2408.04904.

\bibitem{Duhr:2025ppd}
C.~Duhr and S.~Maggio,
\newblock JHEP {\bf 06}, 250 (2025), arXiv:2502.15326.

\bibitem{Duhr:2025tdf}
C.~Duhr,
\newblock JHEP {\bf 08}, 218 (2025), arXiv:2502.15325.

\bibitem{Chaubey:2025adn}
E.~Chaubey and V.~Sotnikov,
\newblock Phys. Rev. Lett. {\bf 135}, 101903 (2025), arXiv:2504.20897.

\bibitem{Duhr:2025xyy}
C.~Duhr {\em et~al.},
\newblock JHEP {\bf 02}, 211 (2026), arXiv:2509.17787.

\bibitem{Bargiela:2025vwl}
P.~Bargiela {\em et~al.},
\newblock JHEP {\bf 05}, 057 (2026), arXiv:2512.13794.

\bibitem{Carrolo:2026qpu}
S.~Carr{\^o}lo, D.~Chicherin, J.~Henn, Q.~Yang, and Y.~Zhang,
\newblock JHEP {\bf 08}, 100 (2026), arXiv:2602.02783.

\bibitem{Duhr:2026elp}
C.~Duhr, S.~Maggio, C.~Semper, and S.~F. Stawinski,
\newblock JHEP {\bf 10}, 031 (2026), arXiv:2604.08332.

\bibitem{Crisanti:2026rbc}
G.~Crisanti, H.~Frellesvig, A.~Pokraka, and S.~Smith,
\newblock (2026), arXiv:2605.29789.

\bibitem{Feng:2025leo}
B.~Feng, X.~Li, Y.~Liu, Y.-Q. Ma, and Y.~Zhang,
\newblock (2025), arXiv:2509.21769.

\bibitem{Feng:2026imq}
B.~Feng, X.~Li, Y.~Liu, Y.~Ma, and Y.~Zhang,
\newblock Chin. Phys. C {\bf 51}, 013115 (2027), arXiv:2605.09541.

\bibitem{Forner:2026vby}
F.~Forner, C.~C. Mella, C.~Nega, L.~Tancredi, and F.~J. Wagner,
\newblock JHEP {\bf 10}, 213 (2026), arXiv:2604.25270.

\bibitem{Yang:2025ofz}
L.~L. Yang and Y.~Zhang,
\newblock (2025), arXiv:2512.19370.

\bibitem{Wang:2026rzh}
Z.~Wang and L.~L. Yang,
\newblock (2026), arXiv:2612.13822.

\bibitem{Baur:2026zlw}
G.~Baur and C.~Duhr,
\newblock (2026), arXiv:2606.02744.

\bibitem{Claasen:2026pqz}
E.~Claasen {\em et~al.},
\newblock (2026), arXiv:2611.26679.

\bibitem{Lellouch:2026xdr}
L.~Lellouch, A.~Lupo, M.~Sj{\"o}, and P.~Vanhove,
\newblock JHEP {\bf 08}, 116 (2026), arXiv:2603.15252.

\bibitem{Sturmfels:2026ypb}
B.~Sturmfels and S.~F. Stawinski,
\newblock (2026), arXiv:2612.20760.

\bibitem{Buccioni:2026zva}
F.~Buccioni, C.~Nega, B.~Sauer, L.~Tancredi, and F.~J. Wagner,
\newblock (2026), arXiv:2610.32543.

\bibitem{Czakon:2026tog}
M.~Czakon and L.~Tancredi,
\newblock JHEP {\bf 12}, 176 (2026), arXiv:2606.30354.

\bibitem{Forner:2026eoo}
F.~Forner, A.~von Manteuffel, C.~Nega, and L.~Tancredi,
\newblock (2026), arXiv:2611.32854.

\bibitem{Bree:2026qww}
I.~Bree {\em et~al.},
\newblock (2026), arXiv:2608.03646.

\bibitem{Hidding:2020ytt}
M.~Hidding,
\newblock Comput. Phys. Commun. {\bf 269}, 108125 (2021), arXiv:2006.05510.

\bibitem{Liu:2022chg}
X.~Liu and Y.-Q. Ma,
\newblock Comput. Phys. Commun. {\bf 283}, 108565 (2023), arXiv:2201.11669.

\bibitem{Liu:2017jxz}
X.~Liu, Y.-Q. Ma, and C.-Y. Wang,
\newblock Phys. Lett. B {\bf 779}, 353 (2018), arXiv:1711.09572.

\bibitem{Liu:2022mfb}
Z.-F. Liu and Y.-Q. Ma,
\newblock Phys. Rev. Lett. {\bf 129}, 222001 (2022), arXiv:2201.11637.

\bibitem{Armadillo:2022ugh}
T.~Armadillo, R.~Bonciani, S.~Devoto, N.~Rana, and A.~Vicini,
\newblock Comput. Phys. Commun. {\bf 282}, 108545 (2023), arXiv:2205.03345.

\bibitem{Prisco:2025wqs}
R.~M. Prisco, J.~Ronca, and F.~Tramontano,
\newblock JHEP {\bf 07}, 219 (2025), arXiv:2501.01943.

\bibitem{PetitRosas:2025xhm}
P.~Petit~Ros{\`a}s and W.~J. Torres~Bobadilla,
\newblock JHEP {\bf 09}, 210 (2025), arXiv:2507.12548.

\bibitem{Bottcher:2023wsr}
N.~B\"ottcher, N.~Schwanemann, and S.~Weinzierl,
\newblock Eur. Phys. J. C {\bf 84}, 495 (2024), arXiv:2312.06773.

\bibitem{Bogner:2010kv}
C.~Bogner and S.~Weinzierl,
\newblock Int. J. Mod. Phys. {\bf A25}, 2585 (2010), arXiv:1002.3458.

\bibitem{Maierhoefer:2017hyi}
P.~Maierhöfer, J.~Usovitsch, and P.~Uwer,
\newblock Comput. Phys. Commun. {\bf 230}, 99 (2018), arXiv:1705.05610.

\bibitem{Klappert:2020nbg}
J.~Klappert, F.~Lange, P.~Maierh\"ofer, and J.~Usovitsch,
\newblock Comput. Phys. Commun. {\bf 266}, 108024 (2021), arXiv:2008.06494.

\bibitem{Lange:2025fba}
F.~Lange, J.~Usovitsch, and Z.~Wu,
\newblock Comput. Phys. Commun. {\bf 322}, 109999 (2026), arXiv:2505.20197.

\bibitem{Sabry:1962}
A.~Sabry,
\newblock Nucl. Phys. {\bf 33}, 401 (1962).

\bibitem{Broadhurst:1993mw}
D.~J. Broadhurst, J.~Fleischer, and O.~Tarasov,
\newblock Z.Phys. {\bf C60}, 287 (1993), arXiv:hep-ph/9304303.

\bibitem{Laporta:2004rb}
S.~Laporta and E.~Remiddi,
\newblock Nucl. Phys. {\bf B704}, 349 (2005), hep-ph/0406160.

\bibitem{Bloch:2013tra}
S.~Bloch and P.~Vanhove,
\newblock J. Number Theor. {\bf 148}, 328 (2015), arXiv:1309.5865.

\bibitem{Adams:2017ejb}
L.~Adams and S.~Weinzierl,
\newblock Commun. Num. Theor. Phys. {\bf 12}, 193 (2018), arXiv:1704.08895.

\bibitem{Frellesvig:2017aai}
H.~Frellesvig and C.~G. Papadopoulos,
\newblock JHEP {\bf 04}, 083 (2017), arXiv:1701.07356.

\bibitem{Frellesvig:2024ymq}
H.~Frellesvig,
\newblock JHEP {\bf 04}, 111 (2025), arXiv:2412.01804.

\bibitem{Adams:2017tga}
L.~Adams, E.~Chaubey, and S.~Weinzierl,
\newblock Phys. Rev. Lett. {\bf 118}, 141602 (2017), arXiv:1702.04279.

\bibitem{Matsubara-Heo:2019}
S.-J. {Matsubara-Heo} and N.~{Takayama},
\newblock Nagoya Mathematical Journal {\bf 246}, 256–272 (2022).

\bibitem{e-collaboration:in_preparation}
{\ensuremath{\varepsilon}-collaboration}, I.~Bree {\em et~al.},
\newblock (2027), in preparation.

\bibitem{Adams:2018kez}
L.~Adams, E.~Chaubey, and S.~Weinzierl,
\newblock JHEP {\bf 10}, 206 (2018), arXiv:1806.04981.

\bibitem{Walden:2020odh}
M.~Walden and S.~Weinzierl,
\newblock Comput. Phys. Commun. {\bf 265}, 108020 (2021), arXiv:2010.05271.

\bibitem{Frellesvig:2023iwr}
H.~Frellesvig and S.~Weinzierl,
\newblock SciPost Phys. {\bf 16}, 150 (2024), arXiv:2301.02264.

\bibitem{Bogner:2007cr}
C.~Bogner and S.~Weinzierl,
\newblock Comput. Phys. Commun. {\bf 178}, 596 (2008), arXiv:0709.4092.

\end{thebibliography}
\bibliographystyle{h-physrev5}
}

\end{document}